\documentclass[a4paper,11pt]{article}
\pdfoutput=1
\usepackage{jheppub}
\usepackage{graphicx}
\usepackage{amsmath,amssymb}
\usepackage{slashed}
\usepackage{adjustbox}
\usepackage{xcolor}
\usepackage{tikz}
\usepackage{subcaption}
\usepackage{placeins}
\usetikzlibrary{decorations.pathmorphing,decorations.markings,calc,patterns}
\tikzset{
  fermion/.style={draw,postaction={decorate},decoration={markings,mark=at position 0.55 with {\arrow{>}}}},
  chargedfermion/.style={draw,line width=1.3pt,postaction={decorate},
    decoration={markings,mark=at position #1 with {\arrow{>}}}},
  chargedfermion/.default=0.35,
  photon/.style={draw,decorate,decoration={snake,amplitude=1.5pt,segment length=5pt}},
  gluon/.style={draw,decorate,decoration={coil,amplitude=3pt,segment length=4pt}},
  cut/.style={draw,dashed,thick},
  vertex/.style={fill,circle,inner sep=1.2pt},
}

\def\lag{\mathcal{L}}

\newcommand{\LxL}{\mathrm{L}\mathbin{\times}\mathrm{L}}
\newcommand{\LxSL}{\mathrm{L}\mathbin{\times}\mathrm{SL}}
\newcommand{\SLxSL}{\mathrm{SL}\mathbin{\times}\mathrm{SL}}

\title{Infrared Structure of Soft-Photon Decoherence in Fermion Scattering}

\author[a,b]{Ian Low,}
\author[a]{Sokratis Trifinopoulos,}
\author[c]{Zhewei Yin}

\affiliation[a]{Department of Physics and Astronomy, Northwestern University, Evanston, IL 60208, USA}
\affiliation[b]{High Energy Physics Division, Argonne National Laboratory, Argonne, IL 60439, USA}
\affiliation[c]{Institute of High Energy Physics, Chinese Academy of Sciences, Beijing 100049, China}

\emailAdd{ilow@northwestern.edu}
\emailAdd{sokratis.trifinopoulos@northwestern.edu}
\emailAdd{yinzw@ihep.ac.cn}

\abstract{
We study soft-photon-induced decoherence of the helicity density matrix in the scattering of a charged and a neutral fermion through a vector--vector contact interaction.
At one loop and fixed hard momenta, the loss of coherence is free of soft divergences but not collinear safe.
Since the leading soft factor is common to all helicities, the usual Sudakov double logarithm cancels when we normalize the density matrix.
For massless fermions, we find that the loss of coherence between any two outgoing helicity configurations is governed by the squared difference of their subleading soft factors.
For a photon energy resolution $\Delta E$ and a charged fermion of energy $E_{\rm c}$, this loss starts at order $(\Delta E/E_{\rm c})^2$ and is enhanced by a single collinear logarithm only when the charged fermion has different helicities in the two amplitudes.
Soft photons also reduce the coherence between the two helicities of the neutral fermion, which does not radiate, through the angular dependence of the hard scattering.
Finally, a nonzero mass for the charged fermion regulates the collinear logarithm but also allows helicity-flip radiation whose contribution to the loss of purity survives the massless limit.

}

\begin{document}

\maketitle

\section{Introduction}

Quantum-information (QI) probes of high-energy scattering have recently emerged at the interface of quantum information and collider physics~\cite{Afik:2025ejh}.
The central object is the partonic helicity density matrix: spin-summed cross sections probe its trace, while QI measures such as entanglement and magic are sensitive to its off-diagonal structure.
This matrix is reconstructed via spin tomography from differential angular distributions of decay products.
In top-quark pair production, spin tomography~\cite{Afik:2020onf} builds on earlier studies of spin correlations~\cite{Bernreuther:2001rq}. ATLAS~\cite{ATLAS:2023fsd} and CMS~\cite{CMS:2024pts} have observed entanglement in top-quark pairs. For a review that also covers weak-boson and $\tau$-lepton pairs, see Ref.~\cite{Barr:2024djo}.
Related proposals explore quantum observables at the Electron--Ion Collider~\cite{Cheng:2025zaw,Fucilla:2026zhy,Agrawal:2026uej} and spin tomography at $e^+e^-$ colliders~\cite{Fabbrichesi:2024wcd,Guo:2026yhz}, including $\tau^+\tau^-$ production at the FCC-ee.

Much of this work uses leading-order (LO) predictions. Next-to-leading-order (NLO) corrections to quantum observables have been studied in top-quark pair production~\cite{Severi:2022qjy}, Higgs decays~\cite{DelGratta:2025qyp,Goncalves:2025xer} and $Z$ decays~\cite{DelGratta:2025xjp}, while Ref.~\cite{Chang:2026nzq} examines virtual electroweak corrections in lepton--lepton collisions.
At this order, radiation can also affect the extraction of the spin density matrix from decay angles~\cite{Grossi:2024jae,Aguilar-Saavedra:2025byk}.
As collider QI measurements move from feasibility studies to precision,
the question of which such observables are well-defined, finite, and regulator-independent partonic predictions becomes pressing.
This brings the infrared-and-collinear (IRC) structure of the helicity density matrix to the fore.

The infrared structure of scattering amplitudes has a long history.
The cancellation of infrared (IR) singularities between virtual photon loops and unresolved real soft-photon emission was established by Bloch and Nordsieck (BN)~\cite{Bloch:1937pw} and sharpened into the all-orders exponentiation of Yennie, Frautschi and Suura (YFS)~\cite{Yennie:1961ad} (see also Ref.~\cite{Weinberg:1965nx}).
The accompanying universal factorization of soft-photon emission at leading and subleading order in the photon energy is the content of the Low--Burnett--Kroll (LBK) theorem~\cite{Low:1958sn,Burnett:1967km},
recast in modern times in helicity-amplitude and asymptotic-symmetry language~\cite{Casali:2014xpa,Luo:2014wea,Strominger:2017zoo}.
The cancellation of collinear singularities upon summing over degenerate initial and final states is described by the Kinoshita--Lee--Nauenberg (KLN) theorem~\cite{Kinoshita:1962ur,Lee:1964is}.
Faddeev and Kulish addressed the infrared problem of the QED $S$-matrix by dressing charged states with soft photons~\cite{Kulish:1970ut}.

At leading order in the soft expansion,  the BN/YFS cancellation removes the regulator-dependent soft singularities from the real--virtual sum. The remaining common scalar factor cancels in the trace-normalized helicity matrix~\cite{Carney:2017jut,Gu:2025ijz}. Collinear singularities, on the other hand, cancel only in rates summed over degenerate states. The coherence between different helicities is not protected by this cancellation, because a collinear photon carries information on the helicity of the fermion that emits it.

From an information-theoretic perspective, photons below a detector's energy resolution can carry information about the hard particles. Summing over these unobserved photons can turn an initially pure hard-particle state into a mixed state~\cite{Carney:2017jut,Rey:2026yaa}. We refer to this loss of purity as \emph{decoherence}.
Previous studies have considered decoherence induced by soft photons between outgoing states with different hard momenta~\cite{Carney:2017jut}.
In this case, the two momentum configurations have different leading soft factors.
Tracing over unresolved photons reduces the coherence between these states.
The amount of decoherence depends on the photon energy resolution~\cite{Fukuyama:2026gqo}.

In this work we keep the hard momenta fixed and study how soft-photon-induced decoherence affects the quantum correlations between the outgoing fermions.
These correlations are encoded in the helicity density matrix, which is accessible through spin tomography.
Since the leading soft factor is independent of helicity, the first contribution to decoherence arises from the subleading soft theorem.

Decoherence induced by collinear radiation has been studied for fermion-pair spin states~\cite{Aoude:2025ovu}. For energetic fermions, soft-collinear effective theory (SCET)~\cite{Bauer:2000ew,Bauer:2000yr,Bauer:2001yt,Beneke:2002ph,Becher:2014oda} has been used to describe collinear radiation as a quantum channel and resum its logarithms~\cite{Gu:2025ijz}. The effects of energetic final-state radiation on spin entanglement have also been investigated~\cite{Aoude:2026eeg,Cheng:2026zfb}. A quadratic dependence on a soft-gluon energy cut has also been derived for recoil-induced spin decoherence in heavy-quark production~\cite{Agrawal:2026zwa}. We instead keep the hard momenta fixed and calculate which helicity coherences acquire a collinear logarithm from unresolved soft photons, together with the finite angular terms.

Specifically, we calculate soft-photon-induced decoherence in the scattering of a charged and a neutral fermion through a vector--vector contact interaction, treating both massless and massive fermions.
For this four-fermion interaction, the soft expansion of the tree-level amplitude for single-photon emission terminates at subleading order when the hard momenta are held fixed.
We sum over photons with energies below the energy resolution $\Delta E$ at next-to-leading order in perturbation theory.
A spin-tomography measurement with this photon selection probes the normalized pair state after the unobserved photons have been traced out. A change in its entanglement need not signal a loss of purity: a coherent correction to the hard amplitude can also change the entanglement.

In $2\to2$ scattering, there are four possible helicity configurations for the two outgoing fermions.
We find that the loss of coherence between any two of them starts at order $(\Delta E/E_{\rm c})^2$, where $E_{\rm c}$ is the energy of the charged fermion.
For massless fermions, a single collinear logarithm enhances this loss at one loop only when the charged fermion has different helicities in the two amplitudes.
Interestingly, a finite loss of coherence persists even when only the helicity of the neutral fermion differs.
In this case, the two states differ by one unit of angular momentum along the beam, and their hard scattering amplitudes have different angular dependences.
At subleading order, the photon probes this difference through its coupling to the angular momentum of the charged fermion.

For massless fermions, the four helicity configurations fall into two sectors according to whether the two fermions have equal or opposite helicities.
If the incident state lies entirely within either sector, the unresolved photons damp the interference between the two helicity configurations without changing their relative probabilities.
In quantum information, this is known as a \emph{phase-damping channel}.
If the incident state spans both sectors, the relative populations can also change after the event selection.
In either case, the spin density matrix of the fermion pair is obtained from the familiar incoherent sum over unobserved final states of the photon field.
For each such state, the scattering amplitude defines an operator acting on the fermion spins, known as a \emph{Kraus operator}.

At high energies the coefficient of the collinear logarithm is the same for an angular cutoff and a fermion mass. The finite terms, in contrast, depend on the choice of the collinear regulator.
For massive fermions a photon emitted within the dead cone~\cite{Dokshitzer:1991fd} can flip the helicity of the charged fermion. At high energy the flip probability integrated over photon directions is independent of the mass to leading order in the mass-to-energy ratio~\cite{Lee:1964is,Falk:1993tf}.
This helicity-flip radiation is absent for massless fermions, so that the massless limit of the massive result is not the massless result, as was found earlier for the polarization of quarks produced in $e^+e^-$ annihilation~\cite{Korner:1993dy}.
The helicity density matrix is therefore finite at this order, but it is not independent of the collinear regulator.

The paper is organized as follows.
In Sec.~\ref{sec:massless} we compute the spin density matrix for massless fermions and relate the loss of coherence to purity and entanglement.
In Sec.~\ref{sec:massive} we extend the analysis to massive fermions, where the mass of the charged fermion replaces the angular cutoff as the collinear regulator.
We conclude in Sec.~\ref{sec:conclusions}.
The angular integrals are collected in App.~\ref{app:integrals}. Appendix~\ref{app:order_omega} shows why the one-photon tree amplitude terminates at order $\omega^0$ at fixed hard momenta. The cancellation of the soft divergence is shown in App.~\ref{app:rv_cancel}.

\section{Massless fermions: cone-regulated soft decoherence}
\label{sec:massless}

\subsection{Setup}
\label{sec:setup}

\begin{figure}[htbp]
\centering
\begin{tikzpicture}[xscale=0.50,yscale=0.50,baseline=(current bounding box.center)]
  \coordinate (va) at (0,0);
  \coordinate (n) at (-3.0, 1.8);     %
  \coordinate (p) at (-3.0, -1.8);    %
  \coordinate (np) at (2.0, 1.2);     %
  \coordinate (pp) at (2.0, -0.8);    %
  \draw[fermion] (n) -- (va);
  \draw[chargedfermion] (va) -- (pp);
  \draw[chargedfermion] (p) -- (va);
  \draw[fermion] (va) -- (np);
  \coordinate (vc) at (5.4,0);
  \coordinate (cnp) at (3.4, 1.2);
  \coordinate (cpp) at (3.4, -0.8);
  \coordinate (en) at (8.4, 1.8);
  \coordinate (ep) at (8.4, -1.8);
  \draw[fermion] (cnp) -- (vc);
  \draw[chargedfermion] (vc) -- (ep);
  \draw[chargedfermion=0.77] (cpp) -- (vc);
  \draw[fermion] (vc) -- (en);
  \draw[cut] (2.7, 2.4) -- (2.7, -2.4);
  \coordinate (pv1) at (-1.5, -0.9);
  \coordinate (pv2) at (6.9, -0.9);
  \node[vertex] at (pv1) {};
  \node[vertex] at (pv2) {};
  \draw[photon] (pv1) to[out=-50, in=-130] (pv2);
  \node[above left,font=\footnotesize] at (n) {$1\;(\psi_{\rm n})$};
  \node[below left,font=\footnotesize] at (p) {$2\;(\psi_{\rm c})$};
  \node[above,font=\footnotesize] at (2.0, 1.35) {$3$};
  \node[below,font=\footnotesize] at (2.0, -1.0) {$4$};
  \node[below,font=\footnotesize] at (2.7,-3.0) {(a)};
\end{tikzpicture}
\hspace{0.3cm}
\begin{tikzpicture}[xscale=0.50,yscale=0.50,baseline=(current bounding box.center)]
  \coordinate (va) at (0,0);
  \coordinate (vc) at (5.4,0);
  \coordinate (n) at (-3.0, 1.8);    %
  \coordinate (p) at (-3.0, -1.8);   %
  \coordinate (np) at (2.0, 1.2);    %
  \coordinate (pp) at (2.0, -0.8);   %
  \coordinate (cnp) at (3.4, 1.2);
  \coordinate (cpp) at (3.4, -0.8);
  \coordinate (en) at (8.4, 1.8);
  \coordinate (ep) at (8.4, -1.8);
  \draw[fermion] (n) -- (va);
  \draw[chargedfermion] (va) -- (pp);
  \draw[chargedfermion] (p) -- (va);
  \draw[fermion] (va) -- (np);
  \draw[fermion] (cnp) -- (vc);
  \draw[chargedfermion] (vc) -- (ep);
  \draw[chargedfermion=0.77] (cpp) -- (vc);
  \draw[fermion] (vc) -- (en);
  \draw[cut] (2.7, 2.4) -- (2.7, -2.4);
  \coordinate (pv1) at ($(va)!0.6!(pp)$);
  \coordinate (pv2) at ($(cpp)!0.4!(vc)$);
  \node[vertex] at (pv1) {};
  \node[vertex] at (pv2) {};
  \draw[photon] (pv1) -- (pv2);
  \node[above left,font=\footnotesize] at (n) {$1\;(\psi_{\rm n})$};
  \node[below left,font=\footnotesize] at (p) {$2\;(\psi_{\rm c})$};
  \node[above,font=\footnotesize] at (2.0, 1.35) {$3$};
  \node[below,font=\footnotesize] at (2.0, -1.0) {$4$};
  \node[below,font=\footnotesize] at (2.7,-3.0) {(b)};
\end{tikzpicture}
\hspace{0.3cm}
\begin{tikzpicture}[xscale=0.50,yscale=0.50,baseline=(current bounding box.center)]
  \coordinate (va) at (0,0);
  \coordinate (vc) at (5.4,0);
  \coordinate (n) at (-3.0, 1.8);    %
  \coordinate (p) at (-3.0, -1.8);   %
  \coordinate (np) at (2.0, 1.2);    %
  \coordinate (pp) at (2.0, -0.8);   %
  \coordinate (cnp) at (3.4, 1.2);
  \coordinate (cpp) at (3.4, -0.8);
  \coordinate (en) at (8.4, 1.8);
  \coordinate (ep) at (8.4, -1.8);
  \draw[fermion] (n) -- (va);
  \draw[chargedfermion] (va) -- (pp);
  \draw[chargedfermion] (p) -- (va);
  \draw[fermion] (va) -- (np);
  \draw[fermion] (cnp) -- (vc);
  \draw[chargedfermion] (vc) -- (ep);
  \draw[chargedfermion=0.77] (cpp) -- (vc);
  \draw[fermion] (vc) -- (en);
  \draw[cut] (2.7, 2.4) -- (2.7, -2.4);
  \coordinate (pv1) at ($(va)!0.6!(pp)$);
  \coordinate (pv2) at (6.9, -0.9);
  \node[vertex] at (pv1) {};
  \node[vertex] at (pv2) {};
  \draw[photon] (pv1) to[out=-45, in=-135] (pv2);
  \node[above left,font=\footnotesize] at (n) {$1\;(\psi_{\rm n})$};
  \node[below left,font=\footnotesize] at (p) {$2\;(\psi_{\rm c})$};
  \node[above,font=\footnotesize] at (2.0, 1.35) {$3$};
  \node[below,font=\footnotesize] at (2.0, -1.0) {$4$};
  \node[below,font=\footnotesize] at (2.7,-3.0) {(c)};
\end{tikzpicture}
\caption{Cut diagrams for real soft-photon emission at NLO.
The four-fermion contact vertex is drawn as crossed fermion lines.
The dashed line denotes the on-shell cut, separating the amplitude (left) from the conjugate amplitude (right).
The charged line (legs 2 and 4) is thick, and the neutral line (legs 1 and 3) is thin. The photon crosses the cut. In (a) and (b) it attaches to the same leg on each side, leg 2 and leg 4 respectively. In (c) it attaches to leg 4 on the amplitude side and leg 2 on the conjugate side. We also include the conjugate interference.\label{fig:fdre3}}
\end{figure}
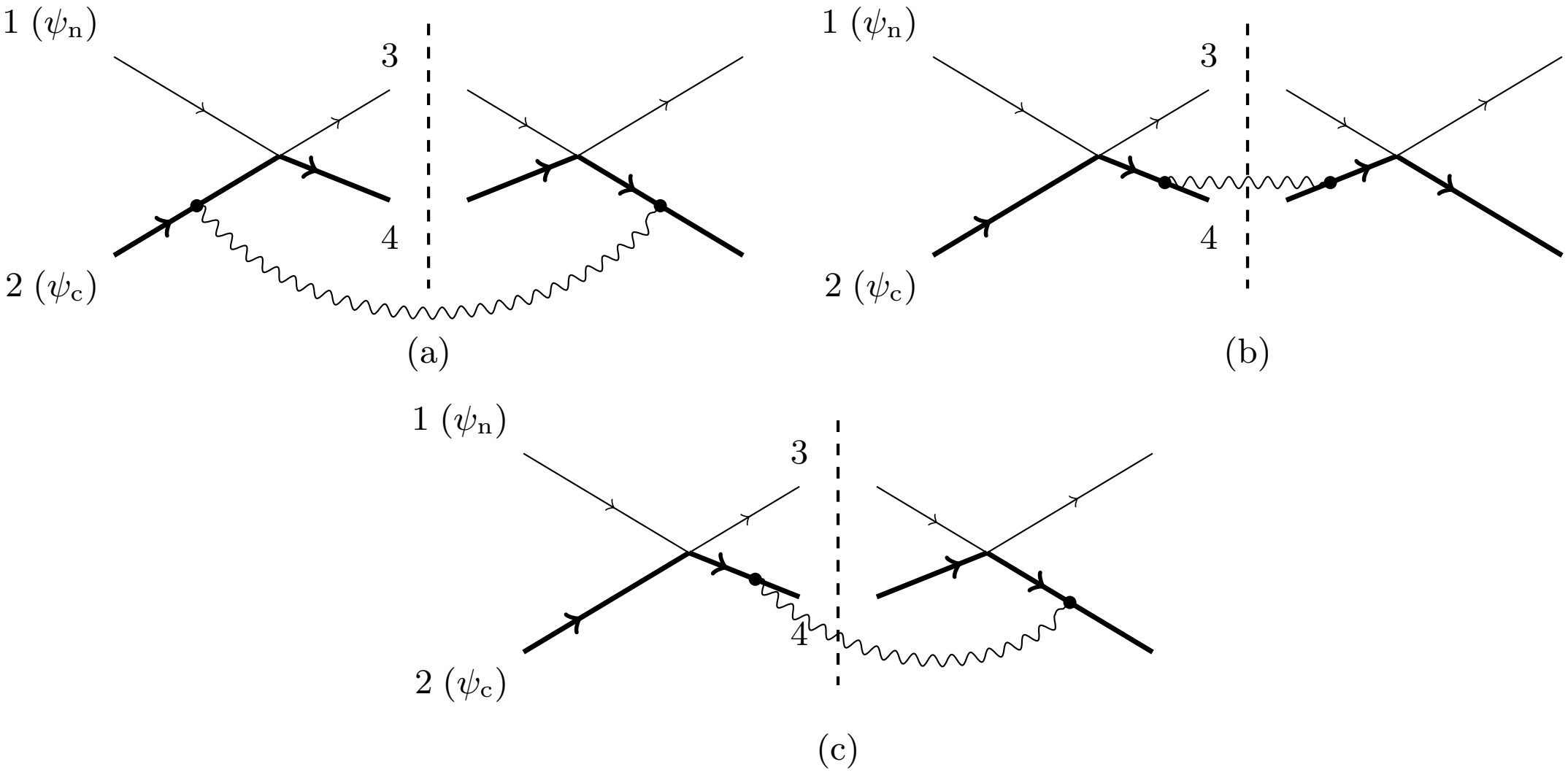

\paragraph{Process and Lagrangian.}
We consider a massless charged fermion scattering off a massless neutral fermion through a four-fermion contact interaction:
\begin{equation}\label{eq:process}
\psi_{\rm n}(p_1)\,\psi_{\rm c}(p_2)\;\to\;\psi_{\rm n}(p_3)\,\psi_{\rm c}(p_4)\;[+\,\gamma(q,\lambda)],
\end{equation}
where $\psi_{\rm c}$ is a Dirac fermion of unit charge and $\psi_{\rm n}$ is neutral.
The photon in brackets, which is present in the real emission, has momentum $q$, helicity $\lambda=\pm$ and energy $\omega$.
We denote by $\sqrt s\equiv \sqrt{(p_1+p_2)^2}=\sqrt{2\,p_1\!\cdot\!p_2}$ the centre-of-mass (CM) energy and work in the CM frame. For tree-level $2\to2$ scattering, the neutral and charged fermions have equal CM energies, $E_{\rm n}=E_{\rm c}\equiv E$, and $s=4E^2$.
The detector has an energy resolution $\Delta E\ll\sqrt s$, and a photon with $\omega<\Delta E$ is not resolved.
The hard process is mediated by the operator
\begin{equation}\label{eq:VV_op}
\hat O_{VV} = \frac{C}{\Lambda^2}\,(\bar\psi_{\rm n}\,\gamma^\mu\,\psi_{\rm n})(\bar\psi_{\rm c}\,\gamma_\mu\,\psi_{\rm c}),
\end{equation}
where $C$ is a dimensionless coefficient and $\Lambda$ is the scale of the interaction, so that the Lagrangian is
\begin{equation}\label{eq:lagrangian}
\lag = \bar\psi_{\rm n}\,i\slashed\partial\,\psi_{\rm n} + \bar\psi_{\rm c}\,(i\slashed\partial - g\slashed A)\,\psi_{\rm c} - \tfrac14 (F_{\mu\nu})^2 + \hat O_{VV},
\end{equation}
with $g\equiv e\simeq 0.303$ the QED coupling.
The photon couples only to $\psi_{\rm c}$, that is, to legs~$2$ and~$4$, and QED enters only through the radiative corrections on this line, real and virtual, and not through the hard process.
In Fig.~\ref{fig:fdre3} we show the three cut diagrams for the real emission.

\paragraph{Hard scattering and helicity configurations.}
We use the same labels for the incoming and outgoing helicity bases, with the neutral fermion listed first:
\begin{equation}\label{eq:XYWZ_def}
|x\rangle\equiv|{-}{+}\rangle,\qquad
|y\rangle\equiv|{+}{-}\rangle,\qquad
|w\rangle\equiv|{-}{-}\rangle,\qquad
|z\rangle\equiv|{+}{+}\rangle.
\end{equation}
Here the first sign is the helicity of the neutral fermion (leg~1 or~3) and the second that of the charged fermion (leg~2 or~4). All helicities are the physical helicities of the particles.
The vector interaction conserves the chirality of each fermion line, and for massless fermions chirality and helicity coincide.
The helicity of each fermion is therefore conserved: legs~$1$ and~$3$ have the same helicity, and so do legs~$2$ and~$4$.
The four configurations span the helicity space of the outgoing fermions, $\mathcal H=\mathcal H_2\otimes\mathcal H_2$, where each $\mathcal H_2$ is the two-dimensional helicity space of one fermion, and we write matrices on $\mathcal H$ in the order $(x,y,w,z)$.
In this basis the four maximally entangled Bell states are
\begin{align}
|\Phi^\pm\rangle &= \tfrac{1}{\sqrt{2}}\big(|z\rangle\pm|w\rangle\big)
= \tfrac{1}{\sqrt{2}}\big(|{+}{+}\rangle\pm|{-}{-}\rangle\big),\label{eq:bell_phi}\\
|\Psi^\pm\rangle &= \tfrac{1}{\sqrt{2}}\big(|x\rangle\pm|y\rangle\big)
= \tfrac{1}{\sqrt{2}}\big(|{-}{+}\rangle\pm|{+}{-}\rangle\big).\label{eq:bell_psi}
\end{align}
We refer to the subspaces spanned by $\{|x\rangle,|y\rangle\}$ and by $\{|w\rangle,|z\rangle\}$, in which the two fermions have opposite and equal helicities, as the $(x,y)$ and the $(w,z)$ sectors.
The states $|\Psi^\pm\rangle$ lie in the first and $|\Phi^\pm\rangle$ in the second.
A superposition of one configuration from each sector, such as $(|x\rangle+|w\rangle)/\sqrt{2}$, is separable, since the two configurations share the helicity of one fermion.

The tree amplitude is the contraction of the two vector currents in Eq.~\eqref{eq:VV_op}. Since each fermion conserves its helicity, only four helicity amplitudes are nonzero. We denote by $\mathcal M^{(0)}_\alpha$ the tree amplitude for configuration $\alpha\in\{x,y,w,z\}$.
Let $\Theta$ be the angle between the momenta of legs 1 and 3, and write $\hat c_\Theta=\cos(\Theta/2)$.
Using the tree-level helicity amplitudes derived in Appendix~\ref{app:cm_setup} and the kinematic relation $2p_1\!\cdot p_4=s\cos^2(\Theta/2)=s\hat c_\Theta^2$, we obtain
\begin{equation}\label{eq:tree_magnitudes}
|\mathcal M^{(0)}_x|=|\mathcal M^{(0)}_y|
=\hat c_\Theta^2\,|\mathcal M^{(0)}_w|=\hat c_\Theta^2\,|\mathcal M^{(0)}_z|.
\end{equation}

\paragraph{Unresolved-photon phase space.}
We choose the $z$ axis along leg~1 and the $xz$ plane as the scattering plane (see App.~\ref{app:cm_setup}). The incoming charged leg~2 travels along $-\hat z$. The polar and azimuthal angles of legs~3 and~4 are $(\Theta,0)$ and $(\pi-\Theta,\pi)$, respectively.
We write the photon momentum as $q^\mu=\omega\hat q^\mu$, with $\hat q^\mu=(1,\hat n)$. The direction $\hat n$ has polar and azimuthal angles $(\theta,\phi)$ and makes an angle $\theta_i$ with charged leg $i=2,4$.

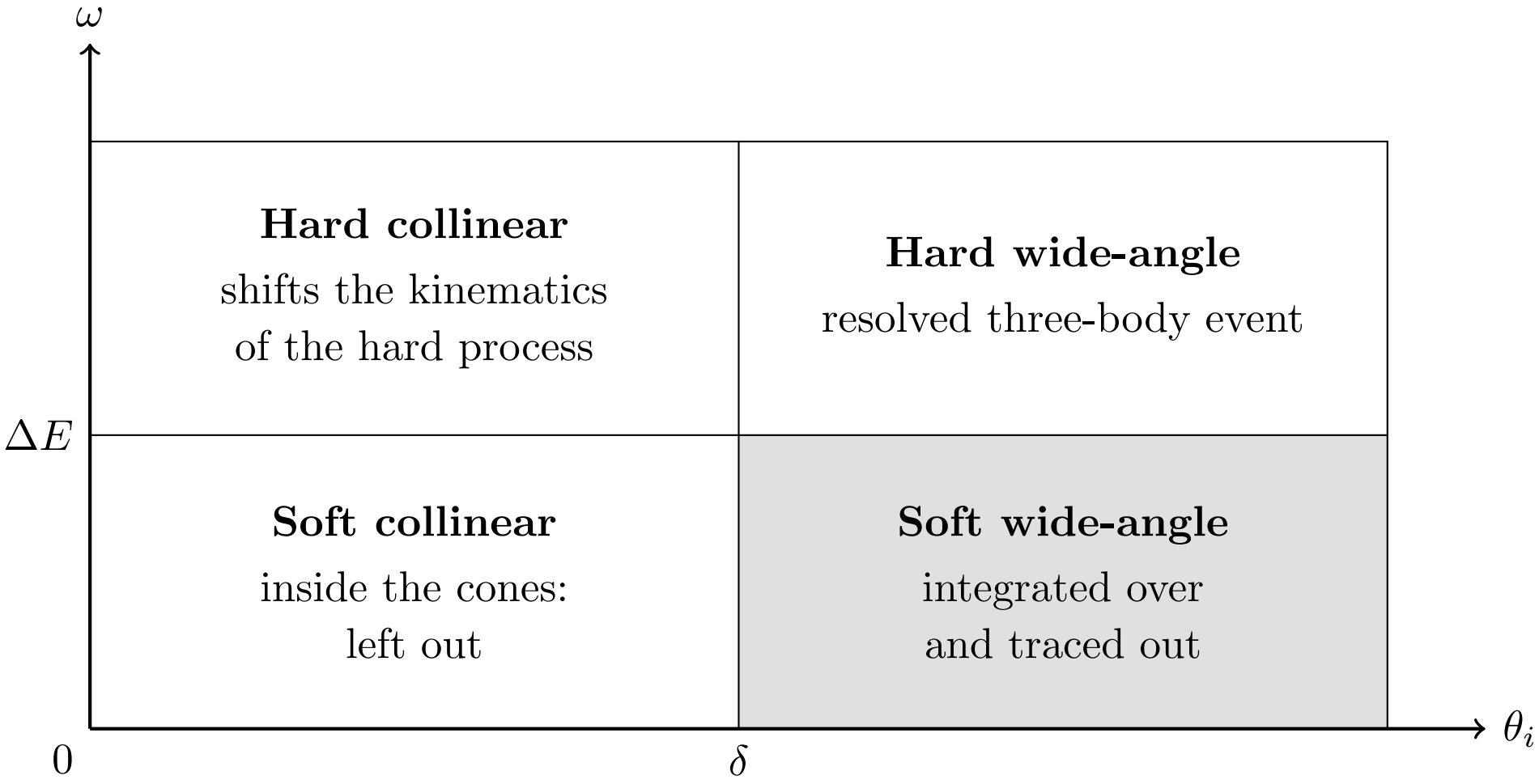
\begin{figure}[t]
\centering
\begin{tikzpicture}[font=\small]
  \def\xd{5.3}\def\xm{10.6}
  \def\ye{2.4}\def\ym{4.8}
  \fill[black!12] (\xd,0) rectangle (\xm,\ye);
  \draw (\xd,0) -- (\xd,\ym);
  \draw (0,\ye) -- (\xm,\ye);
  \draw (\xm,0) -- (\xm,\ym) -- (0,\ym);
  \draw[->,thick] (0,0) -- (\xm+0.8,0) node[right] {$\theta_i$};
  \draw[->,thick] (0,0) -- (0,\ym+0.8) node[above] {$\omega$};
  \node[below left] at (0,0) {$0$};
  \node[below] at (\xd,0) {$\delta$};
  \node[left] at (0,\ye) {$\Delta E$};
  \node[align=center] at (2.65,3.6) {\textbf{Hard collinear}\\[2pt] shifts the kinematics\\ of the hard process};
  \node[align=center] at (7.95,3.6) {\textbf{Hard wide-angle}\\[2pt] resolved three-body event};
  \node[align=center] at (2.65,1.2) {\textbf{Soft collinear}\\[2pt] inside the cones:\\ left out};
  \node[align=center] at (7.95,1.2) {\textbf{Soft wide-angle}\\[2pt] integrated over\\ and traced out};
\end{tikzpicture}
\caption{The four regions of the photon phase space, in the energy $\omega$ of the photon and its angle $\theta_i$ to the nearer of the two charged legs (not to scale). Here $\Delta E$ is the detector's energy resolution, and $\delta$ is the half-opening angle of the cone excluded around each charged leg. In the real-emission contribution to the fermion spin density matrix, we trace over photons in the shaded region: $\omega<\Delta E$ and outside both cones.}
\label{fig:phase_space_partition}
\end{figure}

To regulate the collinear singularity of the massless charged fermion, we exclude a small cone around each charged leg. We integrate over the remaining photon directions, $\Omega_{\rm reg}$, defined in App.~\ref{app:cm_setup}.
We take the two cones to be symmetric, with the same half-opening angle $\delta\ll1$.
Together with the energy resolution $\Delta E$, the cones divide the photon phase space into the four regions that we show in Fig.~\ref{fig:phase_space_partition}.
We trace over unresolved photons outside both cones and exclude all photons inside them. In taking this trace we neglect the recoil against the unresolved photon: the momenta of the fermions are kept at the values they have at tree level.

Outside the cones the soft divergences of real emission cancel against those of the virtual correction.
Excluding directions within $\delta$ of either charged leg regulates the angular divergence and leaves a logarithm $\ln(1/\delta)$. The energy cut excludes events with a resolved photon, $\omega>\Delta E$. At wide angles such events require the $2\to3$ matrix element, while near a charged leg the recoil changes the fermion momentum.

Here $\delta$ plays the role of a collinear regulator.
We keep $\delta$ small but finite: the collinear logarithm grows as $\delta\to0$, and a fixed-order prediction requires the radiative correction to remain small.
To treat the cone as part of a measurement of the Sterman--Weinberg type~\cite{Sterman:1977wj}, one must specify how photons inside it enter the reconstructed fermion momentum and spin. The prediction then requires matching the real, virtual and collinear contributions for that prescription. Ref.~\cite{Gu:2025ijz} uses SCET to resum collinear logarithms in the evolution of the spin state.
For massive fermions, treated in Sec.~\ref{sec:massive}, the fermion mass replaces $\delta$ as the collinear regulator.

\subsection{Soft factors and density matrix}

In this subsection we compute the helicity density matrix of the outgoing fermions at next-to-leading order in perturbation theory, including the virtual one-loop correction and the real emission of a photon with energy $\omega<\Delta E$.
We apply the soft theorem~\cite{Low:1958sn,Burnett:1967km,DelDuca:1990gz,Weinberg:1965nx,Casali:2014xpa,Luo:2014wea} to calculate the real emission. In the virtual correction we separate the soft part of the loop integration, in which the  photon has an energy below $Q\sim\sqrt s$, and keep the rest as a remainder.
The soft divergences cancel between the two corrections (see App.~\ref{app:rv_cancel}).

\paragraph{Soft factors.}
The amplitude for the emission of a soft photon of momentum $q$, energy $\omega\equiv q^0$ and polarization $\varepsilon$ is related to the amplitude without the photon by the soft theorem:
\begin{equation}\label{eq:soft_theorem}
\mathcal M_{n+1}(q,\varepsilon)
=\big[S^{(0)}+S^{(1)}\big]\;\mathcal M_n+\mathcal O(\omega),
\end{equation}
where the leading soft factor $S^{(0)}$ scales as $\omega^{-1}$ and the subleading soft factor $S^{(1)}$ as $\omega^0$.
In our process only legs~$2$ and~$4$ are charged, and in terms of their physical momenta the leading soft factor is
\begin{equation}\label{eq:S0_def}
S^{(0)}
=g\left(\frac{p_4\cdot\varepsilon}{p_4\cdot q}-\frac{p_2\cdot\varepsilon}{p_2\cdot q}\right),
\end{equation}
the relative sign being that between the emission from an outgoing and from an incoming charge.
It is a universal factor, which depends on the momenta of the charged legs and on the photon, and not on the helicities of the fermions or on the hard interaction.
The subleading soft factor acts on the hard amplitude as an operator,
\begin{equation}\label{eq:S1_def}
S^{(1)}=-ig\,\varepsilon_\mu q_\nu\left(\frac{J_4^{\mu\nu}}{p_4\cdot q}+\frac{J_2^{\mu\nu}}{p_2\cdot q}\right),
\end{equation}
where $J_i^{\mu\nu}$ is the angular momentum of leg~$i$. Its orbital and spin generators in the Dirac representation are defined by
\begin{equation}\label{eq:soft_generators}
\begin{gathered}
J_i^{\mu\nu}=L_i^{\mu\nu}+\Sigma_i^{\mu\nu},\\
\displaystyle L_i^{\mu\nu}=i\!\left(p_i^\mu\frac{\partial}{\partial p_{i\nu}}-p_i^\nu\frac{\partial}{\partial p_{i\mu}}\right),\qquad
\Sigma^{\mu\nu}=\frac{i}{4}[\gamma^\mu,\gamma^\nu].
\end{gathered}
\end{equation}
Here $L_i^{\mu\nu}$ differentiates the hard amplitude with respect to $p_i$, while $\Sigma_i^{\mu\nu}$ acts on the external spinor of that leg.
The two legs enter with the same sign, because the relative sign in $S^{(0)}$, Eq.~\eqref{eq:S0_def}, is compensated by that of the photon momentum, which is added to the momentum of the outgoing leg and subtracted from that of the incoming one.

For a photon of helicity $\lambda=\pm$ the leading soft factor $S^{(0)}_\lambda$ multiplies the tree amplitude, whereas the subleading operator $S^{(1)}_\lambda$ acts on it. For each nonzero tree amplitude we define the number $S^{(1)}_{\lambda,\alpha}$ by
\begin{equation}\label{eq:S1_channel}
S^{(1)}_\lambda\!\left[\mathcal M^{(0)}_\alpha\right]
=S^{(1)}_{\lambda,\alpha}\,\mathcal M^{(0)}_\alpha\,,
\qquad \alpha\in\{x,y,w,z\}\,.
\end{equation}
The eight functions are derived in App.~\ref{app:s0_cm}, where the tree amplitudes and the operators $S^{(1)}_\lambda$ take a simple form in spinor-helicity notation.
The amplitude for the emission of a soft photon of helicity $\lambda$ in configuration $\alpha$ is then
\begin{equation}\label{eq:M_radiative}
\mathcal M_{\lambda,\alpha}
= \bigl(S^{(0)}_\lambda + S^{(1)}_{\lambda,\alpha}\bigr)\,\mathcal M^{(0)}_\alpha\,.
\end{equation}
For the contact interaction at fixed hard momenta, Eq.~\eqref{eq:M_radiative} is exact. The photon couples only to the two external charged legs, and the Dirac equation reduces each diagram to terms of order $\omega^{-1}$ and $\omega^0$.
The same truncation holds for any local four-fermion interaction without derivatives, provided the electromagnetic coupling is minimal (see App.~\ref{app:order_omega}).
While a general hard process can also give terms of order $\omega$ and higher, here only the terms of order $\omega^0$ distinguish the four helicity configurations.

\paragraph{Incoming and outgoing states.}
Since the vector interaction preserves helicity on each massless fermion line, the incoming helicities uniquely determine the outgoing fermion helicities. To study how soft radiation affects the off-diagonal elements of the outgoing helicity density matrix, we take the incoming state to be a coherent superposition of helicity configurations,
\begin{equation}\label{eq:psi_in}
|\Psi_{\rm in}\rangle=\sum_\alpha c_\alpha\,|\alpha\rangle\,,\qquad
\sum_\alpha |c_\alpha|^2=1\,.
\end{equation}
For events with no resolved photon the outgoing state, before normalization, is
\begin{equation}\label{eq:psi_out_expansion}
|\Psi_{\rm out}\rangle
=\sum_\alpha c_\alpha|\alpha\rangle\otimes
\left[\mathcal M_\alpha|0\rangle
+\sum_{\lambda=\pm}\int_{\omega<\Delta E}\!d\Phi_q\,
\mathcal M_{\lambda,\alpha}\,|q,\lambda\rangle+\cdots\right]\,.
\end{equation}
Here $|0\rangle$ denotes the zero-photon state. The zero-photon amplitude $\mathcal M_\alpha$ includes the virtual correction, whereas $\mathcal M_{\lambda,\alpha}$ is the tree amplitude for one photon in Eq.~\eqref{eq:M_radiative}. We integrate its phase space $d\Phi_q$ outside both cones. 

The ellipsis denotes states with two or more unresolved photons. States with different photon numbers are orthogonal, so their contributions add when we trace over the photons. The $n$-photon contribution starts at relative order $g^{2n}$. Thus only the zero-photon and one-photon sectors enter at NLO.

At tree level the zero-photon term of Eq.~\eqref{eq:psi_out_expansion} gives the outgoing spin state
\begin{equation}\label{eq:psi_out_def}
|\hat\Psi_{\rm out}^{(0)}\rangle=\sum_\alpha c_\alpha^{(0)}|\alpha\rangle\,,\qquad
c_\alpha^{(0)}=\frac{c_\alpha\mathcal M^{(0)}_\alpha}{\sqrt{\mathcal N}}\,,\qquad
\mathcal N=\sum_\alpha |c_\alpha\mathcal M^{(0)}_\alpha|^2\,.
\end{equation}
Unlike the incoming coefficients $c_\alpha$, the outgoing coefficients $c_\alpha^{(0)}$ include the hard amplitudes. We use a hat on a ket of unit norm or a density matrix of unit trace. The tree-level spin density matrices before and after normalization are
\begin{equation}\label{eq:rho0_def}
(\rho_0)_{\alpha\beta}=c_\alpha\mathcal M^{(0)}_\alpha
\bigl(c_\beta\mathcal M^{(0)}_\beta\bigr)^*\,,\qquad
\hat\rho_0=\frac{\rho_0}{\mathcal N}
=|\hat\Psi_{\rm out}^{(0)}\rangle\langle\hat\Psi_{\rm out}^{(0)}|\,.
\end{equation}
At fixed scattering angle, $\mathcal N=\mathrm{Tr}\,\rho_0$ is proportional to the differential tree-level cross section.
At one loop we write
\begin{equation}\label{eq:rho_decomp}
\rho
=
\rho_0+\delta\rho_V+\delta\rho_R+\mathcal O(g^4\rho_0)\,.
\end{equation}
Here $\delta\rho_V$ is the interference of the one-loop amplitude with the tree-level amplitude in the zero-photon sector. The real correction $\delta\rho_R$ is the square of the one-photon amplitude, summed over photon helicities and integrated over unresolved momenta. Both are of relative order $g^2$: the loop has two photon vertices, whereas the one-photon amplitude has one and is squared.

\paragraph{Virtual correction.}
The amplitude without a photon has the form~\cite{Bloch:1937pw,Yennie:1961ad,Weinberg:1965nx}
\begin{equation}\label{eq:M_virtual_split}
\mathcal M_\alpha
=
\bigl(1+\mathcal Z^{(1)}_{\rm IR}\bigr)\mathcal M^{(0)}_\alpha
+\mathcal M^{(1),\rm rem}_\alpha+\mathcal O\!\left(g^4\mathcal M^{(0)}_\alpha\right),
\end{equation}
Here $\mathcal Z^{(1)}_{\rm IR}$ contains the soft divergence integrated over directions outside the cones. It multiplies every tree amplitude by the same factor. We denote the remainder of the one-loop amplitude by $\mathcal M^{(1),{\rm rem}}_\alpha$. Conservation of the vector current makes this remainder ultraviolet finite, but the outside-cone subtraction does not remove all virtual collinear singularities for massless fermions.
Integrating the virtual soft photon up to an energy $Q\sim\sqrt s$ in $d=4-2\epsilon$ dimensions gives
\begin{equation}\label{eq:main_Z_relation}
2\,\mathrm{Re}\,\mathcal Z^{(1)}_{\rm IR}=I_V\left(\frac{1}{2\epsilon}-\ln\frac{Q}{\mu}+\mathcal O(\epsilon)\right),
\qquad
I_V\equiv\frac{1}{2(2\pi)^3}\sum_\lambda\int_{\Omega_{\rm reg}}\!d\Omega_{\hat q}\,\bigl|\omega\,S^{(0)}_\lambda\bigr|^2 ,
\end{equation}
where $I_V$ is the angular coefficient of the virtual pole. Cutting the soft photon propagator gives the squared eikonal current in this integral (see App.~\ref{app:rv_cancel}).

The interference between the tree-level and one-loop amplitudes in Eq.~\eqref{eq:M_virtual_split} gives
\begin{equation}\label{eq:drhoV_soft}
\delta\rho_V
=
2\,\mathrm{Re}\,\mathcal Z^{(1)}_{\rm IR}\,\rho_0
+\delta\rho_V^{\rm rem}\,,
\end{equation}
where $\delta\rho_V^{\rm rem}$ is the interference of the remainder $\mathcal M^{(1),\rm rem}_\alpha$ with the tree amplitude,
\begin{equation}\label{eq:drhoV_fin}
\left(\delta\rho_V^{\rm rem}\right)_{\alpha\beta}
=
c_\alpha\mathcal M^{(0)}_\alpha\bigl(c_\beta\mathcal M_{\beta}^{(1),\rm rem}\bigr)^*
+c_\alpha\mathcal M_{\alpha}^{(1),\rm rem}\bigl(c_\beta\mathcal M_{\beta}^{(0)}\bigr)^* .
\end{equation}

For massless fermions $\delta\rho_V^{\rm rem}$ is also proportional to $\rho_0$.
Indeed, the photon is attached to the charged line only, so that the loop corrects the charged current $\bar u(p_4)\gamma^\mu u(p_2)$ and nothing else.
The most general form of the corrected current contains two structures, $\gamma^\mu$ and the Pauli term $\sigma^{\mu\nu}(p_4-p_2)_\nu$, each with a form factor that depends only on the momentum transfer $t=(p_2-p_4)^2$.
The Pauli term connects fermions of opposite chirality, and it is absent for massless fermions, whose chirality is conserved.
Parity conservation makes the remaining form factor the same for both helicities. The remainder, including its collinear singularities, thus multiplies every tree amplitude by the same factor.
For massive fermions the Pauli term is present, and the remainder is no longer proportional to the tree amplitude, as we will see in Sec.~\ref{sec:massive}.

\paragraph{Real emission.}
The real correction follows from the term with one photon in the outgoing state of Eq.~\eqref{eq:psi_out_expansion}.
Since the emission multiplies the tree amplitude of each configuration by the soft factor, the trace over the photon then results in 
\begin{equation}\label{eq:drhoR_components}
\left(\delta\rho_R\right)_{\alpha\beta}
=
(\rho_0)_{\alpha\beta}\,I_{\alpha\beta}(\Delta E)\,,
\end{equation}
where
\begin{equation}\label{eq:Iab_def}
I_{\alpha\beta}(\Delta E)\equiv\sum_\lambda\int_{\omega<\Delta E}\!\! d\Phi_q\,\big(S^{(0)}_\lambda+S^{(1)}_{\lambda,\alpha}\big)\big(S^{(0)}_\lambda+S^{(1)}_{\lambda,\beta}\big)^*\,,
\end{equation}
and the angular integration runs over the region $\Omega_{\rm reg}$ outside the cones.

We denote the product of the two leading soft factors by $\LxL$, the sum of the two leading--subleading cross terms by $\LxSL$, and the product of the two subleading factors by $\SLxSL$. At fixed photon direction these products scale as $\omega^{-2}$, $\omega^{-1}$ and $\omega^0$, respectively. The phase-space weight $\omega\,d\omega$ then gives a logarithm, a term linear in $\Delta E$, and a term quadratic in $\Delta E$:
\begin{equation}\label{eq:Iab_expansion}
I_{\alpha\beta}(\Delta E)=I^{00}\,L_{\rm IR}(\Delta E)+I^{01}_{\alpha\beta}\,\Delta E+I^{11}_{\alpha\beta}\,\Delta E^2 .
\end{equation}
The $\LxL$ term involves the same angular integral as the virtual pole in Eq.~\eqref{eq:main_Z_relation}. For symmetric cones of half-angle $\delta$ we thus have (see App.~\ref{app:T_full})
\begin{equation}\label{eq:T_main}
I^{00}=I_V=\frac{g^2}{\pi^2}\ln\frac{2\hat s_\Theta}{\delta}+\mathcal O(\delta^2)\,,\qquad
\hat s_\Theta=\sin\frac{\Theta}{2}\,.
\end{equation}
The equality of the two angular integrals is exact. The small-cone expansion holds at fixed scattering angle with $\delta\ll\hat s_\Theta$.
The real-emission energy integral ends at $\Delta E$ and gives
\begin{equation}\label{eq:LIR_split}
L_{\rm IR}(\Delta E)=-\frac{1}{2\epsilon}+\ln\frac{\Delta E}{\mu}+\mathcal O(\epsilon) \ ,
\end{equation}
while the $\LxSL$ and $\SLxSL$ terms are free of soft divergences.

All three coefficients receive contributions from the three cut diagrams of Fig.~\ref{fig:fdre3}, and they are evaluated for symmetric cones in Appendices~\ref{app:T_full}--\ref{app:D_full}.
The $\LxSL$ interference is also universal for all configurations in this process.
Indeed, with the soft factors of App.~\ref{app:s0_cm} we find, for each of the four configurations and at every direction of the photon,
\begin{equation}\label{eq:soft_interference_identity}
\sum_\lambda S^{(0)}_\lambda S^{(1)*}_{\lambda,\alpha}=g^2\left(\frac{1}{p_4\cdot q}-\frac{1}{p_2\cdot q}\right),
\end{equation}
as shown in App.~\ref{app:C_full}: the parts of the terms with $\lambda=+$ and $\lambda=-$ that depend on the configuration cancel, by momentum conservation in the hard process.
The right-hand side is real and carries no index $\alpha$, so that the sixteen coefficients $I^{01}_{\alpha\beta}$ are one and the same number.
With $p_i\cdot q=E\omega\,(1-\cos\theta_i)$ it is
\begin{equation}\label{eq:CXY_universal}
I^{01}_{\alpha\beta}=\frac{g^2}{8\pi^3E}\int_{\Omega_{\rm reg}}\!d\Omega_{\hat q}\left(\frac{1}{1-\cos\theta_4}-\frac{1}{1-\cos\theta_2}\right)=0\,.
\end{equation}
It vanishes for symmetric cones: the two terms of the integrand are the same function of the angle to leg~$4$ and of the angle to leg~$2$, and the region $\Omega_{\rm reg}$ is unchanged when the two legs are exchanged, so that their integrals are equal.

In a general process the linear term need not be the same for all configurations. Since $S^{(0)}$ is universal in every configuration, however, the interference is always the sum of a term that depends only on $\alpha$ and a term that depends only on $\beta$. Each term thus has the tree amplitude on one side of the density matrix. To first order the interference can shift the state vector while preserving its purity.

Finally, the $\SLxSL$ term gives the full correction at order $\Delta E^2$ for this interaction at fixed hard momenta. The angular coefficients $I^{11}_{\alpha\beta}$ form a real symmetric matrix in $(\alpha\beta)$. The matrix is also invariant under reversal of both fermion helicities, which exchanges $x$ with $y$ and $w$ with $z$. In particular, $I^{11}_{xx}=I^{11}_{yy}$ and $I^{11}_{ww}=I^{11}_{zz}$.

To see which entries contain a collinear logarithm, we separate it from the finite part of each coefficient. For narrow symmetric cones, in the order $(x,y,w,z)$, App.~\ref{app:D_full} gives
\begin{equation}\label{eq:DXY_main}
I^{11}_{\alpha\beta}
=\frac{g^2}{4\pi^2E^2}\ln\!\frac{\hat s_\Theta}{\delta}
\begin{pmatrix}
1&0&0&1\\
0&1&1&0\\
0&1&1&0\\
1&0&0&1
\end{pmatrix}_{\!\alpha\beta}
+I^{11,\mathrm{fin}}_{\alpha\beta}(\Theta)+\mathcal O(\delta^2)\,.
\end{equation}
Here $\mathrm{fin}$ denotes the part that remains finite as $\delta\to0$. The logarithm occurs precisely when the charged fermion has the same helicity in the two configurations. For $(x,z)$ and $(y,w)$ the subleading factors have matching pole residues at each charged leg, just as for the diagonal entries (see Table~\ref{tab:residues} in App.~\ref{app:D_full}). Their product grows as $1/\theta_i^2$ and produces a logarithm. For $(x,y)$, $(w,z)$, $(x,w)$ and $(y,z)$ the poles for a given photon helicity occur at different legs. The product then grows at most as $1/\theta_i$, which is integrable.

\paragraph{Cancellation of the soft divergence.}
The $1/\epsilon$ pole of the virtual soft term in Eq.~\eqref{eq:drhoV_soft} cancels against that of the leading real-emission term $I^{00}L_{\rm IR}(\Delta E)\,\rho_0$~\cite{Bloch:1937pw,Yennie:1961ad}. The virtual soft integral extends to $Q$, whereas the photon veto limits the real integral to $\Delta E$. For the interval between these two scales we define the one-loop Sudakov radiator
\begin{equation}\label{eq:R0_def}
R\equiv I^{00}\ln\frac{Q}{\Delta E}\,,\qquad 0<\Delta E<Q.
\end{equation}
Only the virtual term contributes in this interval. At leading order in the soft expansion, it shifts the unnormalized spin density matrix by $-R\rho_0$ (see App.~\ref{app:rv_cancel}). Since $I^{00}$ is an integral of a squared soft factor, $R$ is positive and the veto suppresses the rate by a factor $1-R$ at this order. For narrow cones the collinear logarithm in $I^{00}$ multiplies $\ln(Q/\Delta E)$, giving the Sudakov double logarithm~\cite{Sudakov:1954sw}. At leading logarithmic accuracy the suppression resums to the Sudakov factor $\exp(-R)$.

Putting everything together, the unnormalized density matrix at one loop is
\begin{equation}\label{eq:rho_one_loop}
\rho_{\alpha\beta}
=(\rho_0)_{\alpha\beta}\Bigl[1-R+I^{01}_{\alpha\beta}\,\Delta E+I^{11}_{\alpha\beta}\,\Delta E^2\Bigr]
+\bigl(\delta\rho_V^{\rm rem}\bigr)_{\alpha\beta}
+\mathcal O\bigl(g^4\bigr).
\end{equation}

\paragraph{Normalization.}
The trace of Eq.~\eqref{eq:rho_one_loop} is proportional to the rate for events with no resolved photon. The spin state conditioned on this selection is
\begin{equation}\label{eq:rhohat_def}
\hat\rho\mathrel{=}\frac{\rho}{\mathrm{Tr}\,\rho}\,.
\end{equation}
To see which corrections survive normalization, we expand through order $g^2$.
With $\delta\rho\equiv\delta\rho_V+\delta\rho_R$ we find
\begin{equation}\label{eq:rhohat_expansion}
\hat\rho
=
\frac{\rho_0+\delta\rho}{\mathrm{Tr}(\rho_0+\delta\rho)}
=
\hat\rho_0+\delta\hat\rho+\mathcal O(g^4),
\qquad
\delta\hat\rho
=
\frac{1}{\mathcal N}\left[\delta\rho-(\mathrm{Tr}\,\delta\rho)\,\hat\rho_0\right]\,.
\end{equation}
A correction proportional to the tree matrix drops out: if $\delta\rho=c\,\rho_0$ with the same real factor $c$ for every matrix element, then $\mathrm{Tr}\,\delta\rho=c\,\mathcal N$ and $\delta\hat\rho=0$.

At leading order in the soft expansion, this cancellation holds to all orders in the QED coupling.
At fixed external momenta and charges, the amplitude for emitting any number of soft photons factorizes into the hard amplitude and a product of soft factors, one for each photon~\cite{Yennie:1961ad,Weinberg:1965nx}. Each factor is independent of the fermion helicities.
Since the photon-energy threshold $\Delta E$ and the angular cutoff $\delta$ are the same for all helicity configurations, the real and virtual soft corrections together multiply every entry of the hard density matrix by the same factor~\cite{Carney:2017jut}. Dividing by the trace in Eq.~\eqref{eq:rhohat_def} removes this factor but leaves the hard virtual corrections.\enlargethispage{7pt}

In our one-loop calculation for massless fermions, the Sudakov term $-R\rho_0$ and the virtual remainder $\delta\rho_V^{\rm rem}$ are both proportional to $\rho_0$, including their collinear logarithms or poles. The linear real-emission coefficient is common to all configurations and vanishes for the symmetric cones used here.
The virtual correction thus gives $\delta\hat\rho_V=0$. The entire change in the normalized state comes from the quadratic real-emission term:
\begin{equation}\label{eq:normalized_drhoR_components}
(\delta\hat\rho_R)_{\alpha\beta}
=
\hat\rho_{0,\alpha\beta}\,\bigl(I^{11}_{\alpha\beta}-\bar I^{11}\bigr)\,\Delta E^2,
\qquad
\bar I^{11}\equiv\sum_\gamma\hat\rho_{0,\gamma\gamma}\,I^{11}_{\gamma\gamma}.
\end{equation}
In the average $\bar I^{11}$, each diagonal coefficient $I^{11}_{\gamma\gamma}$ is weighted by the tree-level probability $\hat\rho_{0,\gamma\gamma}=|c_\gamma^{(0)}|^2$ of the outgoing helicity configuration $\gamma$.

\subsection[Coherence, purity and entanglement]{Coherence, purity and entanglement}
\label{sec:kraus}

For any normalized spin density matrix $\hat\rho$, the purity and linear entropy are, respectively,
\begin{equation}\label{eq:purity_dephased}
\mathcal P\equiv\mathrm{Tr}\,\hat\rho^2\,,\qquad \mathcal E_2\equiv1-\mathcal P\,.
\end{equation}
Since the outgoing pair is pure at tree level, $\mathcal P_0=1$. The linear entropy of the pair after tracing over unresolved photons therefore equals its loss of purity, which we use to quantify decoherence.

\paragraph{Coherence between helicity configurations.}
For each populated configuration $\alpha$, write the photon state in square brackets in Eq.~\eqref{eq:psi_out_expansion} as $\mathcal M_\alpha^{(0)}|\Phi_\alpha\rangle$. Tracing over the photons multiplies $(\rho_0)_{\alpha\beta}$ by $\langle\Phi_\beta|\Phi_\alpha\rangle$. Since the outgoing state is pure at tree level, dividing the magnitude of the off-diagonal element $\hat\rho_{\alpha\beta}$ by the geometric mean of the two populations cancels the hard amplitudes and normalizes both photon states. We define the fractional loss of coherence by
\begin{equation}\label{eq:d_def}
d_{\alpha\beta}\equiv
1-\frac{|\hat\rho_{\alpha\beta}|}{\sqrt{\hat\rho_{\alpha\alpha}\hat\rho_{\beta\beta}}}
=1-\bigl|\langle\hat\Phi_\beta|\hat\Phi_\alpha\rangle\bigr|\,.
\end{equation}
The ratio is the degree of coherence, familiar in optics as the maximum fringe visibility~\cite{Zernike:1938}. The more distinguishable the photon states, the larger the loss of coherence~\cite{Stern:1990zz}.\footnote{The same trace over photons enters studies of entanglement between hard particles and soft radiation~\cite{Tomaras:2019sjq,Irakleous:2021ggq}. When two outgoing states differ in their hard momenta, soft photons can distinguish them already at leading order~\cite{Carney:2017jut,Carney:2017oxp}. For a superposition of incoming momenta, the interference also depends on the dressing of the charged states~\cite{Carney:2018ygh}.}

The configurations in Eq.~\eqref{eq:d_def} have the same hard momenta and hence the same leading soft factor.
To see how the subleading terms affect their coherence, we substitute the correction from Eq.~\eqref{eq:normalized_drhoR_components} into Eq.~\eqref{eq:d_def} and expand the ratio to order $g^2$. The common subtraction $\bar I^{11}$ cancels between the numerator and denominator. The diagonal coefficients enter through their average, giving
\begin{equation}\label{eq:chi_def}
\begin{aligned}
d_{\alpha\beta}&=\frac{\Delta E^2}{2}
\bigl(I^{11}_{\alpha\alpha}+I^{11}_{\beta\beta}-2I^{11}_{\alpha\beta}\bigr)\\
&=\frac12\sum_\lambda\int_{\omega<\Delta E}\!d\Phi_q\,
\bigl|S^{(1)}_{\lambda,\alpha}-S^{(1)}_{\lambda,\beta}\bigr|^2\,.
\end{aligned}
\end{equation}
Each pair contributes twice to $\mathrm{Tr}\,\hat\rho^2$. Using unit trace and expanding $(1-d_{\alpha\beta})^2$ therefore gives
\begin{equation}\label{eq:E2_4ch}
\mathcal E_2=4\sum_{\alpha<\beta}p_\alpha p_\beta\,d_{\alpha\beta}+\mathcal O(g^4)\,,
\qquad p_\alpha=\hat\rho_{0,\alpha\alpha}=|c_\alpha^{(0)}|^2\,.
\end{equation}
The tree-level probabilities $p_\alpha$ suffice because $d_{\alpha\beta}$ is already of order $g^2$. To express these outgoing probabilities in terms of the incoming coefficients $c_\alpha$, we use Eq.~\eqref{eq:tree_magnitudes}:
\begin{equation}\label{eq:rhohat0_components}
p_\alpha=\frac{|c_\alpha|^2 w_\alpha}{\sum_\gamma |c_\gamma|^2 w_\gamma}\,,\qquad
w_x=w_y=\hat c_\Theta^4\,,\qquad w_w=w_z=1\,.
\end{equation}

\enlargethispage{17pt}To understand which radiative corrections contribute to the loss of purity in Eq.~\eqref{eq:E2_4ch}, consider the probability of finding the outgoing fermion pair in the subspace orthogonal to its tree-level state.
A coherent shift of the state vector at order $g^2$ contributes to this probability only at order $g^4$, whereas real photon emission, with an amplitude of order $g$, can contribute at order $g^2$.
Since the tree-level state is pure, $\mathbf 1-\hat\rho_0$ projects onto this orthogonal subspace. Expanding Eq.~\eqref{eq:purity_dephased} with Eq.~\eqref{eq:rhohat_expansion} gives
\begin{equation}\label{eq:purity_projection}
\begin{aligned}
\mathcal E_2&=-2\,\mathrm{Tr}(\hat\rho_0\,\delta\hat\rho)+\mathcal O(g^4)\\
&=\frac{2}{\mathcal N}\,\mathrm{Tr}\bigl[(\mathbf 1-\hat\rho_0)\,\delta\rho\bigr]+\mathcal O(g^4)\,.
\end{aligned}
\end{equation}
Thus the loss of purity is twice the probability of leaving the tree state. The projector annihilates the tree state, so the virtual correction drops out, as does every term in Eq.~\eqref{eq:drhoR_components} with a leading soft factor on either side. The remaining $\SLxSL$ term measures the variance of the subleading soft factor over the helicity configurations. With the probabilities in Eq.~\eqref{eq:rhohat0_components},
\begin{equation}\label{eq:soft_variance}
\begin{aligned}
\mathcal E_2
&=2\sum_\lambda\int_{\omega<\Delta E}d\Phi_q\,
\left(\sum_\alpha p_\alpha|S^{(1)}_{\lambda,\alpha}|^2
-\left|\sum_\alpha p_\alpha S^{(1)}_{\lambda,\alpha}\right|^2\right)+\mathcal O(g^4)\\
&=2\sum_{\alpha<\beta}p_\alpha p_\beta
\sum_\lambda\int_{\omega<\Delta E}d\Phi_q\,
\bigl|S^{(1)}_{\lambda,\alpha}-S^{(1)}_{\lambda,\beta}\bigr|^2+\mathcal O(g^4)\,.
\end{aligned}
\end{equation}
The integral in the second line, summed over photon helicities, is $2d_{\alpha\beta}$ by Eq.~\eqref{eq:chi_def}, which recovers Eq.~\eqref{eq:E2_4ch}. The projection in Eq.~\eqref{eq:purity_projection} also applies when emission can flip a helicity, as we will see in Sec.~\ref{sec:massive_structure}.

\paragraph{Helicity dependence of decoherence.}
To determine which pairs contribute a collinear logarithm to the loss of purity, we group the six pairs of configurations according to which fermion helicities differ.
In each of the pairs $(x,y)$ and $(w,z)$, the two configurations differ in the helicities of both the neutral and the charged fermion. The pairs $(x,w)$ and $(y,z)$ differ only in the charged helicity, and $(x,z)$ and $(y,w)$ only in the neutral helicity. For these last two pairs the logarithms of Eq.~\eqref{eq:DXY_main} cancel in the squared difference. For narrow symmetric cones at fixed scattering angle, the integrals of App.~\ref{app:D_full} give, up to terms of order $\delta^2$,
\begin{equation}\label{eq:d_explicit}
d_{\alpha\beta}=\frac{\Delta E^2}{s}
\begin{cases}
 I^{00}+\dfrac{g^2}{\pi^2}F_{\alpha\beta}(\Theta)
 & \text{for }xy,\,wz,\,xw,\,yz\,,\\[5pt]
 \dfrac{g^2}{4\pi^2}\tan^2\dfrac{\Theta}{2}
 & \text{for }xz,\,yw\,,
\end{cases}
\end{equation}
where
\begin{equation}\label{eq:Gamma3_explicit}
\begin{aligned}
F_{xy}&=\tan^2\frac{\Theta}{2}+(\hat c_\Theta^{-4}-1)\ln\hat s_\Theta\,,\qquad F_{wz}=0\,,\\
F_{xw}=F_{yz}&=\frac14\tan^2\frac{\Theta}{2}+(\hat c_\Theta^{-2}-1)\ln\hat s_\Theta\,.
\end{aligned}
\end{equation}

The common logarithm comes from soft photons nearly parallel to either charged leg. When the charged helicities differ, only one of the two subleading factors has a pole at that leg for a given photon helicity (see Table~\ref{tab:residues} in App.~\ref{app:D_full}). Its residue fixes the singular part of their squared difference:
\begin{equation}\label{eq:k3_collinear}
\frac14\bigl|S^{(1)}_{\lambda,\alpha}-S^{(1)}_{\lambda,\beta}\bigr|^2
\simeq\left(\frac{\omega}{2E}\right)^2\bigl|S^{(0)}_\lambda\bigr|^2\,,\qquad \theta_i\to0\,.
\end{equation}
The two helicity-conserving splitting amplitudes differ in magnitude by a fraction $\omega/E$ of the larger one~\cite{Altarelli:1977zs}. This difference also enters the transverse-spin-flip kernel of Ref.~\cite{Dixon:2004qg}. Squaring the fractional difference weights the soft energy measure $d\omega/\omega$ by $(\omega/E)^2$, so only the angular integral gives a logarithm.

The common term in Eq.~\eqref{eq:d_explicit} separates into two equal collinear logarithms and a finite angular term. With $s=4E^2$, Eq.~\eqref{eq:T_main} gives
\begin{equation}\label{eq:leg_depolarization}
\frac{\Delta E^2}{s}I^{00}
=d_2^{\rm coll}+d_4^{\rm coll}
+\frac{g^2\Delta E^2}{\pi^2s}\ln(2\hat s_\Theta)
+\mathcal O\!\left(\frac{g^2\Delta E^2}{s}\delta^2\right)\,.
\end{equation}
We call the contribution from the collinear logarithm of leg $i$ its collinear loss of coherence. In terms of the charge $gQ_i$ and energy $E_i$ of that leg,
\begin{equation}\label{eq:collinear_coherence_loss}
d_i^{\rm coll}\equiv\frac{g^2Q_i^2}{8\pi^2}
\left(\frac{\Delta E}{E_i}\right)^2\ln\frac{1}{\delta}\,.
\end{equation}
Here $Q_i=1$ and $E_i=E_{\rm c}=E$ for both charged legs ($i=2,4$). The finite terms depend on the hard interaction and on the photon directions included in the trace.

For the pairs $(x,z)$ and $(y,w)$, the collinear logarithm cancels, yet a finite loss of coherence remains, as shown in the second line of Eq.~\eqref{eq:d_explicit}. This is striking because the two configurations in each pair differ only in the helicity of the neutral fermion, which does not radiate. How, then, can soft photons distinguish $x$ from $z$?

At leading order in the soft expansion, they cannot. The leading soft factor depends only on the charge and momenta of the radiating fermion, which are the same in both configurations. At subleading order, photon emission also probes how the hard scattering amplitude varies with the scattering angle. At fixed energy, $|\mathcal M_x^{(0)}|$ varies as $\cos^2(\Theta/2)$, whereas $|\mathcal M_z^{(0)}|$ is independent of $\Theta$ (see App.~\ref{app:cm_setup}). The projection of the incoming angular momentum along the beam is $h_1-h_2=-1$ for $x$ and $0$ for $z$, even though the charged fermion has the same helicity in both configurations. The two configurations therefore produce different photon states. Tracing over these states reduces the coherence between $x$ and $z$, as in Eq.~\eqref{eq:d_def}.

\paragraph{Phase-damping channel.}
For a state confined to either $(\alpha,\beta)=(x,y)$ or $(w,z)$, the two diagonal coefficients $I^{11}_{\alpha\alpha}$ and $I^{11}_{\beta\beta}$ are equal. Equation~\eqref{eq:normalized_drhoR_components} then leaves both populations unchanged. The off-diagonal entry is multiplied by $1-d_{\alpha\beta}$.
\enlargethispage{7pt}We can describe this loss of coherence by a random phase flip.
With probability $\Gamma_{\alpha\beta}$, a phase flip reverses the sign of the off-diagonal entry.
With probability $1-\Gamma_{\alpha\beta}$, no flip occurs and the entry remains unchanged.
Averaging over these two outcomes therefore multiplies the entry by $1-2\Gamma_{\alpha\beta}$. Comparing with Eq.~\eqref{eq:chi_def} gives
\begin{equation}\label{eq:p3_explicit}
\Gamma_{\alpha\beta}=\frac{d_{\alpha\beta}}{2}
=\frac{\Delta E^2}{2}\bigl(I^{11}_{\alpha\alpha}-I^{11}_{\alpha\beta}\bigr)\,.
\end{equation}
The squared difference in Eq.~\eqref{eq:chi_def} ensures that $\Gamma_{\alpha\beta}\geq0$, and in the perturbative regime $\Gamma_{\alpha\beta}\ll1$. With $\sigma_3=\mathrm{diag}(1,-1)$ in either ordered basis the one-loop state is
\begin{equation}\label{eq:phase_damp}
\hat\rho=(1-\Gamma_{\alpha\beta})\,\hat\rho_0
+\Gamma_{\alpha\beta}\,\sigma_3\hat\rho_0\sigma_3+\mathcal O(g^4)\,.
\end{equation}
This phase-damping channel~\cite{Nielsen:2012yss} also occurs in the SCET treatment of collinear radiation in Ref.~\cite{Gu:2025ijz}. For a superposition spanning both sectors the diagonal coefficients can differ, so the event selection can also change the relative populations.

\paragraph{Kraus operators.}
In quantum information, Kraus operators describe how a system changes when its environment is traced out~\cite{Kraus:1971nt,Nielsen:2012yss}.
For a system in state $\varrho$ and an environment initially in $|e_0\rangle$, a joint unitary evolution $U$ takes the combined state to $U(\varrho\otimes|e_0\rangle\langle e_0|)U^\dagger$. Tracing over an orthonormal basis $\{|e_i\rangle\}$ of the environment gives the reduced evolution of the system,
\begin{equation}\label{eq:kraus_representation}
\varrho\ \longmapsto\ \sum_i K_i\varrho K_i^\dagger\,,
\qquad K_i=\langle e_i|U|e_0\rangle\,,\qquad \sum_i K_i^\dagger K_i=\mathbf{1}\,.
\end{equation}
Equation~\eqref{eq:kraus_representation} sums over all final states of the environment. Since we select events with no resolved photon, we restrict the sum to the zero-photon state and states containing only unresolved photons. This gives the unnormalized spin density matrix $\rho$ of Eq.~\eqref{eq:rho_one_loop}. Its trace over the outgoing fermion helicities is proportional to the rate for the selected events (see also Ref.~\cite{Aoude:2025ovu}).

At one loop, the zero-photon term contains the tree and virtual amplitudes, while the one-photon emission operator acts on the tree-level outgoing state of the two fermions. Since emission preserves helicity, this operator is diagonal in the helicity basis. For a fixed sector $(\alpha,\beta)$ we suppress the photon energy argument and write
\begin{equation}\label{eq:K_def}
K_{\lambda,\hat q}
=
S^{(0)}_\lambda\,\mathbf{1}
+
\begin{pmatrix}
S^{(1)}_{\lambda,\alpha} & 0\\
0 & S^{(1)}_{\lambda,\beta}
\end{pmatrix}
=
k^0_{\lambda,\hat q}\,\mathbf{1}
+k^3_{\lambda,\hat q}\,\sigma_3\,,
\end{equation}
with
\begin{equation}\label{eq:k3_def}
k^0_{\lambda,\hat q}
=
S^{(0)}_\lambda
+\frac{1}{2}\Big(S^{(1)}_{\lambda,\alpha}+S^{(1)}_{\lambda,\beta}\Big),
\qquad
k^3_{\lambda,\hat q}
=
\frac{1}{2}\Big(S^{(1)}_{\lambda,\alpha}-S^{(1)}_{\lambda,\beta}\Big).
\end{equation}
The identity term acts equally on the two configurations. Only $k^3_{\lambda,\hat q}$ distinguishes them, and the leading soft factor cancels in their difference.

Summing over the unresolved photon states gives the real correction in Eq.~\eqref{eq:drhoR_components},
\begin{equation}\label{eq:drhoR_radiated}
\delta\rho_R
=
\sum_{\lambda=\pm}\int_{\omega<\Delta E}\! d\Phi_q\;
K_{\lambda,\hat q}\,\rho_0\,K_{\lambda,\hat q}^{\dagger}\,.
\end{equation}
Substituting Eq.~\eqref{eq:K_def} into Eq.~\eqref{eq:drhoR_radiated} gives two terms proportional to $\rho_0$ and $\sigma_3\rho_0\sigma_3$, respectively, and two cross terms.
The two terms in Eq.~\eqref{eq:K_def} do not interfere after integration over the region outside the two symmetric cones. The leading soft factor is common to the two configurations and their integrated leading--subleading interference terms agree. The remaining overlap is
\begin{equation}\label{eq:phase_interference_zero}
\sum_\lambda\int_{\omega<\Delta E}\!d\Phi_q\,
 k^0_{\lambda,\hat q} k^{3*}_{\lambda,\hat q}
 =\frac{\Delta E^2}{4}\bigl(I^{11}_{\alpha\alpha}-I^{11}_{\beta\beta}
 -I^{11}_{\alpha\beta}+I^{11}_{\beta\alpha}\bigr)=0\,,
\end{equation}
since the two diagonal entries agree and the overlap is real (see Eq.~\eqref{eq:DXY_main}). The flip probability follows from Eqs.~\eqref{eq:k3_def} and~\eqref{eq:chi_def}:
\begin{equation}\label{eq:Gamma3_integral}
\sum_\lambda\int_{\omega<\Delta E}\!d\Phi_q\,|k^3_{\lambda,\hat q}|^2
=\frac14\sum_\lambda\int_{\omega<\Delta E}\!d\Phi_q\,
 |S^{(1)}_{\lambda,\alpha}-S^{(1)}_{\lambda,\beta}|^2
=\frac{d_{\alpha\beta}}{2}=\Gamma_{\alpha\beta}\,.
\end{equation}
The real correction is therefore
\begin{equation}\label{eq:integrated_map}
\delta\rho_R=
 \left(\sum_\lambda\int_{\omega<\Delta E}\!d\Phi_q\,|k^0_{\lambda,\hat q}|^2\right)\rho_0
 +\Gamma_{\alpha\beta}\,\sigma_3\rho_0\sigma_3\,.
\end{equation}
The phase flip preserves the trace, so
\begin{equation}\label{eq:kraus_real_trace}
\frac{\mathrm{Tr}\,\delta\rho_R}{\mathcal N}
 =\sum_\lambda\int_{\omega<\Delta E}\!d\Phi_q\,|k^0_{\lambda,\hat q}|^2
 +\Gamma_{\alpha\beta}\,.
\end{equation}
The trace subtraction in Eq.~\eqref{eq:rhohat_expansion} removes the entire identity contribution, including its soft pole, and leaves
\begin{equation}\label{eq:kraus_normalized}
\delta\hat\rho_R=\Gamma_{\alpha\beta}\bigl(\sigma_3\hat\rho_0\sigma_3-\hat\rho_0\bigr)\,.
\end{equation}
Thus $\Gamma_{\alpha\beta}$ is the probability of a phase flip in the selected sample, not the probability to emit a photon.

\paragraph{Loss of entanglement due to decoherence.}
We measure the entanglement of the two fermions by the concurrence~\cite{Wootters:1997id},
\begin{equation}\label{eq:wootters_general}
\mathcal C(\hat\rho) \;=\; \max\!\Big(0,\;\sqrt{\lambda_1}-\sqrt{\lambda_2}-\sqrt{\lambda_3}-\sqrt{\lambda_4}\Big)\,,
\end{equation}
where the $\lambda_i$ are the eigenvalues, in decreasing order, of $\hat\rho\,(\sigma_y\otimes\sigma_y)\,\hat\rho^*\,(\sigma_y\otimes\sigma_y)$, and $\sigma_y$ acts on the helicity of one fermion.
For the pure state in Eq.~\eqref{eq:psi_out_def} the concurrence is twice the absolute value of the determinant of its two-by-two matrix of helicity amplitudes,
\begin{equation}\label{eq:pure_concurrence}
\mathcal C_0=2\bigl|c_z^{(0)}c_w^{(0)}-c_x^{(0)}c_y^{(0)}\bigr|\,.
\end{equation}
Within either sector the two hard amplitudes have equal magnitude, so the tree concurrence is $\mathcal C_0=2|c_\alpha c_\beta|$.

After tracing out the photons the state is generally mixed. Within either sector $\sigma_y\otimes\sigma_y$ exchanges $|\alpha\rangle$ and $|\beta\rangle$ up to a common sign, so at most two eigenvalues in Eq.~\eqref{eq:wootters_general} are nonzero:
\begin{equation}\label{eq:concurrence_eigenvalues}
\lambda_\pm=\bigl(\sqrt{\hat\rho_{\alpha\alpha}\hat\rho_{\beta\beta}}\pm|\hat\rho_{\alpha\beta}|\bigr)^2\,.
\end{equation}
Positivity gives $|\hat\rho_{\alpha\beta}|\leq\sqrt{\hat\rho_{\alpha\alpha}\hat\rho_{\beta\beta}}$. The concurrence thus follows directly from the coherence,
\begin{equation}\label{eq:conc_dephased}
\mathcal C=2|\hat\rho_{\alpha\beta}|=(1-2\Gamma_{\alpha\beta})\,\mathcal C_0+\mathcal O(g^4)\,.
\end{equation}
Every entangled tree state in the sector loses the same fraction $2\Gamma_{\alpha\beta}$ of its concurrence.

For a state confined to either the $(x,y)$ or the $(w,z)$ sector, $4p_\alpha p_\beta=\mathcal C_0^2$. Since only one pair contributes to Eq.~\eqref{eq:E2_4ch}, we obtain
\begin{equation}\label{eq:QI_relation}
\mathcal{E}_2 \;=\;2\,\Gamma_{\alpha\beta}\,\mathcal C_0^2+\mathcal O(g^4)
\;=\;\mathcal C_0\,\Delta\mathcal C+\mathcal O(g^4)\,,
\qquad
\Delta\mathcal C\equiv\mathcal C_0-\mathcal C\,.
\end{equation}
The loss of purity $\mathcal E_2$ and the loss of concurrence $\Delta\mathcal C$ both vanish for a single helicity configuration and reach their maxima for the Bell states $|\Psi^\pm\rangle$ in the $(x,y)$ sector and $|\Phi^\pm\rangle$ in the $(w,z)$ sector. Since only the probabilities enter, the relative sign does not affect either loss.

\begin{figure}[htbp]
\centering
\includegraphics[width=\textwidth]{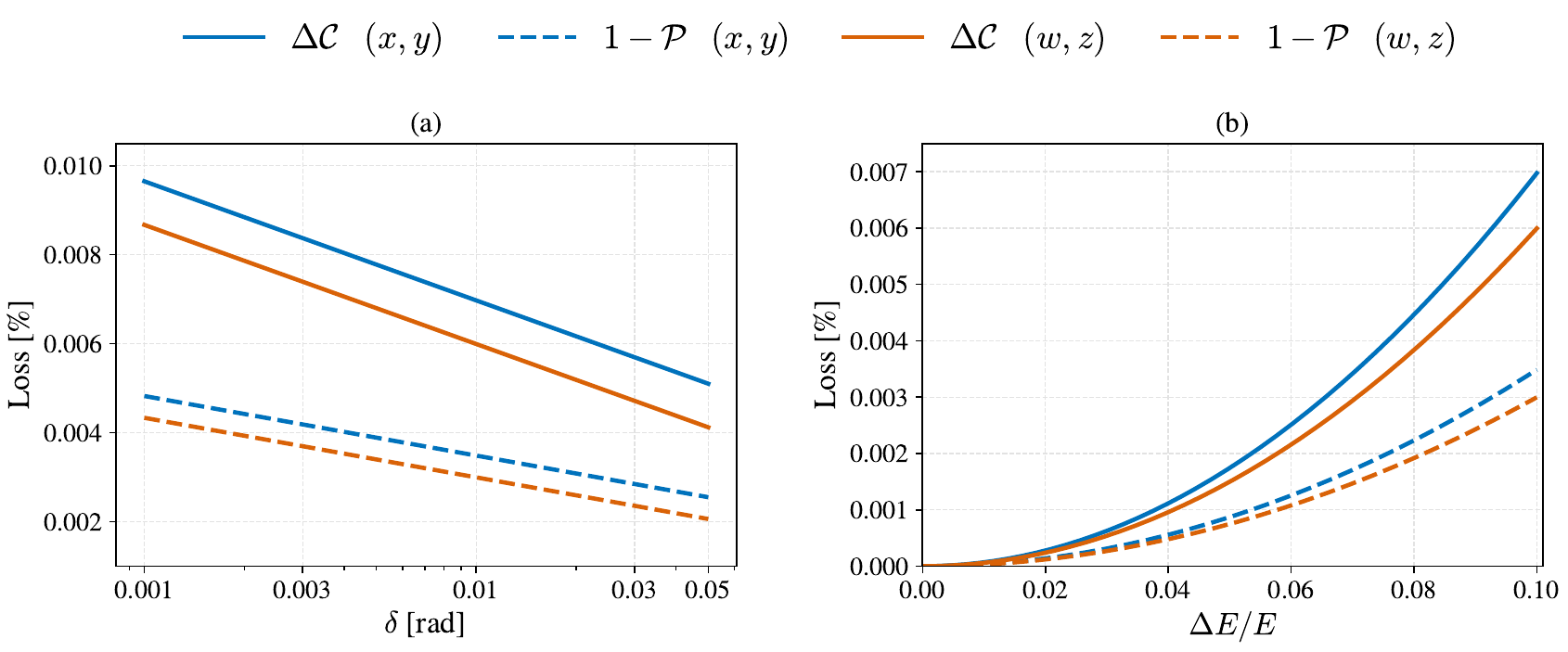}
\caption{Losses of concurrence $\Delta\mathcal C$ and purity $1-\mathcal P$ for $\mathcal C_0=1/2$ at $\Theta=120^\circ$. We vary (a) the cone half-angle at $\Delta E/E=0.1$ and (b) the energy threshold at $\delta=0.01$. The ordinates show the absolute changes multiplied by 100.\label{fig:cut_losses}}
\end{figure}

Figure~\ref{fig:cut_losses} shows both losses for $\mathcal C_0=1/2$, where the loss of purity is half the loss of concurrence. We choose $\Theta=120^\circ$ because the two sectors give nearly coincident curves at $90^\circ$. Narrowing the cones increases both losses logarithmically, whereas doubling the photon-energy threshold from $5\%$ to $10\%$ of the fermion energy quadruples both losses in each sector, as they scale with $\Delta E^2$.

\FloatBarrier

\begin{figure}[htbp]
\centering
\includegraphics[width=\textwidth]{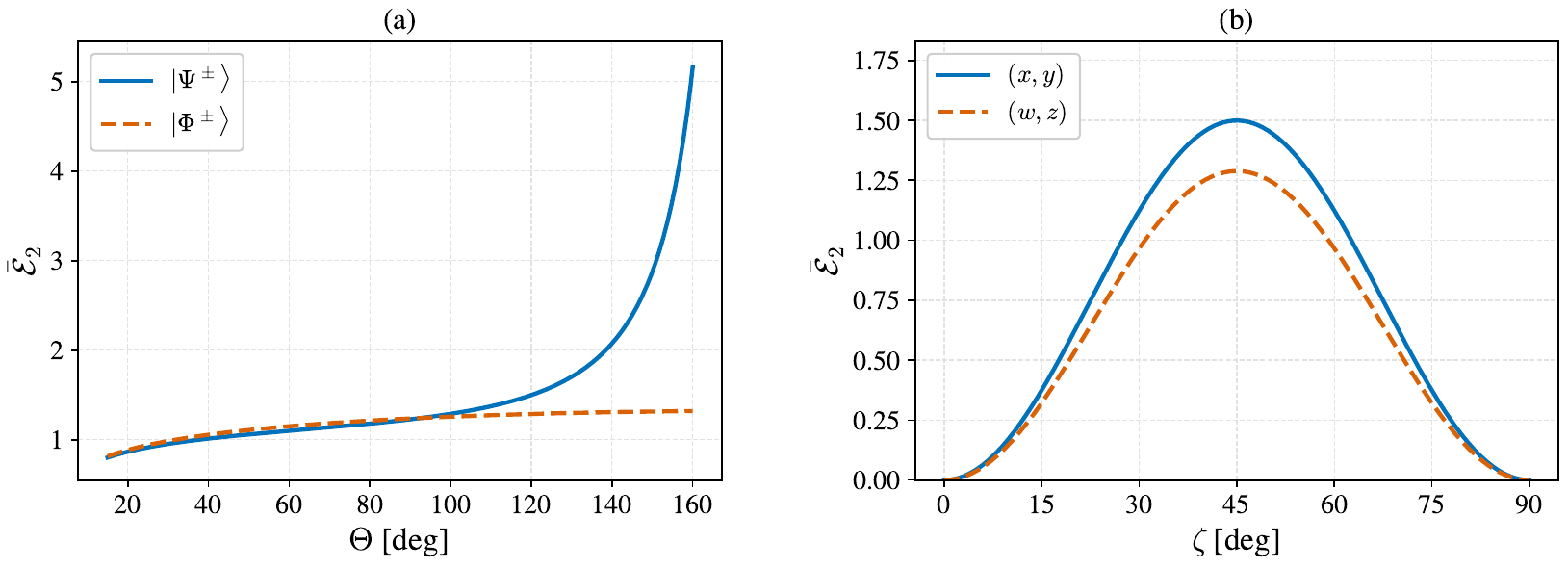}
\caption{Scaled linear entropy for massless fermions at $\delta=0.01$ as a function of (a) the scattering angle for Bell states and (b) the mixing angle of Eq.~\eqref{eq:mixing_angle} at $\Theta=120^\circ$.\label{fig:concurrence_entropy}}
\end{figure}

\paragraph{Angular dependence.}
To compare the opposite-helicity sector $(x,y)$ and the equal-helicity sector $(w,z)$ independently of the overall coupling and energy resolution, we plot the scaled linear entropy
\begin{equation}\label{eq:E2bar_def}
\bar{\mathcal E}_2\;\equiv\;\frac{\pi^2E_{\rm c}^2}{g^2\Delta E^2}\,\mathcal E_2\,.
\end{equation}
Figure~\ref{fig:concurrence_entropy}(a) shows the angular dependence of $\bar{\mathcal E}_2$ for the Bell states. For $|\Phi^\pm\rangle$ the angle enters only through $I^{00}$. For $|\Psi^\pm\rangle$ the additional term $F_{xy}$ in Eq.~\eqref{eq:d_explicit} changes sign near $93^\circ$, where the curves cross. At $90^\circ$ they agree to within one percent, whereas at $120^\circ$ the loss for $|\Psi^\pm\rangle$ is about $16\%$ larger.

The rise of the $|\Psi^\pm\rangle$ curve towards the backward direction reflects the suppression of the tree amplitudes by $\hat c_\Theta^2$. The expansion requires $(\Delta E/E)\tan(\Theta/2)\ll1$, so the prediction becomes less reliable near the end of the curve.

To vary the entanglement of the incident pair, we take
\begin{equation}\label{eq:mixing_angle}
|\Psi_{\rm in}(\zeta)\rangle=\cos\zeta\,|\alpha\rangle+\sin\zeta\,|\beta\rangle\,,
\qquad 0\leq\zeta\leq\frac{\pi}{2}\,.
\end{equation}
Here $\zeta$ fixes the relative populations in either sector. Since $\mathcal C_0=\sin2\zeta$, both curves in Fig.~\ref{fig:concurrence_entropy}(b) follow $\sin^2 2\zeta$ and peak at $45^\circ$. The loss of concurrence instead varies as $\sin2\zeta$, so a weakly entangled state loses less purity than concurrence.

\FloatBarrier

\paragraph{A general superposition at leading logarithmic accuracy.}
For a superposition spanning both sectors, the finite terms in Eq.~\eqref{eq:d_explicit} differ from pair to pair. Keeping only the common $I^{00}$ term, the four pairs with opposite charged helicities all lose the same fraction of their coherence, $d_{wz}=I^{00}\Delta E^2/s$. The other two coherences are unchanged.
The phase-damping channel in Eq.~\eqref{eq:phase_damp} now acts on the charged fermion alone, with phase-flip probability $d_{wz}/2$. The operator $\sigma_3$ has eigenvalue $+1$ on $|x\rangle$ and $|z\rangle$ and $-1$ on $|y\rangle$ and $|w\rangle$.
Summing the four products $p_\alpha p_\beta$ in Eq.~\eqref{eq:E2_4ch} gives $P_+P_-$, where $P_\pm$ are the probabilities of the two charged helicities. In terms of the tree-level weights in Eq.~\eqref{eq:rhohat0_components},
\begin{equation}\label{eq:E2_LL_explicit}
\mathcal E_2=4\,d_{wz}\,P_+P_-\,,
\qquad
P_+\equiv p_x+p_z\,,\quad P_-\equiv p_y+p_w\,.
\end{equation}
At this accuracy the entropy is largest when the two charged helicities are equally probable and vanishes for a definite charged helicity.

\begin{figure}[tbp]
\centering
\includegraphics[width=0.65\textwidth]{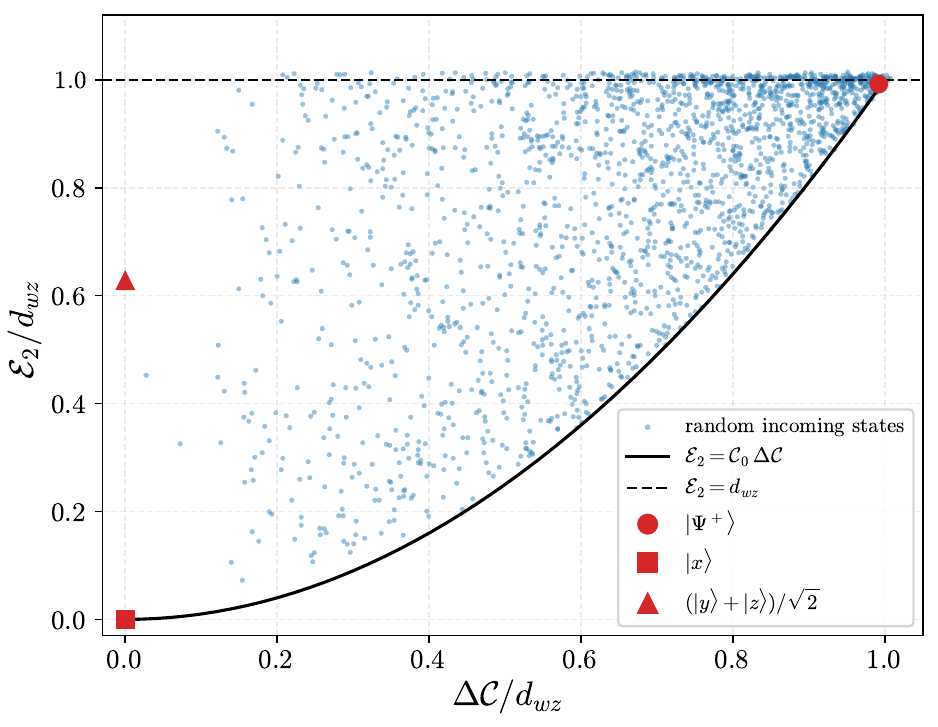}
\caption{Linear entropy versus loss of concurrence, both divided by $d_{wz}$ from Eq.~\eqref{eq:d_explicit}. Each blue point represents a random pure incoming state of Eq.~\eqref{eq:psi_in} spanning both sectors. We include the finite angular terms for all 2000 states at $\Theta=90^\circ$, $\delta=0.01$ and $\Delta E/E=0.1$. The solid and dashed lines are the leading-logarithmic bounds in Eq.~\eqref{eq:E2_vs_conc}. The red symbols mark $|\Psi^+\rangle$, $|x\rangle$ and $(|y\rangle+|z\rangle)/\sqrt2$.\label{fig:entropy_vs_concurrence}}
\end{figure}

Does the equality $\mathcal E_2=\mathcal C_0\Delta\mathcal C$ in Eq.~\eqref{eq:QI_relation} still hold when both sectors are populated?
For a pure state of two qubits and a channel that acts on one of them, the final concurrence equals the concurrence before the channel acts times a factor that depends on the channel alone~\cite{Konrad:2007scd}.
Here the channel acts on the pure outgoing tree state. At leading logarithmic accuracy the factor is $1-d_{wz}$, so $\Delta\mathcal C=d_{wz}\mathcal C_0$.

To relate this result to the loss of purity, we trace over the neutral fermion in the tree-level state. The diagonal entries of the reduced matrix are $P_+$ and $P_-$. Its off-diagonal entry receives contributions from pairs with the same neutral helicity,
\begin{equation}\label{eq:charged_coherence}
\langle+|\mathrm{Tr}_{\rm n}\hat\rho_0|-\rangle
=\hat\rho_{0,xw}+\hat\rho_{0,zy}\,.
\end{equation}
Since $\mathcal C_0^2$ equals four times the determinant of this matrix,
\begin{equation}\label{eq:charged_reduced_determinant}
\mathcal C_0^2=4\bigl(P_+P_- - |\hat\rho_{0,xw}+\hat\rho_{0,zy}|^2\bigr)\,.
\end{equation}
Combining this with Eq.~\eqref{eq:E2_LL_explicit} gives
\begin{equation}\label{eq:E2_vs_conc}
\mathcal E_2=d_{wz}\left(\mathcal C_0^2+4\,|\hat\rho_{0,xw}+\hat\rho_{0,zy}|^2\right)\,,
\qquad
\mathcal C_0\,\Delta\mathcal C\;\leq\;\mathcal E_2\;\leq\;d_{wz}\,.
\end{equation}
For a state confined to either sector, both terms on the right-hand side of Eq.~\eqref{eq:charged_coherence} vanish, and we recover Eq.~\eqref{eq:QI_relation}.
A superposition spanning both sectors can retain coherence between the charged helicities, in which case $\mathcal E_2$ exceeds $\mathcal C_0\Delta\mathcal C$. The upper bound follows from $P_+P_-\leq1/4$ and is saturated for equally probable charged helicities. Even a product state can attain it if the charged fermion is in an equal superposition of helicities.

In Fig.~\ref{fig:entropy_vs_concurrence} each point compares a pure outgoing tree state with the generally mixed state after tracing over photons. The solid curve is the leading-logarithmic lower bound in Eq.~\eqref{eq:E2_vs_conc}: a loss of concurrence implies a loss of purity. The red triangle shows how the pair can lose purity even when the concurrence stays zero. For the incoming state $(|y\rangle+|z\rangle)/\sqrt2$, the neutral helicity is fixed, so the pair remains in a product state as the charged fermion loses coherence. At $\Theta=90^\circ$, Eq.~\eqref{eq:rhohat0_components} gives $p_y=1/5$ and $p_z=4/5$, so the loss of purity is $64\%$ of $d_{wz}$ at leading logarithmic accuracy and about $63\%$ when we include the finite angular terms.

These finite terms also explain why some points lie above the dashed line. For example, at the kinematics of the figure the choice $|c_x|:|c_y|:|c_w|:|c_z|=2:2:1:1$ gives equal outgoing probabilities at tree level. The leading-logarithmic result then saturates the upper bound, while the finite terms in Eq.~\eqref{eq:d_explicit} raise the linear entropy by about $1.35\%$.

\FloatBarrier

\section{Massive fermions}
\label{sec:massive}

We now give the charged fermion a mass $m_{\rm c}$ and allow the neutral fermion to have a mass $m_{\rm n}$. At the elastic kinematics of Eq.~\eqref{eq:process}, the CM energies are $E_i=(s+m_i^2-m_j^2)/(2\sqrt s)$, where $i=\mathrm c,\mathrm n$ and $j$ denotes the other fermion.
We keep the hard momenta fixed as in Sec.~\ref{sec:setup}. Since the charged mass regulates collinear emission, we can now trace over photons with $\omega<\Delta E$ in all directions. At high energies the logarithm of the cone size gives way to $\ln(E_{\rm c}/m_{\rm c})$ when both charged helicities are populated.

Mass also allows helicity flips. A given incoming configuration in Eq.~\eqref{eq:XYWZ_def} can now populate several outgoing configurations, and the loop correction can change their relative weights. In real emission the helicity-flip amplitude contains a factor of $m_{\rm c}$, but the enhancement at angles of order $m_{\rm c}/E_{\rm c}$ leaves a finite contribution to the linear entropy as $m_{\rm c}\to0$, as will be shown in Sec.~\ref{sec:massive_he}.

\subsection{Virtual and real corrections}
\label{sec:massive_structure}

\paragraph{Virtual correction.}
We separate the soft part of the virtual correction from the remainder according to Eq.~\eqref{eq:M_virtual_split}.
With the regularization and the scale $Q$ of Eq.~\eqref{eq:main_Z_relation}, we find (see App.~\ref{app:rv_cancel})
\begin{equation}\label{eq:irdiv1l}
\mathcal Z^{(1)}_{\rm IR}
=-\frac{g^2}{8\pi^2}\,f(t)\left(\frac{1}{2\epsilon}-\ln\frac{Q}{\mu}\right),
\end{equation}
with
\begin{equation}
f(t) = 2 - \frac{2(2m_{\rm c}^2 - t)}{\sqrt{t(t-4m_{\rm c}^2)}} \ln \frac{\sqrt{t(t-4m_{\rm c}^2)} + 2m_{\rm c}^2 - t}{2m_{\rm c}^2}.
\end{equation}
The loop measure is $\mu^{2\epsilon}d^{4-2\epsilon}k/(2\pi)^{4-2\epsilon}$, and the coupling $g$ is the same as in the real emission, so that $\alpha_{\rm em}=g^2/(4\pi)$.

In terms of the relative rapidity $\gamma$ of the charged legs, also called the cusp angle~\cite{Becher:2009kw},
\begin{equation}\label{eq:massive_cusp_rapidity}
{f(t)=-2(\gamma\coth\gamma-1),\qquad
\cosh\gamma=\frac{p_2\cdot p_4}{m_{\rm c}^2}=1-\frac{t}{2m_{\rm c}^2}.}
\end{equation}
The self-energies give the constant $2$ in $f(t)$, while photon exchange gives the logarithm. The two contributions cancel at zero recoil.
As in the massless case (see Eq.~\eqref{eq:main_Z_relation}), the coefficient of $1/(2\epsilon)$ in $2\,\mathrm{Re}\,\mathcal Z^{(1)}_{\rm IR}$ is the same angular integral that appears in real emission. With the mass regulating collinear emission, we integrate over all photon directions and find (see App.~\ref{app:rv_cancel})
\begin{equation}\label{eq:massive_soft_coefficient}
I^{00}_{m}=
\frac{1}{2(2\pi)^3}\sum_\lambda\int d\Omega_{\hat q}\,
|\omega S^{(0)}_\lambda|^2
=-\frac{g^2}{4\pi^2}f(t)
=\frac{g^2}{2\pi^2}(\gamma\coth\gamma-1)\geq0\,.
\end{equation}

\paragraph{Remainder of the loop.}
The remainder determines whether the loop changes the normalized helicity state. For a massless charged fermion a single form factor multiplies the tree amplitude (see Sec.~\ref{sec:massless}). A nonzero mass allows a second structure, the Pauli term.
After the soft part is removed, the amplitude without a photon reads
\begin{equation}
\mathcal{M} = \frac{C}{\Lambda^2}  \left[( 1 + g^2 F_0(t) )\,\mathcal A_0 + g^2  F_1(t)\,\mathcal A_1  \right] + \mathcal{O} (g^4),
\end{equation}
where
\begin{equation}
\mathcal A_0\equiv(\bar{u}_3 \gamma^\mu u_1)(\bar{u}_4 \gamma_\mu u_2),
\qquad
\mathcal A_1\equiv(\bar{u}_3  \slashed{p}_2 u_1)(\bar{u}_4 u_2)
\end{equation}
are the two independent Dirac structures.
The structure $\mathcal A_0$ is that of the tree amplitude, and $\mathcal A_1$ is what the Pauli term reduces to after use of the Gordon identity and of the conservation of the neutral current.
The term with $F_0$ is proportional to the tree amplitude and drops out of the normalized density matrix, as in the expansion of $\hat\rho$ in Eq.~\eqref{eq:rhohat_expansion}.
The term with $F_1$ does not.
Its coefficient is
\begin{equation}\label{eq:F1_massive}
F_1(t) = -\frac{m_{\rm c}}{4\pi^2\sqrt{t(t-4m_{\rm c}^2)}} \ln \frac{\sqrt{t(t-4m_{\rm c}^2)} + 2m_{\rm c}^2 - t}{2m_{\rm c}^2}.
\end{equation}
The same logarithm occurs in $f(t)$. In terms of the Pauli form factor $F_P(t)$ of Ref.~\cite{Guzman:2023hzq},
\begin{equation}\label{eq:pauli_form_factor_relation}
{f(t)-2=\frac{8\pi^2}{m_{\rm c}}(2m_{\rm c}^2-t)F_1(t),\qquad
g^2F_1(t)=-\frac{F_P(t)}{m_{\rm c}},}
\end{equation}
where
\begin{equation}\label{eq:pauli_form_factor_integral}
F_P(t)=\frac{g^2}{8\pi^2}\int_0^1\!dx\,
\frac{m_{\rm c}^2}{m_{\rm c}^2-tx(1-x)}
=\frac{g^2}{8\pi^2}\frac{\gamma}{\sinh\gamma}.
\end{equation}
In particular $F_P(0)=g^2/(8\pi^2)=\alpha_{\rm em}/(2\pi)$ and $F_1(0)=-1/(8\pi^2m_{\rm c})$.

For the incoming state in Eq.~\eqref{eq:psi_in}, we collect the amplitudes for the four outgoing configurations $\beta$ into two vectors, summing coherently over the incoming configurations $\alpha$:
\begin{equation}\label{eq:massive_amplitude_vectors}
{(\mathcal A_j)_\beta=\sum_\alpha c_\alpha\,\mathcal A_j(\alpha\to\beta),\qquad j=0,1.}
\end{equation}
The tree amplitude is $\mathcal M^{(0)}=(C/\Lambda^2)\mathcal A_0$. In the massless case only the term with $\alpha=\beta$ survives in the tree amplitude. With the normalization of Eq.~\eqref{eq:psi_out_def} the outgoing tree coefficients are $c_\beta^{(0)}=(\mathcal A_0)_\beta/\|\mathcal A_0\|$.

Up to a common rescaling or phase from $F_0$, the virtual amplitude gives $|\hat\Psi_{\rm out}^{(0)}\rangle+|\delta\psi\rangle$, with
\begin{equation}\label{eq:virtual_state_shift}
|\delta\psi\rangle=\frac{g^2F_1(t)}{\|\mathcal A_0\|}\,\mathcal A_1\,.
\end{equation}
Since $\mathcal A_1$ need not be parallel to $\mathcal A_0$, the Pauli term can change the direction of the state vector. To first order, the virtual correction to the normalized density matrix is
\begin{equation}\label{eq:dmnlo}
\begin{aligned}
\delta\hat\rho_V
&{=|\delta\psi\rangle\langle\hat\Psi_{\rm out}^{(0)}|
+|\hat\Psi_{\rm out}^{(0)}\rangle\langle\delta\psi|}\\
&{\quad-2\,\mathrm{Re}\langle\hat\Psi_{\rm out}^{(0)}|\delta\psi\rangle\,\hat\rho_0
+\mathcal O(g^4)\,.}
\end{aligned}
\end{equation}
The last subtraction keeps the trace equal to one. To see why the loop preserves purity, we evaluate the virtual contribution to Eq.~\eqref{eq:purity_projection}. The change in the probability of finding the tree state is
\begin{equation}\label{eq:virtual_purity_expansion}
\mathrm{Tr}(\hat\rho_0\,\delta\hat\rho_V)
=\langle\hat\Psi_{\rm out}^{(0)}|\delta\hat\rho_V|\hat\Psi_{\rm out}^{(0)}\rangle
=\mathcal O(g^4)\,,
\end{equation}
because in Eq.~\eqref{eq:dmnlo} the interference and the normalization contribute equal and opposite amounts to this probability. The loop can therefore change the entanglement while preserving purity. At order $g^2$ only real emission can generate linear entropy.

\paragraph{Real emission.}
As in Eq.~\eqref{eq:M_radiative}, the leading soft factor multiplies the tree amplitude. With helicity flips, the subleading amplitude can also populate configurations absent from the tree state. The charged fermion can emit the photon either before the hard scattering (leg~2) or after it (leg~4). At fixed hard momenta, the sum of these two amplitudes gives the outgoing helicity vector for a photon of helicity $\lambda$,
\begin{equation}
{\mathcal M_\lambda =
S^{(0)}_\lambda\,\mathcal M^{(0)}
+\mathcal M^{\rm sub}_\lambda}
\,,\label{eq:a5fegs}
\end{equation}
as shown in App.~\ref{app:order_omega}. Before summing over the incoming configurations, we evaluate the subleading amplitude for fixed external helicities. With $\varepsilon=\varepsilon_\lambda$, the spin part of Eq.~\eqref{eq:S1_def} gives
\begin{equation}\label{eq:massive_sub_fixed}
{\mathcal M^{\rm sub}_\lambda} =  \frac{g\,C}{\Lambda^2}\left[
\frac{\bar u_4\slashed{\varepsilon}\slashed{\hat q}\,\gamma^\mu u_2}{2\,p_4\cdot\hat q}
+ \frac{\bar u_4\gamma^\mu\slashed{\hat q}\,\slashed{\varepsilon} u_2}{2\,p_2\cdot\hat q}
\right](\bar u_3\gamma_\mu u_1)\,.
\end{equation}
The contact vertex itself has no momentum dependence on which the orbital derivative can act. To form the outgoing vector in Eq.~\eqref{eq:a5fegs}, we sum the amplitudes for each $\beta$ over incoming configurations $\alpha$ with coefficients $c_\alpha$, as in Eq.~\eqref{eq:massive_amplitude_vectors}.

Squaring Eq.~\eqref{eq:a5fegs} and tracing over the unresolved photon gives the three soft products of Eq.~\eqref{eq:Iab_expansion} in vector form:
\begin{equation}\label{eq:sthga}
\begin{aligned}
\delta\rho_R &= I^{00}_{m}L_{\rm IR}(\Delta E)\,\rho_0\\
&\quad+\sum_\lambda\int_{\omega<\Delta E}\!d\Phi_q\,
\Bigl[S^{(0)}_\lambda\,\mathcal M^{(0)}(\mathcal M^{\rm sub}_\lambda)^\dagger
+S^{(0)*}_\lambda\,\mathcal M^{\rm sub}_\lambda(\mathcal M^{(0)})^\dagger\Bigr\rbrack\\
&\quad+\sum_\lambda\int_{\omega<\Delta E}\!d\Phi_q\,
\mathcal M^{\rm sub}_\lambda(\mathcal M^{\rm sub}_\lambda)^\dagger\,.
\end{aligned}
\end{equation}
The $\LxL$ term contains the same energy integral as in Eq.~\eqref{eq:LIR_split}. The $\LxSL$ interference in the second line is linear in $\Delta E$, while the $\SLxSL$ term in the last line is quadratic. Unlike the interference for massless fermions with symmetric cones, the linear term can change the normalized state.

\paragraph{Cancellation of the soft divergence.}
For a massive charged fermion the Sudakov radiator in Eq.~\eqref{eq:R0_def} becomes
\begin{equation}\label{eq:massive_radiator}
{R^{(m)}\equiv I^{00}_{m}\ln\frac{Q}{\Delta E}\,,}
\end{equation}
where $Q$ is of order the hard energy. Combining the leading real term with Eq.~\eqref{eq:irdiv1l} cancels the poles~\cite{Bloch:1937pw,Yennie:1961ad} and gives
\begin{equation}\label{eq:massive_soft_sum}
{I^{00}_{m}\left(\ln\frac{\Delta E}{\mu}-\ln\frac{Q}{\mu}\right)\rho_0
=-R^{(m)}\rho_0.}
\end{equation}
A different choice of $Q$ moves a term proportional to the tree amplitude between the soft part and the remainder, and does not change the normalized density matrix.

\paragraph{Normalization.}
As in Sec.~\ref{sec:massless}, the term proportional to $\rho_0$ in Eq.~\eqref{eq:massive_soft_sum} drops out on normalization. The Pauli term and the $\LxSL$ interference can both shift the state vector, but each contains the tree amplitude on one side. Applying Eq.~\eqref{eq:purity_projection} to Eq.~\eqref{eq:sthga} therefore leaves only the component of the subleading amplitude orthogonal to the tree state,
\begin{equation}\label{eq:massive_entropy_projection}
\mathcal E_2=\frac{2}{\mathcal N}\sum_\lambda
\int_{\omega<\Delta E}d\Phi_q\,
\left\|(\mathbf 1-\hat\rho_0)\mathcal M^{\rm sub}_\lambda\right\|^2+\mathcal O(g^4)\,.
\end{equation}
Here $\mathcal N=\|\mathcal M^{(0)}\|^2$, where $\mathcal M^{(0)}$ includes the coherent sum over incoming helicity configurations in Eq.~\eqref{eq:massive_amplitude_vectors}.

\subsection[Energy and angular dependence of the linear entropy]{Energy and angular dependence of the linear entropy}
\label{sec:massive_numerics}

\begin{figure}[tbp]
\centering
\setlength{\unitlength}{1bp}%
\resizebox{\textwidth}{!}{%
  \begin{picture}(792.04,317.94)
    \put(0,0){\includegraphics{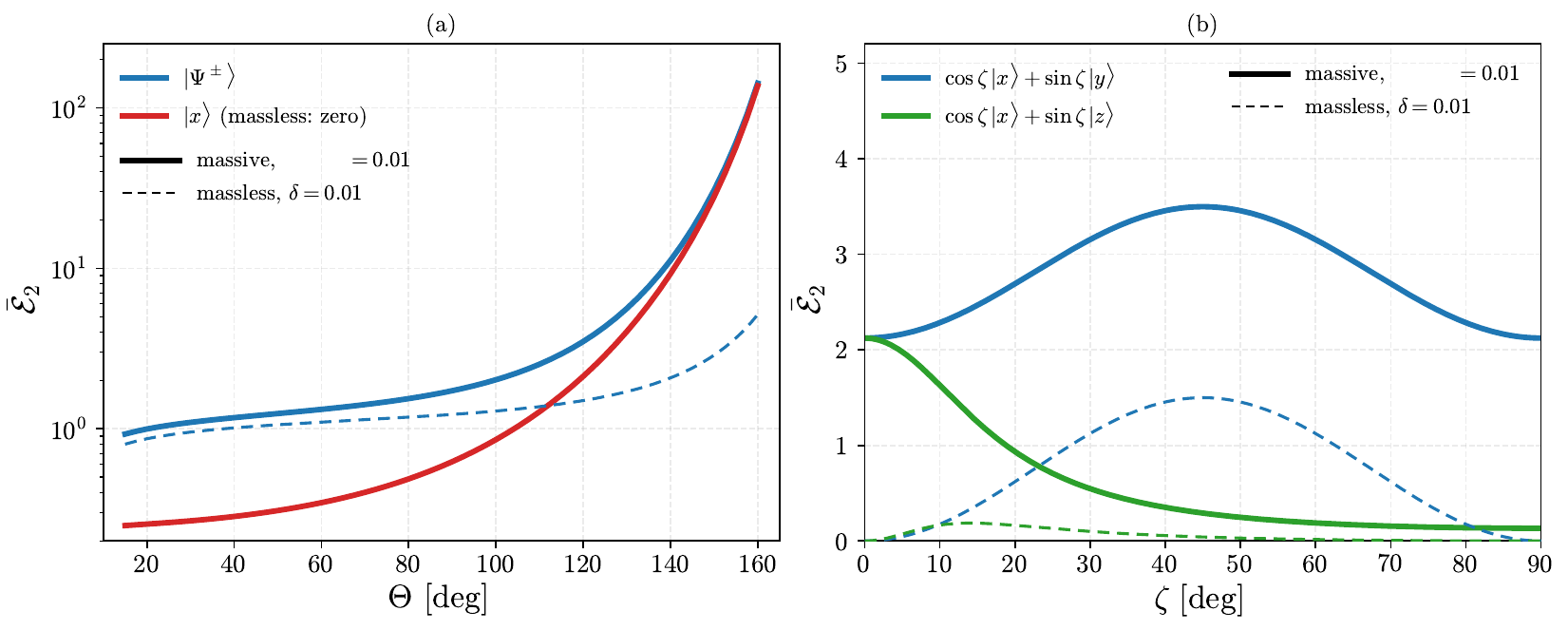}}
    \put(143.26,233.90){$m_{\rm c}/E_{\rm c}$}
    \put(703.70,277.59){$m_{\rm c}/E_{\rm c}$}
  \end{picture}%
}
\caption{The scaled linear entropy $\bar{\mathcal E}_2$ of Eq.~\eqref{eq:E2bar_def} for massive fermions with $m_{\rm c}/E_{\rm c}=0.01$ and $m_{\rm n}=0$ (solid lines), compared with massless fermions with cones of size $\delta=0.01$ (dashed lines of the same color). (a) The Bell states $|\Psi^\pm\rangle$ (blue) and the single configuration $|x\rangle$ (red) as functions of the scattering angle $\Theta$. For $|x\rangle$ the massless result vanishes. (b) The states $\cos\zeta\,|x\rangle+\sin\zeta\,|y\rangle$ (blue) and $\cos\zeta\,|x\rangle+\sin\zeta\,|z\rangle$ (green) as functions of $\zeta$ at $\Theta=120^\circ$.\label{fig:massless_vs_massive}}
\end{figure}

We now evaluate Eq.~\eqref{eq:massive_entropy_projection} with the subleading amplitude in Eq.~\eqref{eq:massive_sub_fixed} over the full solid angle. To compare with the cone calculation, we use the scaled entropy $\bar{\mathcal E}_2$ of Eq.~\eqref{eq:E2bar_def}. For a given incoming state it depends on $m_{\rm c}/E_{\rm c}$, $\Theta$ and $m_{\rm n}/m_{\rm c}$. Figure~\ref{fig:massless_vs_massive} compares the mass and cone regulators, while Fig.~\ref{fig:massive_states} shows how the entropy varies from high energies to threshold.

As in the massless calculation, we keep the hard momenta fixed in both figures. Allowing the fermions to recoil changes the amplitude at order $\omega^0$.
Once a photon is emitted, the outgoing fermions are generally no longer back to back in the CM frame. The recoil correction therefore depends on how we reconstruct the scattering angle and in which frame we define the outgoing helicities.
For helicities defined in the rest frame of the outgoing pair as in App.~\ref{app:order_omega}, the relative correction at high energy is suppressed by two powers of mass over energy up to a logarithm. At $m_{\rm c}/E_{\rm c}=0.01$, the alternative centre-of-mass prescription gives a $20\%$ correction for $|\Psi^+\rangle$ at $\Theta=\pi/2$. Near threshold for equal masses, recoil can be comparable to the fixed-momentum contribution.

In Fig.~\ref{fig:massless_vs_massive} we compare $\bar{\mathcal E}_2$ for massive fermions, at $m_{\rm c}/E_{\rm c}=0.01$ and $m_{\rm n}=0$, with the massless result of Sec.~\ref{sec:massless} at $\delta=0.01$.
Panel~(a) shows the angular dependence for $|\Psi^\pm\rangle$ and $|x\rangle$. At $\Theta=150^\circ$ the massive result for the Bell states is about ten times the cone result. Even $|x\rangle$, which remains pure for massless fermions, now loses purity.
Panel~(b) compares two superpositions at $\Theta=120^\circ$. In the $x,z$ superposition the charged helicity is fixed, so the massless result has no collinear logarithm. Nevertheless the massive result is about seven times as large at $\zeta=45^\circ$. For the $(w,z)$ states we tested, the difference in $\bar{\mathcal E}_2$ stays below $0.25$.

To understand the difference between the two regulators, we now derive $\mathcal{E}_2$ analytically in two limits, at high energies, $E_{\rm c}\gg m_{\rm n},m_{\rm c}$, and near threshold, $E_{\rm c}\to m_{\rm c}$. In both limits the three cut diagrams of Fig.~\ref{fig:fdre3} reduce to the same angular integral with different momenta (see App.~\ref{app:massive_angular}).

\newpage
\subsection{High-energy limit}
\label{sec:massive_he}

At fixed scattering angle and $E_{\rm c}\gg m_{\rm n},m_{\rm c}$, the leading term is independent of $m_{\rm n}$.
The logarithm comes from photons nearly parallel to either charged leg, just as for the cones in Sec.~\ref{sec:kraus}. For the diagrams (a) and (b) of Fig.~\ref{fig:fdre3}, the momentum $k$ in the angular integral of Eq.~\eqref{eq:massive_tensor} is $p_2$ or $p_4$. Thus $E_k=E_{\rm c}$ and $k^2=m_{\rm c}^2$, and the terms of $\mathcal{I}_k$ that grow as $k^\mu k^\nu/m_{\rm c}^2$ drop out by the Dirac equation.
Keeping the logarithmically enhanced terms in Eq.~\eqref{eq:i2mngen}, we obtain
\begin{align}
\mathcal{E}_2
&=
\frac{g^2}{\pi^2}\,\frac{\Delta E^2}{E_{\rm c}^2}\,\ln\!\left(\frac{E_{\rm c}}{m_{\rm c}}\right)P_+\,P_-
+\mathcal{O}\!\left(g^4,\,
g^2\frac{\Delta E^2}{E_{\rm c}^2},\ g^2\frac{\Delta E^3}{E_{\rm c}^3}\right),
\label{eq:E2_massive_HE}
\end{align}
where $P_\pm$ are the outgoing charged-helicity probabilities in Eq.~\eqref{eq:E2_LL_explicit}, evaluated to leading order in the masses using Eq.~\eqref{eq:rhohat0_components}. The mass cuts off collinear emission at angles of order $m_{\rm c}/E_{\rm c}$, replacing the cone logarithm by $\ln(E_{\rm c}/m_{\rm c})$.
In particular $P_+P_-=1/4$ for $|\Psi^+\rangle$, $|\Phi^+\rangle$ and the equal superposition of the four incoming configurations, independently of $\Theta$, and the logarithm is absent when the charged fermion has a definite helicity, for example for a superposition of $|x\rangle$ and $|z\rangle$.

To compare with Eq.~\eqref{eq:E2_LL_explicit}, recall that $d_{wz}=I^{00}\Delta E^2/s$ and $s=4E^2$ for massless fermions. At high energies $E_{\rm c}\simeq\sqrt{s}/2$, and the leading logarithm in $I^{00}_{m}$ of Eq.~\eqref{eq:massive_soft_coefficient} is $(g^2/\pi^2)\ln(E_{\rm c}/m_{\rm c})$. Replacing $I^{00}$ by $I^{00}_{m}$ therefore reproduces the logarithm in Eq.~\eqref{eq:E2_massive_HE}. In both calculations the same angular coefficient enters the Sudakov radiator and the loss of purity.

\begin{figure}[tbp]
\centering
\setlength{\unitlength}{1bp}%
\resizebox{0.6\textwidth}{!}{%
  \begin{picture}(440.66,317.60)
    \put(0,0){\includegraphics{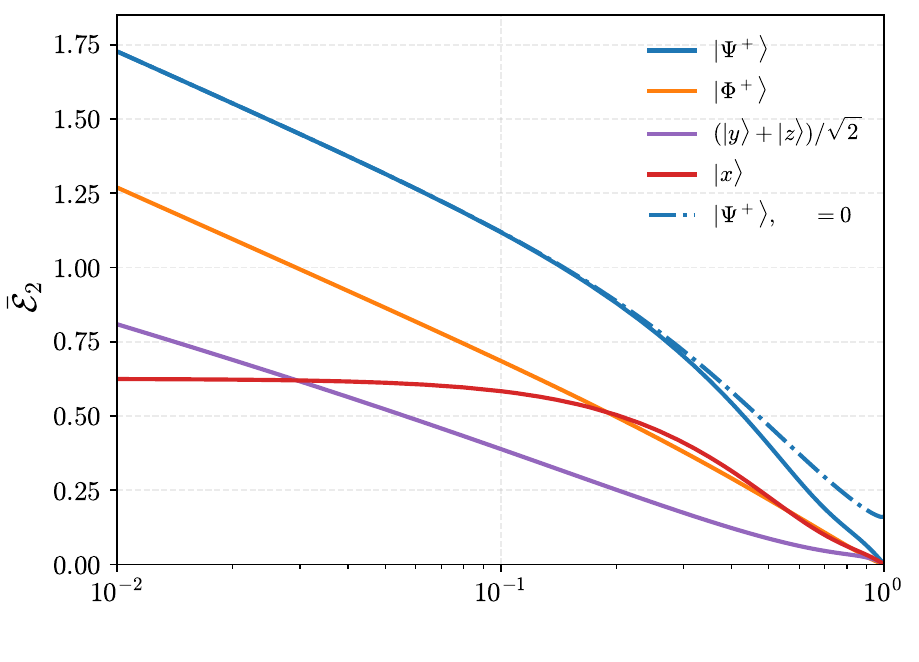}}
    \put(376.18,210.79){$m_{\rm n}$}
    \put(238.26,10.39){\makebox[0pt][c]{\scalebox{1.5}{$m_{\rm c}/E_{\rm c}$}}}
  \end{picture}%
}
\caption{The scaled linear entropy $\bar{\mathcal E}_2$ of Eq.~\eqref{eq:E2bar_def} for massive fermions as a function of $m_{\rm c}/E_{\rm c}$ at $\Theta=\pi/2$: $|\Psi^+\rangle$ (blue), $|\Phi^+\rangle$ (orange), the state $(|y\rangle+|z\rangle)/\sqrt{2}$ (purple) and the single configuration $|x\rangle$ (red), all with $m_{\rm n}=m_{\rm c}$, together with $|\Psi^+\rangle$ for a massless neutral fermion, $m_{\rm n}=0$ (blue dash-dotted).\label{fig:massive_states}}
\end{figure}

In Fig.~\ref{fig:massive_states} we show $\bar{\mathcal E}_2$ as a function of $m_{\rm c}/E_{\rm c}$ at $\Theta=\pi/2$, for four incoming states with $m_{\rm n}=m_{\rm c}$ and for $|\Psi^+\rangle$ with a massless neutral fermion.
The high-energy slope against $\ln(E_{\rm c}/m_{\rm c})$ is $P_+P_-$. It is $1/4$ for the Bell states, $0.16$ for the product state $(|y\rangle+|z\rangle)/\sqrt2$ and zero for $|x\rangle$.
The equal superposition of the four configurations, for which $P_+P_-=1/4$ as well, follows $|\Phi^+\rangle$ to within one percent for $m_{\rm c}/E_{\rm c}<0.1$ and is not shown.
The two curves of $|\Psi^+\rangle$ approach each other at small $m_{\rm c}/E_{\rm c}$: the mass of the neutral fermion affects the behavior near threshold and not the high-energy limit.

Why do the two regulators agree on the logarithm but give different finite terms in Fig.~\ref{fig:massless_vs_massive}? Consider a photon at a small angle $\theta$ to the charged fermion. For a massless fermion, emission conserves helicity and has angular distribution proportional to $d\theta^2/\theta^2$ outside the cone.
\enlargethispage{17pt}\begingroup For a massive fermion, the angular distributions for helicity-conserving and helicity-flip emission are proportional, respectively, to
\setlength{\abovedisplayskip}{4pt plus 1pt minus 2pt}%
\setlength{\belowdisplayskip}{4pt plus 1pt minus 2pt}%
\begin{equation}\label{eq:collinear_distributions}
\frac{\theta^2\,d\theta^2}{(\theta^2+\eta^2)^2}\qquad\text{and}\qquad\frac{\eta^2\,d\theta^2}{(\theta^2+\eta^2)^2}\,,\qquad \eta=\frac{m_{\rm c}}{E_{\rm c}}\,.
\end{equation}\endgroup
The mass suppresses helicity-conserving emission inside the dead cone $\theta\lesssim\eta$~\cite{Dokshitzer:1991fd}. Integrating the helicity-conserving distribution for a massive fermion up to $\theta_0\gg\eta$ gives $\ln(\theta_0^2/\eta^2)-1$ up to power corrections. Equating this to the cone result $\ln(\theta_0^2/\delta^2)$ gives $\delta=\sqrt e\,\eta$. We can also see this in $I^{00}_m$ of Sec.~\ref{sec:massive_structure}. At high energies $\gamma\simeq\ln(-t/m_{\rm c}^2)$ and $-t\simeq4E_{\rm c}^2\hat s_\Theta^2$, so
\begingroup
\setlength{\abovedisplayskip}{4pt plus 1pt minus 2pt}%
\setlength{\belowdisplayskip}{4pt plus 1pt minus 2pt}%
\begin{equation}\label{eq:Tm_high_energy}
{I^{00}_{m}}\simeq\frac{g^2}{\pi^2}\left[\ln\frac{2\hat s_\Theta E_{\rm c}}{m_{\rm c}}-\frac12\right],
\end{equation}
in agreement with $I^{00}$ in App.~\ref{app:T_full} for $\delta=\sqrt e\,m_{\rm c}/E_{\rm c}$.

Helicity-flip emission, by contrast, is concentrated at angles of order $\eta$.
Combining the helicity-flip distribution in Eq.~\eqref{eq:collinear_distributions} with the high-energy flip spectrum~\cite{Falk:1993tf} gives
\begin{equation}\label{eq:flip_differential}
dP_{\rm hf}\simeq\frac{\alpha_{\rm em}}{2\pi}\,x\,dx\,
\frac{\eta^2\,d\theta^2}{(\theta^2+\eta^2)^2},
\qquad x=\frac{\omega}{E_{\rm c}}.
\end{equation}
For $\theta<\theta_0$ the angular factor integrates to $\theta_0^2/(\theta_0^2+\eta^2)$, which tends to unity as $m_{\rm c}\to0$.\pagebreak[3] Integrating over $\omega<\Delta E$ then gives, per charged leg,
\begin{equation}\label{eq:flip_probability}
\lim_{m_{\rm c}\to0}P_{\rm hf}
=\frac{\alpha_{\rm em}}{2\pi}\int_0^{\Delta E/E_{\rm c}}x\,dx
=\frac{\alpha_{\rm em}}{4\pi}\left(\frac{\Delta E}{E_{\rm c}}\right)^2.
\end{equation}
Thus the helicity-flip probability remains finite as $m_{\rm c}\to0$, although the amplitude vanishes at strictly zero mass~\cite{Lee:1964is,Dolgov:1971ri,Contopanagos:1989ga,Falk:1993tf}.

Recall from Eq.~\eqref{eq:XYWZ_def} that the opposite-helicity sector $(x,y)$ is spanned by $|{-}{+}\rangle$ and $|{+}{-}\rangle$, and the equal-helicity sector $(w,z)$ by $|{-}{-}\rangle$ and $|{+}{+}\rangle$. Helicity-conserving emission leaves the fermion pair in the same sector, while a flip of the charged fermion's helicity takes it to the other. If the helicity flip occurs before the hard scattering, the hard amplitude is evaluated with the flipped helicity. If it occurs afterward, the hard amplitude is unchanged. For an incoming state in the $(x,y)$ sector a flip before the scattering therefore enhances the hard amplitude by $\hat c_\Theta^{-2}$, since $|\mathcal M^{(0)}_x|=\hat c_\Theta^2|\mathcal M^{(0)}_w|$.

Since the flipped pair lies in the other sector, it is orthogonal to the tree state in the high-energy limit. To first order the linear entropy is twice the probability of finding the fermions outside the tree-level state (see Eq.~\eqref{eq:massive_entropy_projection}).
The helicity flip therefore adds to the linear entropy, in the normalization of Eq.~\eqref{eq:E2bar_def},
\begin{equation}\label{eq:E2_flip}
\bar{\mathcal E}_{2,\rm hf}=\frac18\bigl(1+\hat c_\Theta^{-4}\bigr)\ \ \text{in the $(x,y)$ sector},\qquad
\bar{\mathcal E}_{2,\rm hf}=\frac18\bigl(1+\hat c_\Theta^{4}\bigr)\ \ \text{in the $(w,z)$ sector},
\end{equation}
\endgroup which is the same for every state of the sector, entangled or not, as Fig.~\ref{fig:massless_vs_massive}(b) shows for the $(x,y)$ sector at $\Theta=120^\circ$.
For the state $\cos\zeta\,|x\rangle+\sin\zeta\,|z\rangle$ of Fig.~\ref{fig:massless_vs_massive}(b), in which the helicity of the charged fermion is the same in the two configurations, the two values enter with the tree-level probabilities of $|x\rangle$ and $|z\rangle$.

With the two effects of the mass, the linear entropy of a state of one sector at high energies is
\begin{equation}\label{eq:E2_massive_complete}
\mathcal E_2=\frac{\Delta E^2}{E_{\rm c}^2}\left\{\Bigl[{I^{00}_{m}}+\frac{g^2}{\pi^2}\,{F_{\alpha\beta}(\Theta)}\Bigr]P_+P_-+\frac{g^2}{8\pi^2}\bigl(1+\hat c_\Theta^{\mp4}\bigr)\right\},
\end{equation}
up to terms that vanish as $m_{\rm c}/E_{\rm c}\to0$. The upper and lower signs correspond to $(\alpha,\beta)=(x,y)$ and $(w,z)$, respectively, with the same finite terms as in Eq.~\eqref{eq:Gamma3_explicit}.
The first term is the massless result of Sec.~\ref{sec:kraus} with $I^{00}_{m}$ in place of $I^{00}$, and the second is the helicity-flip term of Eq.~\eqref{eq:E2_flip}.
With $I^{00}_{m}$ in Eq.~\eqref{eq:Tm_high_energy}, the logarithm of Eq.~\eqref{eq:E2_massive_HE} comes with the constant $\ln(2\hat s_\Theta)-1/2+F_{\alpha\beta}$, and the helicity-flip term is present also for $P_+P_-=0$.
For the states in Fig.~\ref{fig:massless_vs_massive}, this approximation, including the tree-level weights for the $x,z$ superposition, agrees with the numerical integration to within two percent.

For Bell states at $\delta=m_{\rm c}/E_{\rm c}$, the mass increases the scaled entropy $\bar{\mathcal E}_2$ by $\hat c_\Theta^4/8$ for $|\Phi^\pm\rangle$ and by $\hat c_\Theta^{-4}/8$ for $|\Psi^\pm\rangle$ in the high-energy limit. In the first case the flipped amplitude is smaller and the increase is at most $1/8$. In the second case the flip can dominate at backward angles. At $\Theta=150^\circ$ and $m_{\rm c}/E_{\rm c}=0.01$, it accounts for $28$ of the $31$ units of scaled entropy for $|\Psi^+\rangle$, compared with a total of $2.9$ for massless fermions.

The state $|x\rangle$ isolates the flip contribution because the charged helicity is definite. At $\Theta=\pi/2$ the scaled entropy approaches $5/8$ as $m_{\rm c}/E_{\rm c}\to0$, giving the plateau in Fig.~\ref{fig:massive_states}. At zero mass it vanishes. Indeed, a cone of half-angle $\delta$ excludes a fraction $\delta^2/(\delta^2+\eta^2)$ of the flip radiation in the collinear approximation, as we have checked numerically. This fraction tends to one if we take $\eta\to0$ first and to zero if we remove the cone first.

Similar differences between the zero-mass theory and the small-mass limit occur in quark polarization~\cite{Korner:1993dy,Groote:1995yc,Groote:1996nc} and spin correlations~\cite{Tung:1997ur} in $e^+e^-$ annihilation at order $\alpha_s$. In radiative muon decay, electrons retain a right-handed component as their mass tends to zero~\cite{Sehgal:2003mu,Schulz:2004xd}.

\subsection{Kinematic threshold}
\label{sec:massive_threshold}

As $E_{\rm c}\to m_{\rm c}$ the collinear enhancement disappears and the available energy for radiation shrinks. The soft expansion requires
\begin{equation}\label{eq:massive_photon_endpoint}
{\Delta E\ll\omega_{\max},\qquad
\omega_{\max}=\frac{s-(m_{\rm n}+m_{\rm c})^2}{2\sqrt s}.}
\end{equation}
Since $\omega_{\max}$ vanishes at threshold, we first expand in $\Delta E$ and then take the threshold limit of its quadratic coefficient in the entropy.

We approach threshold at fixed scattering angle. Let $s_2$ and $s_4$ denote the incoming and outgoing spin projections of the charged fermion along a common fixed axis. In the gauge $\varepsilon^0=0$ and the limit $p_2=p_4=(m_{\rm c},\vec 0\,)$, the amplitudes in Eq.~\eqref{eq:a5fegs} reduce to
\begin{equation}\label{eq:Msub_threshold}
\mathcal M^{(0)}=\frac{2m_{\rm c}\,C}{\Lambda^2}\,\delta_{s_4s_2}\,J^0\,,\qquad
{\mathcal M^{\rm sub}_\lambda}=\frac{2g\,C}{\Lambda^2}\,\delta_{s_4s_2}\,\vec\varepsilon\cdot\vec J\,,\qquad
J^\mu\equiv\bar u_3\gamma^\mu u_1\,,
\end{equation}
where $J^\mu$ is the current of the neutral fermion.
The contributions of the two charged legs to $\mathcal M^{\rm sub}_\lambda$ add up to an amplitude that leaves the spin of the charged fermion unchanged: a photon emitted by a charged fermion at rest distinguishes the helicity configurations only through the space components of the neutral current.

\paragraph{Massive neutral fermion.}
As $E_{\rm c}\to m_{\rm c}$, that is, $|\vec{p}_2|\to0$, the components $\mathcal{I}_k^{\mu\nu}$ in Eq.~\eqref{eq:i2mngen} give
\begin{equation}
\mathcal{I}_k = \frac{1}{3m_{\rm c}^2} \left[ \text{diag} ( 3,1,1,1 )+ \mathcal{O} (|\vec{p}_2|/m_{\rm c}) \right],\label{eq:i2p1t0}
\end{equation}
for all three diagrams of Fig.~\ref{fig:fdre3}.
The leading term is isotropic, and for the diagram (c) it does not depend on the Feynman parameter $x$, so that the integration over $x$ is trivial.
For $m_{\rm n}\neq0$ the neutral fermion is at rest at threshold as well, the space components of its current vanish, and with them $\mathcal M^{\rm sub}_\lambda$ in Eq.~\eqref{eq:Msub_threshold}.
The coefficient of $\Delta E^2$ therefore vanishes as $|\vec p_2|^2/m_{\rm c}^2$, with a state-dependent prefactor, as illustrated in Fig.~\ref{fig:massive_states}.

\paragraph{Massless neutral fermion.}
For $m_{\rm n}=0$ the neutral fermion remains relativistic. Its current vanishes with its energy, but the spatial components relative to the time component remain finite at fixed angle.
The limit is that of a neutral fermion of energy $E_{\rm n}\ll m_{\rm c}$ scattering off a charged fermion at rest, for which $\omega_{\max}\simeq E_{\rm n}$.
The expansion of Eq.~\eqref{eq:i2p1t0} still holds, and we find
\begin{equation}\label{eq:E2_threshold_m1zero}
\mathcal{E}_2 =\frac{2g^2}{3\pi^2}\,\frac{\Delta E^2}{m_{\rm c}^2}\,\tan^2\frac{\Theta}{2}\;P^{(n)}_+\,P^{(n)}_-
+ \mathcal{O} (g^4, g^2|\vec{p}_2|/m_{\rm c}, g^2\Delta E^3/m_{\rm c}^3)\,,
\end{equation}
where $P^{(n)}_+=|c_y|^2+|c_z|^2$ and $P^{(n)}_-=|c_x|^2+|c_w|^2$ are the probabilities of the two helicities of the neutral fermion in the incoming state.
At high energy the logarithmic coefficient probes the charged helicity.
Near threshold the charged spin factors out of both amplitudes in Eq.~\eqref{eq:Msub_threshold}. The emission amplitude relative to the tree amplitude is then proportional to $\vec\varepsilon\cdot\vec J/J^0$. For the two neutral helicities we find
\begin{equation}\label{eq:neutral_threshold_current}
\frac{\vec J_\pm}{J^0_\pm}
=\left(\tan\frac{\Theta}{2},\,\pm i\tan\frac{\Theta}{2},\,1\right),
\qquad
\left|\frac{J^y_+}{J^0_+}-\frac{J^y_-}{J^0_-}\right|^2=4\tan^2\frac{\Theta}{2}.
\end{equation}
Only the component perpendicular to the scattering plane changes sign, so the photon polarization can carry information about the neutral helicity. The squared magnitude of the difference gives the angular dependence in Eq.~\eqref{eq:E2_threshold_m1zero}.
The quadratic coefficient vanishes for a definite neutral helicity, as in $|x\rangle$ or $(|y\rangle+|z\rangle)/\sqrt2$. When both helicities are populated, the angular dependence is the same as for $xz$ and $yw$ in Eq.~\eqref{eq:d_explicit}. The expansion is not uniform as $\Theta\to\pi$.

\section{Conclusions}
\label{sec:conclusions}

In this work we have studied the infrared structure of soft-photon-induced decoherence in the scattering of a charged and a neutral fermion through a vector--vector contact interaction.
Starting with a pure incoming state, we computed the loss of purity of the outgoing fermion pair upon tracing over unresolved photons.
At one loop and fixed hard momenta, we find that the loss of purity is free of soft divergences but is in general not collinear safe. We studied this sensitivity by comparing two collinear regulators, an angular cutoff $\delta$ and the mass $m_{\rm c}$ of the charged fermion.

\enlargethispage{14pt}At leading order in the soft expansion, photon emission multiplies all helicity amplitudes by the same factor and therefore leaves the helicity superposition of the fermion pair unchanged.
The Sudakov double logarithm that suppresses the rate for events with no resolved photon drops out of the normalized density matrix.
A term linear in the photon energy resolution $\Delta E$ could arise from the cross term between the leading and subleading emission amplitudes.
At one loop, however, only the component of the emission amplitude orthogonal to the tree-level state of the fermion pair contributes to the loss of purity.
Projecting onto this subspace removes the leading amplitude and, with it, the cross term.
The remaining component of the subleading amplitude is independent of the photon energy, while the photon phase space supplies one power of the energy.
Integrating up to $\Delta E$ therefore gives a loss of purity proportional~to~$\Delta E^2$.

For massless fermions, the loss of coherence between two helicity configurations is proportional to the squared difference of their subleading soft factors. If the charged helicities differ, the collinear logarithm that accompanies $\ln(Q/\Delta E)$ in the Sudakov suppression of the rate also enhances the fractional loss of coherence, which starts at order $(\Delta E/E_{\rm c})^2$. Even though the neutral fermion does not radiate, soft photons emitted by the charged fermion can carry information about the neutral fermion's helicity. At subleading order, they probe the angular dependence of the hard scattering amplitude, which differs for the two neutral helicities. When only the neutral helicity differs, the collinear logarithm cancels, but a finite loss of coherence remains.

In the massless calculation, the angular cutoff excludes photons emitted within narrow cones around the incoming and outgoing directions of the charged fermion. When the charged fermion has a nonzero mass, we can integrate over all photon directions. At high energies, the two calculations give the same coefficient of the collinear logarithm but different finite terms. One reason is that a nonzero mass allows the charged fermion to flip its helicity. The flip amplitude vanishes with $m_{\rm c}$ at fixed angle, yet integration over angles of order $m_{\rm c}/E_{\rm c}$ gives a finite flip probability. For example, if the incoming fermions have definite and opposite helicities, the outgoing pair remains pure at zero mass but can lose purity in the small-mass limit.

The helicity dependence also changes with energy. At high energies the product of the probabilities of the two charged helicities determines the coefficient of the collinear logarithm. Near threshold the collinear enhancement disappears. If the neutral fermion is massless, the coefficient of $\Delta E^2$ in the loss of purity is then proportional to the product of the probabilities of its two helicities. If both fermions are massive, this coefficient vanishes at threshold.

A loss of purity need not imply a loss of entanglement. Consider two outgoing states at tree level, a Bell state and a product state in which the charged fermion is in an equal superposition of helicities. The two charged helicities are equally probable in both states, so the loss of purity is the same at leading logarithmic accuracy. For the Bell state this loss equals the decrease in concurrence. For the product state the charged fermion becomes mixed while the concurrence remains zero.

One question for future work is how the photon-energy threshold affects the loss of purity beyond one loop.
The total energy of two or more photons can exceed $\Delta E$ even if the energy of each photon is below this threshold.
For massive charged particles, the soft theorem of Ref.~\cite{Engel:2023rxp} provides a starting point for calculating the loss of purity with the threshold applied either to each photon separately or to their total energy.

A second question is whether unresolved soft gluons can reduce helicity coherence already at leading order in the soft expansion. In QED the leading soft factor cancels because it multiplies all helicity amplitudes equally. In a non-Abelian gauge theory the leading soft current acts on the color indices of the hard amplitude~\cite{Becher:2014oda,Catani:2000pi}. If different helicity amplitudes have different color structures, the sum over colors need not give a common factor that cancels upon normalization.

Furthermore, it would be interesting to study how NLO corrections affect the connection between entanglement and symmetries in low-energy hadronic scattering~\cite{Beane:2018oxh,Low:2021ufv,Liu:2022grf,Hu:2025lua,Sone:2026jmo,Low:2026evp} and in the Higgs sector~\cite{Carena:2023vjc,Carena:2025wyh,Busoni:2025dns}. Such an analysis must include virtual corrections, which can change the entanglement while preserving purity.
More generally, one can ask whether radiative corrections shift the extrema of entanglement and magic as functions of the scattering angle or the couplings. This question arises in studies of flavor mixing~\cite{Thaler:2024anb} and of entanglement and magic in QED~\cite{Cervera-Lierta:2017tdt,Liu:2025qfl}. Other examples include the dependence of magic on gauge couplings~\cite{Liu:2025bgw,Li:2026zum,Liu:2026gju} and magic in gluon and graviton scattering~\cite{Gargalionis:2025iqs}. A related question is how unresolved radiation affects the connection between entanglement entropy and scattering cross sections established for incoming wave packets~\cite{Low:2024hvn,Low:2024mrk}.

\hspace{0pt minus 1pt}Finally, consider decoherence induced by the emission of soft Nambu--Goldstone bosons. In QED the leading soft factor drops out upon normalization. In a nonlinear sigma model the emission amplitude itself vanishes in the soft limit by Adler's zero~\cite{Adler:1964um}. The first nonvanishing term in the single-soft theorem depends on the flavors of the hard particles~\cite{Cachazo:2016njl,Low:2017mlh,Low:2018acv}. It remains to be seen whether the infrared constraints that determine the effective Lagrangian~\cite{Low:2014nga,Low:2018acv} and its derivative expansion~\cite{Cheung:2014dqa,Low:2019ynd} also fix the loss of flavor coherence when we trace over unresolved Nambu--Goldstone bosons.

\section*{Acknowledgements}
We thank Rafael Aoude, Spencer Chang, Thomas Driscoll, Tao Han, Fabio Maltoni, Jesse Thaler, and Lian-Tao Wang for useful discussions.
I.L. and S.T. are supported in part by the U.S. Department of Energy (DOE) under contracts \mbox{DE-SC0023522} and \mbox{DE-SC0010143} (Northwestern) and 89243024CSC000002 (QuantISED Program).
The work of I.L. and S.T. was also supported in part by the DOE Office of Science, Office of High Energy and Nuclear Physics, through the Genesis Mission under Contract No.~\mbox{DE-AC02-06CH11357}.
S.T. was also supported by the Swiss National Science Foundation under project P5R5PT\_222350.
He thanks the CERN TH Department for hospitality.
Z.Y. is supported by IHEP under Grant No.~E5515AU1.
We acknowledge the use of Claude (Anthropic) and ChatGPT (OpenAI) for assistance with computations, writing, and figure generation. The authors take full responsibility for the correctness and scientific value of the work.

\providecommand{\href}[2]{#2}\begingroup\raggedright\endgroup

\appendix

\section{Soft Angular Integrals}
\label{app:integrals}

\subsection{Kinematics in the centre-of-mass frame}
\label{app:cm_setup}

\paragraph{Hard momenta.}
We work in the centre-of-mass frame of the $2\to 2$ process. For elastic massless scattering, all four external particles share the common energy $E = \sqrt{s}/2$, and we choose axes so that the incoming legs are back-to-back along $\pm\hat z$:
\begin{equation}\label{eq:cm_p12}
p_1^\mu = E(1,0,0,+1),\qquad p_2^\mu = E(1,0,0,-1).
\end{equation}
The scattering plane is the $xz$-plane, with scattering angle $\Theta$ measured from $\hat p_1$:
\begin{equation}\label{eq:cm_p34}
p_3^\mu = E(1,\sin\Theta,0,\cos\Theta),\qquad
p_4^\mu = E(1,-\sin\Theta,0,-\cos\Theta).
\end{equation}
Momentum conservation $p_1+p_2=p_3+p_4$ holds by construction, and the Mandelstam invariants are
\begin{equation}\label{eq:mandelstams}
s = 4E^2,\qquad t = -4E^2\,\hat s_\Theta^2,\qquad u = -4E^2\,\hat c_\Theta^2,
\end{equation}
satisfying $s+t+u=0$, where $\hat c_\Theta\equiv\cos(\Theta/2)$ and $\hat s_\Theta\equiv\sin(\Theta/2)$ are the half-angle shorthands for the hard scattering angle used throughout this appendix (paralleled by $c_\theta\equiv\cos(\theta/2)$, $s_\theta\equiv\sin(\theta/2)$ for the soft-photon polar angle introduced below).

\paragraph{Cone regulator.}
Legs $2$ and $4$ carry the charged fermion $\psi_{\rm c}$ and legs $1$ and $3$ the neutral fermion $\psi_{\rm n}$. The incoming and outgoing charged directions have polar and azimuthal angles $(\pi,0)$ and $(\pi-\Theta,\pi)$, respectively. The unresolved photon has momentum
\begin{equation}\label{eq:q_param}
q^\mu = \omega\,\hat q^\mu,\qquad \hat q^\mu = (1,\hat n),\qquad \hat n=(\sin\theta\cos\phi,\sin\theta\sin\phi,\cos\theta),
\end{equation}
with $\omega>0$ and polar and azimuthal angles $(\theta,\phi)$. To regulate the singularities at $p_i\cdot\hat q=0$, we exclude a cone of half-angle $\delta$ around each charged leg and integrate over
\begin{equation}\label{eq:cone_def}
\Omega_{\rm reg} = \bigl\{\hat n\in S^2 :\ \cos[\angle(\hat n,\hat p_2)]<\cos\delta\ \text{and}\ \cos[\angle(\hat n,\hat p_4)]<\cos\delta\bigr\}.
\end{equation}
The cone about leg~$2$ covers $\theta>\pi-\delta$ for every $\phi$. For leg~$4$ the excluded cap satisfies
$\cos\theta\cos\Theta+\sin\theta\sin\Theta\cos\phi<-\cos\delta$.
For unequal cones we use $\delta_2$ and $\delta_4$ in the respective angular cuts.

\paragraph{Spinors.}
For a massless 4-momentum $p^\mu = E(1,\sin\theta\cos\phi,\sin\theta\sin\phi,\cos\theta)$ the commuting Weyl spinors are
\begin{equation}\label{eq:spinor_def}
|p\rangle = \sqrt{2E}\begin{pmatrix} c\,e^{-i\phi/2}\\ s\,e^{+i\phi/2}\end{pmatrix},\qquad
|p] = \sqrt{2E}\begin{pmatrix} c\,e^{+i\phi/2}\\ s\,e^{-i\phi/2}\end{pmatrix},
\end{equation}
with $c\equiv\cos(\theta/2)$, $s\equiv\sin(\theta/2)$. These satisfy $|p\rangle[p| = p_\mu\sigma^\mu_{\alpha\dot\alpha}$ and, for real momenta, $|p]=|p\rangle^*$. Applying the definition of Eq.~\eqref{eq:spinor_def} to the four hard legs of Eqs.~\eqref{eq:cm_p12}--\eqref{eq:cm_p34} and absorbing the overall $e^{\pm i\pi/2}$ phase of leg~$4$ into a little-group choice gives
\begin{equation}\label{eq:hard_spinors}
\begin{aligned}
|1\rangle &= \sqrt{2E}\binom{1}{0}, &
|2\rangle &= \sqrt{2E}\binom{0}{1}, \\[2pt]
|3\rangle &= \sqrt{2E}\binom{\hat c_\Theta}{\hat s_\Theta}, &
|4\rangle &= \sqrt{2E}\binom{-\hat s_\Theta}{\hat c_\Theta},
\end{aligned}
\end{equation}
and $|i]=|i\rangle$ for $i\in\{1,2,3,4\}$, since all spatial momenta lie in the $xz$-plane. The spinor brackets follow from $\langle ij\rangle = \lambda_i^1\lambda_j^2-\lambda_i^2\lambda_j^1$ and analogously for $[ij]$:
\begin{equation}\label{eq:hard_brackets}
\begin{aligned}
\langle 12\rangle &= 2E,                 & \langle 13\rangle &= 2E\,\hat s_\Theta,    & \langle 14\rangle &= 2E\,\hat c_\Theta,  \\
\langle 23\rangle &= -2E\,\hat c_\Theta, & \langle 24\rangle &= 2E\,\hat s_\Theta,    & \langle 34\rangle &= 2E,
\end{aligned}
\end{equation}
with $[ij]=\langle ij\rangle$ for our real-in-$xz$-plane momenta and the mostly-minus metric $(+,-,-,-)$. By direct substitution one verifies $\langle ij\rangle^2 = 2\,p_i\cdot p_j$ for distinct legs (note the antisymmetric bracket $\langle ji\rangle=-\langle ij\rangle$ implies $\langle ij\rangle[ji]=-2\,p_i\cdot p_j$), reproducing the Mandelstam values in Eq.~\eqref{eq:mandelstams}. For the soft photon at $(\theta,\phi)$, the definition of the spinors in Eq.~\eqref{eq:spinor_def} gives
\begin{equation}\label{eq:q_spinor}
|\hat q\rangle = \sqrt{2}\begin{pmatrix} c_\theta\,e^{-i\phi/2}\\ s_\theta\,e^{+i\phi/2}\end{pmatrix},\qquad
|\hat q] = \sqrt{2}\begin{pmatrix} c_\theta\,e^{+i\phi/2}\\ s_\theta\,e^{-i\phi/2}\end{pmatrix},
\end{equation}
so that for each leg $i$,
\begin{equation}\label{eq:photon_spinor_normalization}
\hat q_{\alpha\dot\alpha}=\lambda_{\hat q,\alpha}\tilde\lambda_{\hat q,\dot\alpha},\qquad
\langle\hat q\,i\rangle[\hat q\,i]=|\langle\hat q\,i\rangle|^2=2p_i\cdot\hat q.
\end{equation}

\paragraph{Tree amplitudes.}
With the labels of Eq.~\eqref{eq:XYWZ_def}, the operator in Eq.~\eqref{eq:VV_op} gives four nonzero amplitudes,
\begin{align}
\mathcal M^{(0)}_x &= \frac{2C}{\Lambda^2}\,\langle 3\,2\rangle[4\,1],
&
\mathcal M^{(0)}_y &= \frac{2C}{\Lambda^2}\,\langle 4\,1\rangle[3\,2], \label{eq:AX_AY}\\
\mathcal M^{(0)}_w &= \frac{2C}{\Lambda^2}\,\langle 3\,4\rangle[1\,2],
&
\mathcal M^{(0)}_z &= \frac{2C}{\Lambda^2}\,[3\,4]\langle 1\,2\rangle. \label{eq:AW_AZ}
\end{align}
They follow from the Fierz identities for two-component spinors.
With the brackets of Eq.~\eqref{eq:hard_brackets} the two amplitudes of each sector have equal magnitude, and those of the $(x,y)$ sector are smaller than those of the $(w,z)$ sector by the factor $\hat c_\Theta^2$, as stated in Sec.~\ref{sec:setup}.

\subsection{Soft factors in the centre-of-mass frame}
\label{app:s0_cm}

\paragraph{From the soft theorem to spinor variables.}
For a photon of positive helicity with reference spinor $r$, the contribution of a single charged leg $i$ to $S^{(0)}$ in Eq.~\eqref{eq:S0_def} is
\begin{equation}
g\,\frac{p_i\!\cdot\!\varepsilon^{+}(q;r)}{p_i\!\cdot q}
=
g\sqrt{2}\,\frac{\langle r\,i\rangle}{\langle r\,q\rangle\langle q\,i\rangle},
\end{equation}
so that
\begin{equation}
S^{(0)}_{+}
=
g\sqrt{2}\left[
\frac{\langle r4\rangle}{\langle rq\rangle\langle q4\rangle}
-\frac{\langle r2\rangle}{\langle rq\rangle\langle q2\rangle}
\right].
\end{equation}
By the Schouten identity,
$\langle r4\rangle\langle q2\rangle-\langle r2\rangle\langle q4\rangle
=-\,\langle 2 4\rangle\langle r q\rangle$,
the reference spinor cancels, and the factor for negative helicity follows by exchanging angle and square brackets:
\begin{equation}\label{eq:S0_pm}
S^{(0)}_{+}
= g\sqrt{2}\,\frac{\langle 2 4\rangle}{\langle 2 q\rangle\langle q 4\rangle},
\qquad
S^{(0)}_{-}
= g\sqrt{2}\,\frac{[2 4]}{[2 q][q 4]}.
\end{equation}
For massless fermions the subleading soft factor of Eq.~\eqref{eq:S1_def} is in this notation the differential operator~\cite{Casali:2014xpa, Luo:2014wea}
\begin{align}
S^{(1)}_{+}(2\to4)
&=g\sqrt{2}
\left(
\frac{1}{\langle q4\rangle}\,\tilde\lambda_{q}^{\dot a}\frac{\partial}{\partial\tilde\lambda_{4}^{\dot a}}
+\frac{1}{\langle q2\rangle}\,\tilde\lambda_{q}^{\dot a}\frac{\partial}{\partial\tilde\lambda_{2}^{\dot a}}
\right),\label{eq:S1_plus}\\
S^{(1)}_{-}(2\to4)
&=g\sqrt{2}
\left(
\frac{1}{[q4]}\,\lambda_{q}^{ a}\frac{\partial}{\partial\lambda_{4}^{ a}}
+\frac{1}{[q2]}\,\lambda_{q}^{ a}\frac{\partial}{\partial\lambda_{2}^{ a}}
\right),\label{eq:S1_minus}
\end{align}
where $\lambda_i^a$ and $\tilde\lambda_i^{\dot a}$ are the components of the spinors $|i\rangle$ and $|i]$ of leg~$i$, with $i=q$ for the photon, and repeated indices are summed.
Each term replaces a spinor of a charged leg by the corresponding spinor of the photon. For example, $\tilde\lambda_q^{\dot a}\,\partial/\partial\tilde\lambda_4^{\dot a}$ turns $[41]$ into $[q1]$.

In the all-outgoing convention of the references above, the two ends of the charged line enter with opposite signs. For the physical line $2\to4$, crossing leg~$2$ changes the sign of its term, giving the two plus signs in Eqs.~\eqref{eq:S1_plus} and~\eqref{eq:S1_minus}.

Equation~\eqref{eq:S0_pm} fixes the normalization. As a check of the relative sign, the two external-line insertions in App.~\ref{app:order_omega} reproduce the derivative result for all eight combinations of photon and fermion helicities.

\paragraph{Leading soft factor.} Here and in the rest of this appendix the leading soft factor of Eq.~\eqref{eq:S0_pm} is evaluated with the spinors of $\hat q$, that is, with the energy of the photon removed: $S^{(0)}_\lambda(\hat q)=\omega\,S^{(0)}_\lambda$.
The subleading soft factors do not depend on $\omega$.
Substituting the spinors of the fermions, Eq.~\eqref{eq:hard_spinors}, and of the photon, Eq.~\eqref{eq:q_spinor}, into $S^{(0)}_\pm(\hat q)$ gives
\begin{equation}\label{eq:S0_pm_CM}
S^{(0)}_{+}(\theta,\phi) = -\frac{g\,\hat s_\Theta}{\sqrt 2\,c_\theta\bigl(c_\theta\hat c_\Theta\,e^{-i\phi} + s_\theta\hat s_\Theta\bigr)},\qquad
S^{(0)}_{-}(\theta,\phi) = -\frac{g\,\hat s_\Theta}{\sqrt 2\,c_\theta\bigl(c_\theta\hat c_\Theta\,e^{+i\phi} + s_\theta\hat s_\Theta\bigr)},
\end{equation}
related by $S^{(0)}_{-}(\theta,\phi) = S^{(0)}_{+}(\theta,-\phi)$. The squared sum reduces to the gauge-invariant dipole form
\begin{equation}\label{eq:S0_sq_dipole}
\sum_{\lambda=\pm}|S^{(0)}_\lambda|^2
\;=\;
+\,2g^2\,\frac{p_2\cdot p_4}{(p_2\cdot\hat q)\,(p_4\cdot\hat q)}
\;=\;
\frac{4g^2\,\hat s_\Theta^2}{(1+\cos\theta)\,\bigl(1 + \cos\Theta\cos\theta + \sin\Theta\sin\theta\cos\phi\bigr)},
\end{equation}
i.e.\ a single eikonal dipole between the charged legs $2,4$ with the expected $1/(p_i\!\cdot\!\hat q)$ behavior at each charged-leg collinear direction.

\paragraph{Subleading soft factors.} Acting with the operators $S^{(1)}_\pm$ on the four tree amplitudes of Eqs.~\eqref{eq:AX_AY}--\eqref{eq:AW_AZ} one finds, with the common prefactor $\kappa\equiv 2g\sqrt{2}\,C/\Lambda^2$,
\begin{equation}\label{eq:S1_XY_actions}
\begin{aligned}
S^{(1)}_{+}(2\to4)[\mathcal M^{(0)}_x]
&=\kappa\,\frac{\langle32\rangle[q1]}{\langle q4\rangle},
&
S^{(1)}_{-}(2\to4)[\mathcal M^{(0)}_x]
&=+\kappa\,\frac{[41]\langle3q\rangle}{[q2]},\\
S^{(1)}_{+}(2\to4)[\mathcal M^{(0)}_y]
&=+\kappa\,\frac{\langle41\rangle[3q]}{\langle q2\rangle},
&
S^{(1)}_{-}(2\to4)[\mathcal M^{(0)}_y]
&=+\kappa\,\frac{[32]\langle q1\rangle}{[q4]},
\end{aligned}
\end{equation}
and
\begin{equation}\label{eq:S1_WZ_actions}
\begin{aligned}
S^{(1)}_{+}(2\to4)[\mathcal M^{(0)}_w]
&=-\kappa\,\frac{\langle34\rangle[q1]}{\langle q2\rangle},
&
S^{(1)}_{-}(2\to4)[\mathcal M^{(0)}_w]
&=\kappa\,\frac{[12]\langle3q\rangle}{[q4]},\\
S^{(1)}_{+}(2\to4)[\mathcal M^{(0)}_z]
&=-\kappa\,\frac{\langle12\rangle[q3]}{\langle q4\rangle},
&
S^{(1)}_{-}(2\to4)[\mathcal M^{(0)}_z]
&=-\kappa\,\frac{[34]\langle q1\rangle}{[q2]}.
\end{aligned}
\end{equation}
The dependence on the photon direction associated with the neutral line enters through the brackets $[q1]$, $\langle q1\rangle$, $[3q]$ and $\langle 3q\rangle$. Configurations with the same charged helicity can thus have different numerators at generic angles. Their collinear residues agree when the derivative acts on the same charged spinor (see App.~\ref{app:D_full}).
Dividing by the tree amplitudes and substituting the spinors above gives the functions $S^{(1)}_{\lambda,\alpha}(\hat q)$ of Eq.~\eqref{eq:S1_channel}. The two opposite-chirality configurations yield
\begin{subequations}\label{eq:s1_XY}
\begin{align}
S^{(1)}_{+,x}(\theta,\phi) &= \frac{g}{\sqrt 2\,E\,\hat c_\Theta}\,\frac{s_\theta}{c_\theta\hat c_\Theta + s_\theta\hat s_\Theta\,e^{+i\phi}},\label{eq:s1_XY_xp}\\
S^{(1)}_{-,x}(\theta,\phi) &= -\frac{g}{\sqrt 2\,E}\,\bigl(\tan(\Theta/2)\,e^{-i\phi} - \tan(\theta/2)\bigr),\label{eq:s1_XY_xm}\\
S^{(1)}_{+,y}(\theta,\phi) &= -\frac{g}{\sqrt 2\,E}\,\bigl(\tan(\Theta/2)\,e^{+i\phi} - \tan(\theta/2)\bigr),\label{eq:s1_XY_yp}\\
S^{(1)}_{-,y}(\theta,\phi) &= \frac{g}{\sqrt 2\,E\,\hat c_\Theta}\,\frac{s_\theta}{c_\theta\hat c_\Theta + s_\theta\hat s_\Theta\,e^{-i\phi}},
\label{eq:s1_XY_ym}
\end{align}
\end{subequations}
and the same-chirality configurations yield
\begin{subequations}\label{eq:s1_WZ}
\begin{align}
S^{(1)}_{+,w}(\theta,\phi) &= \frac{g}{\sqrt 2\,E}\,\tan(\theta/2),\label{eq:s1_WZ_wp}\\
S^{(1)}_{-,w}(\theta,\phi) &= \frac{g}{\sqrt 2\,E}\,\frac{s_\theta\hat c_\Theta\,e^{+i\phi} - c_\theta\hat s_\Theta}{c_\theta\hat c_\Theta\,e^{+i\phi} + s_\theta\hat s_\Theta},\label{eq:s1_WZ_wm}\\
S^{(1)}_{+,z}(\theta,\phi) &= \frac{g}{\sqrt 2\,E}\,\frac{s_\theta\hat c_\Theta - c_\theta\hat s_\Theta\,e^{+i\phi}}{c_\theta\hat c_\Theta + s_\theta\hat s_\Theta\,e^{+i\phi}},\label{eq:s1_WZ_zp}\\
S^{(1)}_{-,z}(\theta,\phi) &= \frac{g}{\sqrt 2\,E}\,\tan(\theta/2).
\label{eq:s1_WZ_zm}
\end{align}
\end{subequations}
The terms from leg~$2$ contain only a constant and first harmonics in $\phi$. For leg~$4$ the azimuth also enters the denominator, generating higher harmonics. Its squared modulus gives the same angular factor $p_4\cdot\hat q/(2E)$ as in the eikonal dipole. We use this common denominator in the angular integrations below.

\subsection{\texorpdfstring{Explicit evaluation of $I^{00}$}{Explicit evaluation of I00}}
\label{app:T_full}

The $\LxL$ contribution to $I_{\alpha\beta}(\Delta E)$ in Eq.~\eqref{eq:Iab_expansion} is $I^{00}L_{\rm IR}(\Delta E)$, with angular coefficient
\begin{equation}
I^{00} = \frac{1}{2(2\pi)^3}\sum_{\lambda=\pm}\int_{\Omega_{\rm reg}} d\Omega_{\hat q}\;|S^{(0)}_\lambda|^2.
\end{equation}
Substituting the dipole form Eq.~\eqref{eq:S0_sq_dipole} of the helicity-summed soft factor and using $1-\hat p_i\!\cdot\!\hat n = 2\sin^2(\theta_i/2)$, where $\theta_i$ denotes the angle between the soft photon and charged leg $i$,
\begin{equation}\label{eq:T_integrand}
\sum_\lambda |S^{(0)}_\lambda|^2 \;=\; \frac{g^2\,\hat s_\Theta^2}{\sin^2(\theta_2/2)\,\sin^2(\theta_4/2)},
\end{equation}
so that
\begin{equation}\label{eq:T_starting}
I^{00} = \frac{g^2\,\hat s_\Theta^2}{2(2\pi)^3}\int_{\Omega_{\rm reg}} \frac{d\Omega_{\hat q}}{\sin^2(\theta_2/2)\,\sin^2(\theta_4/2)}\,.
\end{equation}
Introducing a Feynman parameter $x\in[0,1]$,
\begin{equation}
\frac{1}{(1-\hat p_2\!\cdot\!\hat n)(1-\hat p_4\!\cdot\!\hat n)}
=\int_0^1 \frac{dx}{[\,1 - \hat p(x)\!\cdot\!\hat n\,]^2},\qquad
\hat p(x) \equiv x\,\hat p_2 + (1-x)\,\hat p_4,
\end{equation}
gives a single denominator with its axis along the weighted sum $\hat p(x)$ of the two charged directions. The magnitude of this vector is
\begin{equation}
|\hat p(x)|^2 \;=\; 1 - 4\,x(1-x)\,\hat s_\Theta^2 \;\equiv\; r^2(x),
\end{equation}
and the unit vector $\hat p_u(x)\equiv\hat p(x)/r(x)$ defines an effective polar axis for the photon at each $x$. The inner angular integral over the full sphere is the standard dipole result
\begin{equation}
\int_{S^2} \frac{d\Omega_{\hat q}}{[1-r(x)\,\hat p_u(x)\!\cdot\!\hat n]^2}
\;=\;
\frac{4\pi}{1-r^2(x)}
\;=\;
\frac{\pi}{x(1-x)\,\hat s_\Theta^2}\,.
\end{equation}

Restricting the angular integration to $\Omega_{\rm reg}$ excludes symmetric cones of geometric half-opening $\delta$ around $\hat p_{2,4}$, with the same $\delta$ as in the main text. In the parameter representation this regulates the endpoint regions $x\to0,1$, with endpoint scales of order $\delta^2/\hat s_\Theta^2$. This determines the logarithmic coefficient, but not the finite matching constant:
\begin{equation}
\int_{x_{\rm min}}^{x_{\rm max}} \!\frac{dx}{x(1-x)}
\;=\;
\ln\!\frac{(1-x_{\rm min})\,x_{\rm max}}{x_{\rm min}\,(1-x_{\rm max})}
\;=\;
4\,\ln\!\frac{\hat s_\Theta}{\delta} + \text{terms finite as }\delta\to0\,.
\end{equation}
For the two geometric cones defined in the centre-of-mass frame, direct angular integration fixes the finite part as well as the logarithm:
\begin{equation}\label{eq:T_explicit}
I^{00}=\frac{g^2}{\pi^2}\ln\!\frac{2\hat s_\Theta}{\delta}+\mathcal O(\delta^2)\,.
\end{equation}
The coefficient of $\ln(1/\delta)$ is independent of the hard angle. The finite term depends on the frame in which the cones are defined. As a check of the factor of two, for back-to-back directions the dipole integral reduces to
\begin{equation}\label{eq:back_to_back_soft_integral}
\frac{g^2}{2\pi^2}\int_\delta^{\pi-\delta}\frac{d\theta}{\sin\theta}
=\frac{g^2}{\pi^2}\ln\cot\frac{\delta}{2}.
\end{equation}
This check applies to the dipole alone.

The diagonal coefficients $I^{11}_{\alpha\alpha}$ of App.~\ref{app:D_full} carry the same collinear logarithm, so $I^{00}$ accounts for the cone dependence in both sectors up to terms of order $\delta^2$.
These expressions hold at wide angles, $\delta\ll\hat s_\Theta$, where the cones are small compared with the angle between the two charged legs.
The limits $\Theta\to0$, in which the two charged legs become collinear, and $\Theta\to\pi$, in which the expressions that contain inverse powers of $\hat c_\Theta$ are not uniform, require a separate treatment.

\subsection{\texorpdfstring{Explicit evaluation of $I^{01}_{\alpha\beta}$}{Explicit evaluation of I01}}
\label{app:C_full}

The $\LxSL$ interference contributes $\Delta E\,I^{01}_{\alpha\beta}$ to $I_{\alpha\beta}(\Delta E)$. Its angular coefficient is
\begin{equation}\label{eq:Cab_def_app}
I^{01}_{\alpha\beta} = \frac{1}{2(2\pi)^3}\sum_{\lambda=\pm}\int_{\Omega_{\rm reg}} d\Omega_{\hat q}\;\bigl(S^{(0)}_\lambda\,S^{(1)*}_{\lambda,\beta} + S^{(1)}_{\lambda,\alpha}\,S^{(0)*}_\lambda\bigr).
\end{equation}
Substituting the soft factors of App.~\ref{app:s0_cm}, we find at every direction of the photon
\begin{equation}\label{eq:Cab_z}
\sum_{\lambda=\pm}S^{(0)}_\lambda S^{(1)*}_{\lambda,\alpha}
=g^2\left(\frac{1}{p_4\cdot\hat q}-\frac{1}{p_2\cdot\hat q}\right),
\qquad\forall\,\alpha\in\{x,y,w,z\},
\end{equation}
which is real and universal.
Each of the two terms of the sum over $\lambda$ depends on the configuration, and the dependence cancels between them by momentum conservation.
For configuration $x$, Schouten's identity separates the universal dipole from a term whose numerator vanishes for tree-level $2\to2$ kinematics:
\begin{equation}\label{eq:Cab_schouten}
\sum_{\lambda=\pm}S^{(0)}_\lambda S^{(1)*}_{\lambda,x}
=g^2\left(\frac{1}{p_4\cdot\hat q}-\frac{1}{p_2\cdot\hat q}\right)
+\frac{2g^2\bigl(\langle12\rangle[23]-\langle14\rangle[43]\bigr)}{\langle2\hat q\rangle[\hat q4]\langle41\rangle[32]}\,.
\end{equation}
Indeed, contracting $p_2-p_4=p_3-p_1$ with the external spinors turns this numerator's bracket difference into $\langle13\rangle[33]-\langle11\rangle[13]=0$. The dipole in Eq.~\eqref{eq:Cab_z} is all that remains.
Integrating the dipole over the allowed directions therefore gives
\begin{equation}\label{eq:Cab_factorised}
I^{01}_{\alpha\beta}
=\frac{g^2}{(2\pi)^3}\int_{\Omega_{\rm reg}}\!d\Omega_{\hat q}\,
\left(\frac{1}{p_4\cdot\hat q}-\frac{1}{p_2\cdot\hat q}\right)
=0\,,
\end{equation}
which is the result for $I^{01}_{\alpha\beta}$ quoted in Eq.~\eqref{eq:CXY_universal}.
The integral vanishes for symmetric cones because the two charged legs have the same energy, and the exchange of their directions exchanges the two cones and the two terms of the integrand.
For unequal cones the integral need not vanish. Since its value is common to all configurations, normalization still removes the term linear in $\Delta E$.

\subsection{\texorpdfstring{Explicit evaluation of $I^{11}_{\alpha\beta}$}{Explicit evaluation of I11}}
\label{app:D_full}

The $\SLxSL$ contribution is $\Delta E^2 I^{11}_{\alpha\beta}$. Its angular coefficient is
\begin{equation}\label{eq:Dab_def}
I^{11}_{\alpha\beta}
\;=\;
\frac{1}{4(2\pi)^3}\sum_{\lambda=\pm}\int_{\Omega_{\rm reg}}\! d\Omega_{\hat q}\;
S^{(1)}_{\lambda,\alpha}(\hat q)\,S^{(1)*}_{\lambda,\beta}(\hat q)\,,
\end{equation}
where the integrand can be singular along either charged leg.
Reversing all helicities relates pairs of coefficients. To determine which overlaps contain a logarithm, we also need the residue for each photon helicity separately at each charged leg.

The explicit forms~\eqref{eq:s1_XY}--\eqref{eq:s1_WZ} obey
\begin{equation}\label{eq:helicity_flip}
S^{(1)}_{-,y}(\theta,\phi) \;=\; \bigl[S^{(1)}_{+,x}(\theta,\phi)\bigr]^*\,,\qquad
S^{(1)}_{-,z}(\theta,\phi) \;=\; \bigl[S^{(1)}_{+,w}(\theta,\phi)\bigr]^*\,,
\end{equation}
together with $S^{(1)}_{+,y}=[S^{(1)}_{-,x}]^*$ and $S^{(1)}_{+,z}=[S^{(1)}_{-,w}]^*$, which express the reversal of all helicities. The integrand $\sum_\lambda |S^{(1)}_{\lambda,\alpha}|^2$ is therefore invariant under $x\leftrightarrow y$ and $w\leftrightarrow z$, so that
\begin{equation}\label{eq:D_pairwise}
I^{11}_{xx}=I^{11}_{yy}\,,\qquad I^{11}_{ww}=I^{11}_{zz}\,.
\end{equation}

\paragraph{Pole residues of the subleading soft factor.}
The subleading soft factor at leg~$2$ with positive-helicity photon is the LBK derivative
\begin{equation}\label{eq:LBK_leg2}
S^{(1)}_{+}\Big|_{\text{leg 2}} \;=\; g\sqrt 2\,\frac{1}{\langle q\,2\rangle}\,\tilde\lambda_q^{\dot a}\,\frac{\partial}{\partial\tilde\lambda_2^{\dot a}}\,,
\end{equation}
with $\langle q\,2\rangle\to 0$ for $\hat q\to\hat p_2$. To see which configurations have a pole, consider the dependence of the tree amplitudes in Eqs.~\eqref{eq:AX_AY} and~\eqref{eq:AW_AZ} on the spinors of leg~2.
At this leg $x$ and $z$ depend only on the angle spinor $\lambda_2$, whereas $y$ and $w$ depend only on the square spinor $\tilde\lambda_2$. For a positive-helicity photon the derivative with respect to $\tilde\lambda_2$ thus leaves a pole only for $y$ and $w$. For negative helicity the derivative acts on $\lambda_2$, so only $x$ and $z$ have a pole. Applying the corresponding derivatives at leg~4 gives the remaining entries in Table~\ref{tab:residues}.

Since the subleading factors are independent of $\omega$, we normalize the photon spinors at the hard energy $E$ when computing residues. As the photon approaches leg~$2$, its spinors tend to those of leg~$2$ in this convention. The derivatives on $\mathcal M^{(0)}_y$ and $\mathcal M^{(0)}_w$ then give $[3q]/[32]\to1$ and $[1q]/[12]\to1$, respectively. Thus
\begin{equation}\label{eq:Sres_legY_W}
S^{(1)}_{+,y}\Big|_{\hat q\to\hat p_2} \;=\; S^{(1)}_{+,w}\Big|_{\hat q\to\hat p_2} \;=\; \frac{g\sqrt 2}{\langle q\,2\rangle}\,,
\end{equation}
independently of which neutral spinor contracts with the photon. For the opposite photon helicity the same calculation yields
\begin{equation}\label{eq:Sres_legXZ}
S^{(1)}_{-,x}\Big|_{\hat q\to\hat p_2} \;=\; \frac{g\sqrt 2}{[q\,2]}\,,\qquad
S^{(1)}_{-,z}\Big|_{\hat q\to\hat p_2} \;=\; \frac{g\sqrt 2}{[q\,2]}\,,
\end{equation}
as required by the relations of Eq.~\eqref{eq:helicity_flip}, which is the reason why the residues at leg~$2$ are equal in the pairs $(x,z)$ and $(y,w)$. The analogous leg-4 residues coincide for $(x,z)$ in $\lambda=+$ and for $(y,w)$ in $\lambda=-$.

Table~\ref{tab:residues} shows when the pole cancels in $S^{(1)}_{\lambda,\alpha}-S^{(1)}_{\lambda,\beta}$: at a given leg and photon helicity the two residues must agree.
\begin{table}[htbp]
\centering
\begin{tabular}{c|cc|cc}
& \multicolumn{2}{c|}{leg-2 cone} & \multicolumn{2}{c}{leg-4 cone} \\
$\alpha$ & $\lambda=+$ & $\lambda=-$ & $\lambda=+$ & $\lambda=-$ \\
\hline
$x$ & finite & $g\sqrt 2/[q\,2]$ & $g\sqrt 2/\langle q\,4\rangle$ & finite \\
$y$ & $g\sqrt 2/\langle q\,2\rangle$ & finite & finite & $g\sqrt 2/[q\,4]$ \\
$w$ & $g\sqrt 2/\langle q\,2\rangle$ & finite & finite & $g\sqrt 2/[q\,4]$ \\
$z$ & finite & $g\sqrt 2/[q\,2]$ & $g\sqrt 2/\langle q\,4\rangle$ & finite \\
\end{tabular}
\caption{Singular parts of $S^{(1)}_{\lambda,\alpha}$ for the two charged legs, from Eqs.~\eqref{eq:Sres_legY_W} and~\eqref{eq:Sres_legXZ} and their leg-$4$ counterparts. The residues coincide within each of the pairs $(x,z)$ and $(y,w)$.\label{tab:residues}}
\end{table}

\paragraph{Diagonal leading log.}
The two legs contribute equally to each diagonal logarithm, with opposite photon helicities. Combining Table~\ref{tab:residues} with the Feynman parametrization in App.~\ref{app:T_full} gives
\begin{equation}\label{eq:Daa_LL}
I^{11}_{\alpha\alpha} \;=\; \frac{g^2}{4\pi^2\,E^2}\,\ln\!\frac{\hat s_\Theta}{\delta} \;+\; I^{11,\mathrm{fin}}_{\alpha\alpha}(\Theta) \;+\; \mathcal O(\delta^2)\,,
\end{equation}
for every $\alpha\in\{x,y,w,z\}$. The residues in Eqs.~\eqref{eq:Sres_legY_W} and~\eqref{eq:Sres_legXZ} have equal magnitudes, so the logarithm has the same coefficient for every configuration and hard angle. Changing the logarithm's argument shifts this finite part, but leaves the sum used in the figures unchanged.
For geometric cones of half-opening $\delta$, the finite pieces are elementary. For configuration $w$ the squared soft factor reduces to
\begin{equation}\label{eq:w_subleading_norm}
\sum_\lambda|S^{(1)}_{\lambda,w}|^2
=\frac{g^2}{E^2}\left(\frac{1}{1-\cos\theta_2}+\frac{1}{1-\cos\theta_4}-1\right)\,.
\end{equation}
Using the single-cone integral
\begin{equation}\label{eq:single_cone_integral}
\int_{\theta_i>\delta}\frac{d\Omega_{\hat q}}{1-\cos\theta_i}
=2\pi\ln\frac{2}{1-\cos\delta}
\end{equation}
for each charged leg, we obtain
\begin{subequations}\label{eq:D_finite_cone}
\begin{align}
I^{11}_{ww}=I^{11}_{zz}
&=\frac{g^2}{4\pi^2E^2}\ln\frac{2}{\delta}-\frac{g^2}{8\pi^2E^2}
+\mathcal O(\delta^2),\label{eq:D_finite_cone_ww}\\
I^{11}_{xx}=I^{11}_{yy}
&=I^{11}_{ww}+\frac{g^2}{8\pi^2E^2}\tan^2\frac{\Theta}{2}
+\mathcal O(\delta^2),\label{eq:D_finite_cone_xx}\\
I^{11}_{xz}=I^{11}_{yw}&=I^{11}_{ww}+\mathcal O(\delta^2).
\label{eq:D_finite_cone_xz}
\end{align}
\end{subequations}
In the last equality the difference between the $xz$ overlap and the $ww$ norm integrates to zero around a charged-leg axis up to the area excised by the other cone. To obtain the $xx-ww$ difference, use the factors in App.~\ref{app:s0_cm}: for each photon helicity $|S^{(1)}_{\lambda,x}-S^{(1)}_{\lambda,z}|=g\tan(\Theta/2)/(\sqrt{2}E)$. Squaring and summing over helicities fixes the finite difference in the second line. We use these results at fixed wide angle, away from the endpoints where the small-cone expansion is not uniform.

\paragraph{Off-diagonal coefficients.}
An off-diagonal product has a logarithmic integral only if the two factors have a pole at the same leg for the same photon helicity. For $(x,z)$ and $(y,w)$ the residues match, so Eq.~\eqref{eq:D_finite_cone} gives the same logarithm as on the diagonal. For the other four pairs, only one factor is singular at a time. The product then grows at most as $1/\theta_i$, which is integrable.
Combining the diagonal terms in Eq.~\eqref{eq:Daa_LL} with these overlaps as in Eq.~\eqref{eq:chi_def} gives, at order $g^2$,
\begin{equation}\label{eq:D_combo_logs}
\frac{2d_{\alpha\beta}}{\Delta E^2}=
\begin{cases}
\text{finite as }\delta\to0 & (\alpha,\beta)\in\{(x,z),(y,w)\}\,,\\[3pt]
\dfrac{g^2}{2\pi^2 E^2}\,\ln\dfrac{\hat s_\Theta}{\delta}+\text{finite} & \text{other four pairs.}
\end{cases}
\end{equation}

\paragraph{Explicit closed form for $I^{11}_{xy}$.}
For $I^{11}_{xy}$ the azimuthal integral is nonzero only for $\theta+\Theta<\pi$. In that region the eikonal pole lies outside the unit circle in $\xi=e^{i\phi}$, so only the residue at the origin contributes. The result is
\begin{equation}\label{eq:DXY_phi_int}
\int_0^{2\pi}\!\!d\phi\;\sum_{\lambda=\pm}S^{(1)}_{\lambda,x}\,S^{(1)*}_{\lambda,y}
\;=\;
\frac{2\pi g^2}{E^2}\,\frac{\tan^2(\theta/2)}{\cos^4(\Theta/2)}\,,
\qquad \theta<\pi-\Theta\,,
\end{equation}
and vanishes for $\theta>\pi-\Theta$. The remaining $\theta$-integration is elementary:
\begin{equation}\label{eq:DXY_explicit}
I^{11}_{xy} \;=\; -\frac{g^2}{16\pi^2\,E^2}\,\frac{4\ln\sin(\Theta/2) + 1 + \cos\Theta}{\cos^4(\Theta/2)} \;+\;\mathcal O(\delta^2)\,.
\end{equation}
Removing the symmetric cones changes this finite off-diagonal result by $\mathcal O(\delta^2)$. For the diagonal entries the power corrections also start at $\delta^2$, but only after the collinear logarithm has been separated.
The same azimuthal integration gives the remaining finite off-diagonal coefficients, again up to corrections of order $\delta^2$: 
\begin{subequations}\label{eq:DXW_DWZ_explicit}
\begin{align}
I^{11}_{xw}=I^{11}_{yz}
&=-\frac{g^2}{16\pi^2\,E^2}\,
\frac{4\ln\sin(\Theta/2)+1+\cos\Theta}{\cos^2(\Theta/2)}\,,
\label{eq:DXW_DWZ_explicit_xw}\\
I^{11}_{wz}
&=-\frac{g^2}{16\pi^2\,E^2}\bigl(4\ln\sin(\Theta/2)+2\bigr)\,.
\label{eq:DXW_DWZ_explicit_wz}
\end{align}
\end{subequations}
For $0<\Theta<\pi$ the numerator $4\ln\sin(\Theta/2)+1+\cos\Theta$ is negative, so $I^{11}_{xy}$ and $I^{11}_{xw}=I^{11}_{yz}$ are positive. Relative to its value at $60^\circ$, $I^{11}_{xy}$ is about $32\%$ smaller at $90^\circ$ and $47\%$ smaller at $120^\circ$. By contrast, $I^{11}_{wz}$ changes from positive to negative near $75^\circ$. An overlap can have either sign, whereas the squared difference that determines the loss of coherence in Eq.~\eqref{eq:chi_def} is nonnegative.

\paragraph{Angular dependence of the coherence loss.}
To obtain the two phase-flip probabilities we subtract the off-diagonal overlaps in Eqs.~\eqref{eq:DXY_explicit} and~\eqref{eq:DXW_DWZ_explicit} from the diagonal coefficients in Eq.~\eqref{eq:D_finite_cone}. Using $1+\cos\Theta=2\hat c_\Theta^2$ and dropping terms of order $\delta^2$ gives
\begin{equation}\label{eq:sector_overlap_differences}
\begin{aligned}
\frac{4\pi^2 E^2}{g^2}(I^{11}_{ww}-I^{11}_{wz})
&=\ln\frac{2}{\delta}+\ln\hat s_\Theta\,,\\
\frac{4\pi^2 E^2}{g^2}(I^{11}_{xx}-I^{11}_{xy})
&=\ln\frac{2}{\delta}+\tan^2\frac{\Theta}{2}+\hat c_\Theta^{-4}\ln\hat s_\Theta\,.
\end{aligned}
\end{equation}
The first line equals $\pi^2 I^{00}/g^2$ by Eq.~\eqref{eq:T_main}. Subtracting it from the second isolates $F_{xy}$ in Eq.~\eqref{eq:Gamma3_explicit}. For $(w,z)$ the squared half-difference of the subleading factors in App.~\ref{app:s0_cm} obeys Eq.~\eqref{eq:k3_collinear} in every photon direction, so the proportionality to the full $I^{00}$ holds even before the small-cone expansion.

For the pairs spanning both sectors the same coefficients give the remaining cases of Eq.~\eqref{eq:d_explicit}. In particular, $I^{11}_{xz}=I^{11}_{ww}$ at this accuracy, so
\begin{equation}\label{eq:neutral_coherence_loss}
d_{xz}=\tfrac12(I^{11}_{xx}-I^{11}_{ww})\Delta E^2\,,
\end{equation}
and the two collinear logarithms cancel.
The equalities $d_{xw}=d_{yz}$ and $d_{xz}=d_{yw}$ follow from the reversal of all helicities, which exchanges $|x\rangle$ with $|y\rangle$ and $|w\rangle$ with $|z\rangle$.

\subsection[Angular integrals for massive fermions]{\texorpdfstring{Angular integrals for massive fermions}{Angular integrals for massive fermions}}
\label{app:massive_angular}

We evaluate the angular integral in Eq.~\eqref{eq:massive_entropy_projection} over the full solid angle using Eq.~\eqref{eq:massive_sub_fixed}.
In the square of $\mathcal M^{\rm sub}_\lambda$ each term carries two of the denominators $p_2\cdot\hat q$ and $p_4\cdot\hat q$ and a numerator that is bilinear in $\hat q$.
The three combinations of denominators correspond to the three cut diagrams of Fig.~\ref{fig:fdre3}: the photon is attached to the same charged leg on both sides of the cut in diagrams (a) and (b), and to different legs in diagram (c).
For diagram (c) a Feynman parameter $x$ combines the two denominators,
\begin{equation}\label{eq:massive_feynman_parameter}
{\frac{1}{(p_2\cdot\hat q)(p_4\cdot\hat q)}
=\int_0^1\frac{dx}{(k_x\cdot\hat q)^2},\qquad k_x=xp_2+(1-x)p_4.}
\end{equation}
The integration over the directions of the photon then reduces to the angular integrals
\begin{equation}\label{eq:massive_tensor}
\mathcal{I}_k^{\mu \nu} = \int \frac{d\Omega_{\hat q}}{4 \pi}  \frac{\hat q^\mu \hat q^\nu}{(k\cdot \hat q)^2},
\end{equation}
where $k$ is $p_2$ in diagram (a), $p_4$ in (b) and $k_x$ in (c). The superscripts of $\mathcal I_k^{\mu\nu}$ are Lorentz indices, whereas those of $I^{00}$ and $I^{11}_{\alpha\beta}$ label soft factors.
In a frame where $k=(E_k,0,0,|\vec{k}|)$ we find
\begin{subequations}\label{eq:i2mngen}
\begin{align}
\mathcal{I}_k^{00} &= \frac{1}{k^2}, \qquad \mathcal{I}_k^{03} = \frac{E_k}{|\vec{k}| k^2} - \frac{L_k}{2|\vec{k}|^2},
\qquad \mathcal{I}_k^{11} = \mathcal{I}_k^{22} = -\frac{1}{|\vec{k}|^2} + \frac{E_k L_k}{2|\vec{k}|^3},\label{eq:i2mngen_transverse}\\
\mathcal{I}_k^{33} &= \frac{E_k^2}{|\vec{k}|^2 k^2} + \frac{1}{|\vec{k}|^2} - \frac{E_k L_k}{|\vec{k}|^3},
\label{eq:i2mngen_longitudinal}
\end{align}
\end{subequations}
where $L_k \equiv \ln \frac{E_k + |\vec{k}|}{E_k - |\vec{k}|}$.
Choosing the $z$-axis along $\vec{k}$ simplifies the angular integration, but the direction of $\vec{k}$ differs among the three diagrams. We therefore rotate the components in Eq.~\eqref{eq:i2mngen} back to a common set of axes in the centre-of-mass frame, contract them with the Dirac structures of $\mathcal M^{\rm sub}_\lambda$, and sum the three contributions to obtain $\mathcal E_2$ in Eq.~\eqref{eq:massive_entropy_projection}.

\section{The soft expansion for the contact interaction}
\label{app:order_omega}

At tree level the soft theorem in Eq.~\eqref{eq:soft_theorem} holds for any hard process: it fixes the first two terms of the amplitude for the emission of a soft photon, of order $1/\omega$ and $\omega^0$, while the term of order $\omega$ depends on the hard process~\cite{Low:1958sn,Burnett:1967km}.
In this appendix we show that for the contact interaction of Eq.~\eqref{eq:VV_op}, with the recoil neglected, the term of order $\omega$ and all higher terms vanish, so that the amplitude in Eq.~\eqref{eq:M_radiative} is exact.
We first recall where the terms of the soft expansion come from for a general hard process, and then compute the two diagrams of the contact interaction.
We then discuss recoil and explain which results extend to other hard interactions.

\paragraph{General hard process.}
Consider the emission of the photon from an outgoing charged fermion of momentum $p$ and mass $m$, such as leg~$4$ in our process.
Up to the coupling and an overall phase the diagram is
\begin{equation}
\bar u(p)\,\slashed\varepsilon\,\frac{\slashed p+\slashed q+m}{(p+q)^2-m^2}\,T(p+q)\,,
\end{equation}
where $\bar u(p)\,\slashed\varepsilon$ is the emission vertex on the external line, the fraction is the propagator of the internal fermion, which carries the momentum $p+q$, and $T(p+q)$ is the rest of the amplitude, a spinor in the index of the internal fermion that depends on the momentum flowing into the hard vertex.
Without the photon the amplitude is $\bar u(p)\,T(p)$.
Since the photon and the fermion are on shell, $q^2=0$ and $p^2=m^2$, the denominator of the propagator is exactly $2p\cdot q$, which is of order $\omega$ and is the origin of the factor $1/\omega$.
Using the Dirac equation and the anticommutator of the gamma matrices, we obtain
\begin{equation}\label{eq:external_leg_numerator}
\bar u(p)\slashed\varepsilon(\slashed p+\slashed q+m)
=\bar u(p)(2\varepsilon\cdot p+\slashed\varepsilon\slashed q).
\end{equation}
The diagram is therefore
\begin{equation}\label{eq:emission_expanded}
\frac{\bar u(p)\,\bigl(2\varepsilon\cdot p+\slashed\varepsilon\slashed q\bigr)}{2p\cdot q}\,\Bigl[T(p)+q^\mu\,\frac{\partial T}{\partial p^\mu}+\frac12\,q^\mu q^\nu\,\frac{\partial^2T}{\partial p^\mu\,\partial p^\nu}+\dots\Bigr]\,.
\end{equation}
The factor in front of the bracket is exact, and the expansion in $\omega$ concerns only the dependence of $T$ on the momentum of the internal line.
At order $1/\omega$ only the term with $2\varepsilon\cdot p\,T(p)$ contributes, and it gives the contribution of the leg to $S^{(0)}\mathcal M_n$, with the leading soft factor of Eq.~\eqref{eq:S0_def}.
At order $\omega^0$ there are two terms.
For a transverse photon, $\slashed\varepsilon\slashed q=-2i\varepsilon_\mu q_\nu\Sigma^{\mu\nu}$. Thus the term with $\slashed\varepsilon\slashed q\,T(p)$ gives the spin contribution to Eq.~\eqref{eq:S1_def}, with the generator defined in Eq.~\eqref{eq:soft_generators}.
The term with the first derivatives of $T$ is not gauge invariant by itself.
Gauge invariance is restored by the emission of the photon from the internal lines and vertices of the hard process, which is regular as $\omega\to0$ and whose leading term is fixed by the Ward identity in terms of the same derivatives of $T$~\cite{Low:1958sn}. Together the external and internal emissions give the orbital part of $S^{(1)}$.

At order $\omega$ the expansion contains the second derivatives of $T$, the product of $\slashed\varepsilon\slashed q$ with the first derivatives, and the next term of the internal emission, which the Ward identity does not fix.
Together they make up the term of order $\omega$ in Eq.~\eqref{eq:soft_theorem}, which therefore depends on the hard process.
A further source is the recoil of the fermions: if their momenta are changed to conserve momentum in the presence of the photon, the amplitude without the photon is evaluated at shifted momenta, and its expansion around the tree-level momenta adds terms at every order in $\omega$.
For an incoming leg the photon momentum is subtracted, the denominator is $-2p\cdot q$, and the numerator gives $(2\varepsilon\cdot p-\slashed q\slashed\varepsilon)\,u(p)$, with the same conclusions.

\paragraph{Contact interaction.}
For the operator $\hat O_{VV}$ of Eq.~\eqref{eq:VV_op} the rest of the amplitude for the emission from leg~$4$ is $T=(C/\Lambda^2)\,\gamma^\mu u_2\,(\bar u_3\gamma_\mu u_1)$, whatever the momentum of the internal line, so that all the derivatives in Eq.~\eqref{eq:emission_expanded} vanish, and the same holds for the emission from leg~$2$.
The operator contains no derivatives, so that it does not couple to the photon, and the process has no internal charged line, so that there is no internal emission.
Neglecting recoil also leaves the external momenta and spinors at their tree-level values.
For a photon of helicity $\lambda$ and outgoing fermion configuration $\alpha$, the two diagrams give
\begin{equation}
\mathcal M_{\lambda,\alpha}=\frac{g\,C}{\Lambda^2}\,\bigl(j_2^\mu+j_4^\mu\bigr)\,(\bar u_3\gamma_\mu u_1)\,,
\end{equation}
with $\varepsilon=\varepsilon_\lambda$ in the emission currents
\begin{align}
j_4^\mu&=\bar u_4\,\slashed\varepsilon\,\frac{\slashed p_4+\slashed q+m_{\rm c}}{2p_4\cdot q}\,\gamma^\mu u_2=\frac{\varepsilon\cdot p_4}{p_4\cdot q}\,\bar u_4\gamma^\mu u_2+\frac{\bar u_4\,\slashed\varepsilon\slashed q\,\gamma^\mu u_2}{2p_4\cdot q}\,,\\[4pt]
j_2^\mu&=\bar u_4\gamma^\mu\,\frac{\slashed p_2-\slashed q+m_{\rm c}}{-2p_2\cdot q}\,\slashed\varepsilon\,u_2=-\frac{\varepsilon\cdot p_2}{p_2\cdot q}\,\bar u_4\gamma^\mu u_2+\frac{\bar u_4\gamma^\mu\,\slashed q\slashed\varepsilon\,u_2}{2p_2\cdot q}\,,
\end{align}
where for the incoming leg we used $(p_2-q)^2-m_{\rm c}^2=-2p_2\cdot q$ and the Dirac equation for $u_2$.
These current identities hold for massive and for massless fermions.

The first terms of the two currents are of order $1/\omega$ and add up to $S^{(0)}\mathcal M^{(0)}$, with $S^{(0)}$ of Eq.~\eqref{eq:S0_def} and the tree amplitude $\mathcal M^{(0)}$.
The second terms are independent of the photon energy and give the spin contribution at order $\omega^0$. With the external spinors held fixed, the orbital derivative of the stripped contact vertex vanishes.
There are no higher powers of $\omega$ at fixed hard momenta. For massless fermions the two spin insertions reproduce the operators in Eqs.~\eqref{eq:S1_plus} and~\eqref{eq:S1_minus}, establishing Eq.~\eqref{eq:M_radiative} exactly for this interaction. For massive fermions the same decomposition gives Eq.~\eqref{eq:a5fegs}.

The terms of order $1/\omega$ and those of order $\omega^0$ are separately gauge invariant. Under $\varepsilon\to\varepsilon+q$ the contributions of the two legs to $S^{(0)}$ change by $\pm g$ and cancel, because the charge that enters through leg~$2$ leaves through leg~$4$. The spin terms are unchanged because $\slashed q\slashed q=q^2=0$.
Gauge invariance therefore requires no additional internal-emission term.

The soft expansion at fixed hard momenta terminates at order $\omega^0$ because $\hat O_{VV}$ contains no derivatives and the photon coupling is minimal. The latter gives the charged fermion the Dirac magnetic moment.
Higher-dimensional operators with covariant derivatives, suppressed by additional powers of $1/\Lambda$, make $T$ depend on the momenta and couple the photon to the hard vertex. In general they generate a term of order $\omega$.
A magnetic moment different from the Dirac value, by contrast, changes the term of order $\omega^0$ itself~\cite{Low:1958sn}. Such a correction lies beyond the order considered here.

A term of order $\omega$ contributes to the density matrix at order $\Delta E^2$ only through its interference with $S^{(0)}\mathcal M^{(0)}$. Its products with the subleading soft factors and with itself are of higher order in $\Delta E$.
Since the leading soft factor is independent of helicity, this interference amounts to a coherent shift of the tree-level state. Each interference term contains the tree amplitude or its complex conjugate, so the projection in Eq.~\eqref{eq:purity_projection} removes its contribution to the loss of purity at order $\Delta E^2$.

\paragraph{Recoil of the fermions.}
The two current identities hold for any on-shell fermion momenta, since we used only the Dirac equation and the mass-shell conditions.
At the momenta of the $2\to3$ process, which conserve momentum together with the photon, the momenta and the spinors of the outgoing fermions differ from those of the $2\to2$ process by terms of order $\omega$.
In the product $S^{(0)}\mathcal M^{(0)}$, with $S^{(0)}$ of order $1/\omega$, these differences give terms of order $\omega^0$, the order of the spin part of $S^{(1)}$, and neglecting the recoil leaves them out.
The change of $S^{(0)}$ is proportional to the tree amplitude and does not reduce the purity, whereas the change of the spinors in general does.

The recoil contribution depends on which elastic configuration we assign to a radiative event. In our numerical comparison we boost to the rest frame of the outgoing pair without a rotation. We define the outgoing helicities there and measure the scattering angle relative to the beam axis of the original centre-of-mass frame, as in collider spin analyses~\cite{Bernreuther:2015yna,Afik:2020onf}.

For this prescription we find no change in the scaled entropy of Eq.~\eqref{eq:E2bar_def} in the massless calculation. At high energy the relative change for massive fermions is suppressed by two powers of mass over energy up to a logarithm. In our angular scan from $20^\circ$ to $160^\circ$ the largest relative changes were $0.02\%$, $1.4\%$ and $10\%$ at $m_{\rm c}/E_{\rm c}=0.01$, $0.1$ and $0.3$, respectively. Near threshold for equal masses the recoil and spin terms contribute at the same order.

If instead we fix the outgoing neutral direction and define both helicities in the centre-of-mass frame, the effect can be substantial even at high energy. For $|\Psi^+\rangle$ at $\Theta=\pi/2$ and $m_{\rm c}/E_{\rm c}=0.01$ we find a $20\%$ change.

\paragraph{Other hard interactions.}
The truncation of the soft expansion at fixed hard momenta also holds for other local four-fermion operators without derivatives and with minimal photon couplings. Changing the Dirac matrices in Eq.~\eqref{eq:VV_op} leaves $T$ independent of the momentum flowing into the vertex. For exchange of a particle in the $s$ or $t$ channel, however, that momentum can enter a propagator. Its expansion can then generate higher powers of $\omega$, and a charged exchanged particle can itself radiate.

To see why the loss of purity has no term linear in $\Delta E$ at NLO, consider a process with any number of charged external legs. We generalize Eq.~\eqref{eq:S0_def} by summing over these legs, weighting each term by the charge of the leg and reversing the sign for incoming legs~\cite{Weinberg:1965nx}. At fixed momenta and charges their sum still multiplies every tree helicity amplitude by the same factor.

For a pure tree state with a nonzero rate, the projector in Eq.~\eqref{eq:purity_projection} therefore removes the soft pole before we square the emission amplitude. Away from kinematic singularities and with the collinear regulator held fixed, the projected amplitude is finite as $\omega\to0$. With the photon phase space $\omega\,d\omega$, the first possible contribution to the loss of purity is then quadratic in $\Delta E$. Its coefficient depends on the hard amplitude, the charges and the measurement. It vanishes if the subleading amplitude is parallel to the tree state for every accepted photon.

An example is $e^-e^+\to\tau^-\tau^+$ through photon and $Z$ exchange, where all four external legs radiate. The revised analysis of Ref.~\cite{Chang:2026nzq} uses the same projection to show that the loss of spin purity has no term linear in $\Delta E$ even when the recoil of the fermions is included.

\section{Leading-soft real--virtual cancellation}
\label{app:rv_cancel}
Only the line $2\to4$ is charged, so the leading real and virtual corrections contain the same eikonal dipole, Eq.~\eqref{eq:S0_sq_dipole}. We show how their infrared poles cancel~\cite{Bloch:1937pw,Yennie:1961ad,Weinberg:1965nx}. In the real correction the $\LxL$ contribution is the first term of Eq.~\eqref{eq:Iab_expansion} multiplied by the tree-level spin density matrix:
\begin{equation}\label{eq:app_drhoR_lp}
(\rho_0)_{\alpha\beta} I^{00} L_{\rm IR}(\Delta E)
=(\rho_0)_{\alpha\beta}\sum_{\lambda}\int_{\omega<\Delta E}\!d\Phi_q\,\bigl|S^{(0)}_\lambda\bigr|^2 .
\end{equation}
With $q=\omega\hat q$, the squared leading soft factor scales as $\omega^{-2}$. The photon phase space in $d=4-2\epsilon$ dimensions is
\begin{equation}\label{eq:soft_phase_space}
d\Phi_q=\frac{\omega^{d-3}d\omega\,d\Omega_{\hat q}}{2(2\pi)^{d-1}}.
\end{equation}
The angular integral gives $I^{00}$, leaving the energy integral of Eq.~\eqref{eq:LIR_split},
\begin{equation}\label{eq:app_Iomega}
\begin{aligned}
L_{\rm IR}(\Delta E)&=\mu^{2\epsilon}\int_0^{\Delta E}\!
d\omega\,\omega^{-1-2\epsilon}
=-\frac{(\Delta E/\mu)^{-2\epsilon}}{2\epsilon}\\
&=-\frac{1}{2\epsilon}+\ln\frac{\Delta E}{\mu}+\mathcal O(\epsilon).
\end{aligned}
\end{equation}
The angular integral is positive and is evaluated in App.~\ref{app:T_full}. Thus
\begin{equation}\label{eq:app_drhoR_result}
I^{00}L_{\rm IR}(\Delta E)\,\rho_0=I^{00}\left(-\frac{1}{2\epsilon}+\ln\frac{\Delta E}{\mu}+\mathcal O(\epsilon)\right)\rho_0 .
\end{equation}

In the soft region the virtual photon couples to the same eikonal current. For momentum $k\to0$ the propagator and numerator next to an on-shell external leg $i$ reduce to
\begin{equation}\label{eq:app_eikonal_vertex}
\bar u(p_i)\,\slashed\varepsilon\,\frac{\slashed p_i+\slashed k+m}{(p_i+k)^2-m^2}\;\xrightarrow{\;k\to0\;}\;\frac{p_i\!\cdot\!\varepsilon}{p_i\!\cdot\!k}\,\bar u(p_i),
\end{equation}
the same factor $p_i^\mu/(p_i\cdot k)$ that builds the real soft operator
$S^{(0)}$ of Eq.~\eqref{eq:S0_def}, whether the photon is emitted or
exchanged.
The soft singularity of the loop arises from this $k\to0$ region, where
the vertex gives the eikonal term. Contributions outside the soft subtraction belong to the remainder
$\mathcal M^{(1),\rm rem}$ of Eq.~\eqref{eq:M_virtual_split}.
The real part of the leading-soft virtual correction is fixed by the cut eikonal diagrams, equivalently by probability conservation in the regulated leading-soft sector:
\begin{equation}\label{eq:app_virtual_factor}
2\,\mathrm{Re}\,\mathcal Z^{(1)}_{\rm IR}\big|_{\rm soft}
+\mathcal P_R(Q)=0,
\end{equation}
where $\mathcal P_R(Q)$ is the leading real-emission weight up to the matching scale $Q$. Cutting the photon line puts it on shell. With the same angular restriction $\Omega_{\rm reg}$ as in Eq.~\eqref{eq:app_drhoR_lp}, the cut gives
\begin{equation}\label{eq:app_residue}
2\,\mathrm{Re}\,\mathcal Z^{(1)}_{\rm IR}
\big|_{\rm soft}=-\mu^{2\epsilon}\sum_{\lambda}
\int_{\substack{|\vec k|<Q\\\hat n\in\Omega_{\rm reg}}}
\frac{d^{d-1}\vec k}{(2\pi)^{d-1}\,2|\vec k|}\,\bigl|S^{(0)}_\lambda(k)\bigr|^2 .
\end{equation}
Here $\hat n$ denotes the photon direction. Taking the real part removes the Coulomb phase, and the cut in Eq.~\eqref{eq:app_residue} gives the same angular integral as real emission, hence $I_V=I^{00}$. Using $Q$ in place of $\Delta E$ in Eq.~\eqref{eq:app_Iomega} gives
\begin{equation}\label{eq:app_Z_relation}
2\,\mathrm{Re}\,\mathcal Z^{(1)}_{\rm IR}=I^{00}\left(\frac{1}{2\epsilon}-\ln\frac{Q}{\mu}+\mathcal O(\epsilon)\right),
\end{equation}
as in Eq.~\eqref{eq:main_Z_relation}. Its pole has the opposite sign to the real pole in Eq.~\eqref{eq:app_drhoR_result}. Adding only these eikonal contributions to the density matrix gives
\begin{equation}\label{eq:app_lp_sum}
\begin{aligned}
I^{00}L_{\rm IR}(\Delta E)\,\rho_0+2\,\mathrm{Re}\,\mathcal Z^{(1)}_{\rm IR}\,\rho_0
&=I^{00}\left(\ln\frac{\Delta E}{\mu}-\ln\frac{Q}{\mu}\right)\rho_0\\
&=-I^{00}\ln\frac{Q}{\Delta E}\,\rho_0=-R\rho_0 ,
\end{aligned}
\end{equation}
The poles cancel, leaving the Sudakov logarithm that suppresses the rate for events with no resolved photon. Since this term multiplies $\rho_0$, it cancels in the normalized state. The soft calculation does not determine the virtual remainder in Eq.~\eqref{eq:drhoV_fin}. For massless fermions that remainder also cancels on normalization because the form factor is common to all helicities.

\paragraph{Massive check.}
For two massive charged legs the same bookkeeping holds with the fermion mass as the collinear regulator. The angular integral of the squared eikonal current splits into the cross term and the two self terms,
\begin{equation}\label{eq:app_massive_eikonal}
\int\!\frac{d\Omega_{\hat q}}{4\pi}\,\frac{2\,p_2\!\cdot\!p_4}{(p_2\!\cdot\!\hat q)(p_4\!\cdot\!\hat q)}
=2\gamma\coth\gamma\,,
\qquad
\int\!\frac{d\Omega_{\hat q}}{4\pi}\,\frac{m_{\rm c}^2}{(p_i\!\cdot\!\hat q)^2}=1
\quad(i=2,4)\,,
\end{equation}
with $\hat q$ normalized to unit energy and $\cosh\gamma=p_2\!\cdot\!p_4/m_{\rm c}^2$. Including the coupling and the phase-space factor, we find
\begin{equation}\label{eq:app_massive_soft_coefficient}
I^{00}_{m}=\frac{4\pi g^2}{2(2\pi)^3}\,
2(\gamma\coth\gamma-1)
=-\frac{g^2}{4\pi^2}f(t).
\end{equation}
The on-shell virtual pole can also be checked directly from the one-loop vertex and external-leg terms:
\begin{equation}\label{eq:app_massive_virtual_pole}
\left.\mathcal Z^{(1)}_{\rm IR}\right|_{1/\epsilon}
=\frac{g^2}{8\pi^2\epsilon}
\left[\left(1-\frac{t}{2m_{\rm c}^2}\right)
\int_0^1\!dx\,\frac{m_{\rm c}^2}{m_{\rm c}^2-tx(1-x)}-1\right]
=-\frac{g^2f(t)}{16\pi^2\epsilon}.
\end{equation}
The integral gives $\gamma/\sinh\gamma$. Subtracting unity accounts for the on-shell single-leg terms and makes the result vanish at zero recoil. The virtual pole $I^{00}_m/(2\epsilon)$ in $2\,\mathrm{Re}\,\mathcal Z^{(1)}_{\rm IR}$ therefore cancels the real pole with the same normalization. The finite energy logarithms give $-I^{00}_m\ln(Q/\Delta E)\rho_0$, the massive counterpart of Eq.~\eqref{eq:app_lp_sum}.


\begin{thebibliography}{10}

\bibitem{Afik:2025ejh}
Y.~Afik et~al., \emph{{Quantum information meets high-energy physics: input to
  the update of the European strategy for particle physics}},
  \href{https://doi.org/10.1140/epjp/s13360-025-06752-9}{\emph{Eur. Phys. J.
  Plus} {\bfseries 140} (2025) 855},
  [\href{https://arxiv.org/abs/2504.00086}{{\ttfamily 2504.00086}}].

\bibitem{Afik:2020onf}
Y.~Afik and J.~R.~M. de~Nova, \emph{{Entanglement and quantum tomography with
  top quarks at the LHC}},
  \href{https://doi.org/10.1140/epjp/s13360-021-01902-1}{\emph{Eur. Phys. J.
  Plus} {\bfseries 136} (2021) 907},
  [\href{https://arxiv.org/abs/2003.02280}{{\ttfamily 2003.02280}}].

\bibitem{Guo:2026yhz}
Y.-C. Guo, T.~Han, M.~Low and Y.~Su, \emph{{Quantum tomography of fermion pairs
  in e+e- collisions: Longitudinal beam polarization effects}},
  \href{https://doi.org/10.1103/l5x9-z6zh}{\emph{Phys. Rev. D} {\bfseries 114}
  (2026) 113001}, [\href{https://arxiv.org/abs/2602.02719}{{\ttfamily
  2602.02719}}].

\bibitem{Bernreuther:2001rq}
W.~Bernreuther, A.~Brandenburg, Z.~G. Si and P.~Uwer, \emph{{Top quark spin
  correlations at hadron colliders: Predictions at next-to-leading order QCD}},
  \href{https://doi.org/10.1103/PhysRevLett.87.242002}{\emph{Phys. Rev. Lett.}
  {\bfseries 87} (2001) 242002},
  [\href{https://arxiv.org/abs/hep-ph/0107086}{{\ttfamily hep-ph/0107086}}].

\bibitem{ATLAS:2023fsd}
{\scshape ATLAS} collaboration, G.~Aad et~al., \emph{{Observation of quantum
  entanglement with top quarks at the ATLAS detector}},
  \href{https://doi.org/10.1038/s41586-024-07824-z}{\emph{Nature} {\bfseries
  633} (2024) 542--547}, [\href{https://arxiv.org/abs/2311.07288}{{\ttfamily
  2311.07288}}].

\bibitem{CMS:2024pts}
{\scshape CMS} collaboration, A.~Hayrapetyan et~al., \emph{{Observation of
  quantum entanglement in top quark pair production in
  proton{\textendash}proton collisions at $\sqrt{s} = 13$ TeV}},
  \href{https://doi.org/10.1088/1361-6633/ad7e4d}{\emph{Rept. Prog. Phys.}
  {\bfseries 87} (2024) 117801},
  [\href{https://arxiv.org/abs/2406.03976}{{\ttfamily 2406.03976}}].

\bibitem{Barr:2024djo}
A.~J. Barr, M.~Fabbrichesi, R.~Floreanini, E.~Gabrielli and L.~Marzola,
  \emph{{Quantum entanglement and Bell inequality violation at colliders}},
  \href{https://doi.org/10.1016/j.ppnp.2024.104134}{\emph{Prog. Part. Nucl.
  Phys.} {\bfseries 139} (2024) 104134},
  [\href{https://arxiv.org/abs/2402.07972}{{\ttfamily 2402.07972}}].

\bibitem{Cheng:2025zaw}
K.~Cheng, T.~Han and S.~Trifinopoulos, \emph{{Quantum information at the
  electron-ion collider}}, \href{https://doi.org/10.1103/xytf-nhkh}{\emph{Phys.
  Rev. D} {\bfseries 114} (2026) L051301},
  [\href{https://arxiv.org/abs/2510.23773}{{\ttfamily 2510.23773}}].

\bibitem{Fucilla:2026zhy}
M.~Fucilla, Y.~Guo and Y.~Hatta, \emph{{Quantum tomography at the Electron-Ion
  Collider}},  \href{https://arxiv.org/abs/2609.32800}{{\ttfamily 2609.32800}}.

\bibitem{Agrawal:2026uej}
S.~Agrawal and R.~Abir, \emph{{Bell-State Exchange in Quark-Pair Production at
  the Electron-Ion Collider}},
  \href{https://arxiv.org/abs/2612.20179}{{\ttfamily 2612.20179}}.

\bibitem{Fabbrichesi:2024wcd}
M.~Fabbrichesi and L.~Marzola, \emph{{Quantum tomography with
  {\ensuremath{\tau}} leptons at the FCC-ee: Entanglement, Bell inequality
  violation, sin{\ensuremath{\theta}}W, and anomalous couplings}},
  \href{https://doi.org/10.1103/PhysRevD.110.076004}{\emph{Phys. Rev. D}
  {\bfseries 110} (2024) 076004},
  [\href{https://arxiv.org/abs/2405.09201}{{\ttfamily 2405.09201}}].

\bibitem{Severi:2022qjy}
C.~Severi and E.~Vryonidou, \emph{{Quantum entanglement and top spin
  correlations in SMEFT at higher orders}},
  \href{https://doi.org/10.1007/JHEP01(2023)148}{\emph{JHEP} {\bfseries 01}
  (2023) 148}, [\href{https://arxiv.org/abs/2210.09330}{{\ttfamily
  2210.09330}}].

\bibitem{DelGratta:2025qyp}
M.~Del~Gratta, F.~Fabbri, P.~Lamba, F.~Maltoni and D.~Pagani, \emph{{Quantum
  properties of H {\textrightarrow} VV$^{*}$: precise predictions in the SM and
  sensitivity to new physics}},
  \href{https://doi.org/10.1007/JHEP09(2025)013}{\emph{JHEP} {\bfseries 09}
  (2025) 013}, [\href{https://arxiv.org/abs/2504.03841}{{\ttfamily
  2504.03841}}].

\bibitem{Goncalves:2025xer}
D.~Gon{\c{c}}alves, A.~Kaladharan and A.~Navarro, \emph{{Higher-order
  corrections to quantum observables in h {\textrightarrow} WW$^{*}$}},
  \href{https://doi.org/10.1007/JHEP11(2025)158}{\emph{JHEP} {\bfseries 11}
  (2025) 158}, [\href{https://arxiv.org/abs/2506.19951}{{\ttfamily
  2506.19951}}].

\bibitem{DelGratta:2025xjp}
M.~Del~Gratta, F.~Fabbri, M.~Grossi, F.~Maltoni, D.~Pagani, G.~Pelliccioli
  et~al., \emph{{Z-boson quantum tomography at next-to-leading order}},
  \href{https://doi.org/10.1007/JHEP02(2026)056}{\emph{JHEP} {\bfseries 02}
  (2026) 056}, [\href{https://arxiv.org/abs/2509.20456}{{\ttfamily
  2509.20456}}].

\bibitem{Chang:2026nzq}
S.~Chang, T.~Driscoll and S.~Trifinopoulos, \emph{{Next-to-Leading-Order
  Electroweak Corrections to Quantum Observables in Lepton-Lepton Collisions}},
   \href{https://arxiv.org/abs/2608.27559}{{\ttfamily 2608.27559}}.

\bibitem{Grossi:2024jae}
M.~Grossi, G.~Pelliccioli and A.~Vicini, \emph{{From angular coefficients to
  quantum observables: a phenomenological appraisal in di-boson systems}},
  \href{https://doi.org/10.1007/JHEP12(2024)120}{\emph{JHEP} {\bfseries 12}
  (2024) 120}, [\href{https://arxiv.org/abs/2409.16731}{{\ttfamily
  2409.16731}}].

\bibitem{Aguilar-Saavedra:2025byk}
J.~A. Aguilar-Saavedra, \emph{{Quantum tomography beyond the leading order}},
  \href{https://doi.org/10.1140/epjc/s10052-025-14710-z}{\emph{Eur. Phys. J. C}
  {\bfseries 85} (2025) 969},
  [\href{https://arxiv.org/abs/2505.11870}{{\ttfamily 2505.11870}}].

\bibitem{Bloch:1937pw}
F.~Bloch and A.~Nordsieck, \emph{{Note on the Radiation Field of the
  electron}}, \href{https://doi.org/10.1103/PhysRev.52.54}{\emph{Phys. Rev.}
  {\bfseries 52} (1937) 54--59}.

\bibitem{Yennie:1961ad}
D.~R. Yennie, S.~C. Frautschi and H.~Suura, \emph{{The infrared divergence
  phenomena and high-energy processes}},
  \href{https://doi.org/10.1016/0003-4916(61)90151-8}{\emph{Annals Phys.}
  {\bfseries 13} (1961) 379--452}.

\bibitem{Weinberg:1965nx}
S.~Weinberg, \emph{{Infrared photons and gravitons}},
  \href{https://doi.org/10.1103/PhysRev.140.B516}{\emph{Phys. Rev.} {\bfseries
  140} (1965) B516--B524}.

\bibitem{Low:1958sn}
F.~E. Low, \emph{{Bremsstrahlung of very low-energy quanta in elementary
  particle collisions}},
  \href{https://doi.org/10.1103/PhysRev.110.974}{\emph{Phys. Rev.} {\bfseries
  110} (1958) 974--977}.

\bibitem{Burnett:1967km}
T.~H. Burnett and N.~M. Kroll, \emph{{Extension of the low soft photon
  theorem}}, \href{https://doi.org/10.1103/PhysRevLett.20.86}{\emph{Phys. Rev.
  Lett.} {\bfseries 20} (1968) 86}.

\bibitem{Casali:2014xpa}
E.~Casali, \emph{{Soft sub-leading divergences in Yang-Mills amplitudes}},
  \href{https://doi.org/10.1007/JHEP08(2014)077}{\emph{JHEP} {\bfseries 08}
  (2014) 077}, [\href{https://arxiv.org/abs/1404.5551}{{\ttfamily 1404.5551}}].

\bibitem{Luo:2014wea}
H.~Luo, P.~Mastrolia and W.~J. Torres~Bobadilla, \emph{{Subleading soft
  behavior of QCD amplitudes}},
  \href{https://doi.org/10.1103/PhysRevD.91.065018}{\emph{Phys. Rev. D}
  {\bfseries 91} (2015) 065018},
  [\href{https://arxiv.org/abs/1411.1669}{{\ttfamily 1411.1669}}].

\bibitem{Strominger:2017zoo}
A.~Strominger, \emph{{Lectures on the Infrared Structure of Gravity and Gauge
  Theory}}.
\newblock Princeton University Press, 2018,
  [\href{https://arxiv.org/abs/1703.05448}{{\ttfamily 1703.05448}}].

\bibitem{Kinoshita:1962ur}
T.~Kinoshita, \emph{{Mass singularities of Feynman amplitudes}},
  \href{https://doi.org/10.1063/1.1724268}{\emph{J. Math. Phys.} {\bfseries 3}
  (1962) 650--677}.

\bibitem{Lee:1964is}
T.~D. Lee and M.~Nauenberg, \emph{{Degenerate Systems and Mass Singularities}},
  \href{https://doi.org/10.1103/PhysRev.133.B1549}{\emph{Phys. Rev.} {\bfseries
  133} (1964) B1549--B1562}.

\bibitem{Kulish:1970ut}
P.~P. Kulish and L.~D. Faddeev, \emph{{Asymptotic conditions and infrared
  divergences in quantum electrodynamics}},
  \href{https://doi.org/10.1007/BF01066485}{\emph{Theor. Math. Phys.}
  {\bfseries 4} (1970) 745}.

\bibitem{Carney:2017jut}
D.~Carney, L.~Chaurette, D.~Neuenfeld and G.~W. Semenoff, \emph{{Infrared
  quantum information}},
  \href{https://doi.org/10.1103/PhysRevLett.119.180502}{\emph{Phys. Rev. Lett.}
  {\bfseries 119} (2017) 180502},
  [\href{https://arxiv.org/abs/1706.03782}{{\ttfamily 1706.03782}}].

\bibitem{Gu:2025ijz}
J.~Gu, S.-J. Lin, D.~Y. Shao, L.-T. Wang and S.-X. Yang, \emph{{Decoherence in
  high energy collisions as renormalization group flow}},
  \href{https://arxiv.org/abs/2510.13951}{{\ttfamily 2510.13951}}.

\bibitem{Rey:2026yaa}
S.-J. Rey, \emph{{Soft QED as Open Quantum System: Infrared Cancellation and
  Soft-Shell Coarse Graining}},
  \href{https://arxiv.org/abs/2606.27498}{{\ttfamily 2606.27498}}.

\bibitem{Fukuyama:2026gqo}
T.~Fukuyama, \emph{{Detector Resolution and Observable Infrared Memory in
  QED}},  \href{https://arxiv.org/abs/2606.08879}{{\ttfamily 2606.08879}}.

\bibitem{Aoude:2025ovu}
R.~Aoude, A.~J. Barr, F.~Maltoni and L.~Satrioni, \emph{{Decoherence effects in
  entangled fermion pairs at colliders}},
  \href{https://doi.org/10.1103/yjgh-f2gw}{\emph{Phys. Rev. D} {\bfseries 113}
  (2026) 076007}, [\href{https://arxiv.org/abs/2504.07030}{{\ttfamily
  2504.07030}}].

\bibitem{Bauer:2000ew}
C.~W. Bauer, S.~Fleming and M.~E. Luke, \emph{{Summing Sudakov logarithms in $B
  \to X_s \gamma$ in effective field theory.}},
  \href{https://doi.org/10.1103/PhysRevD.63.014006}{\emph{Phys. Rev. D}
  {\bfseries 63} (2000) 014006},
  [\href{https://arxiv.org/abs/hep-ph/0005275}{{\ttfamily hep-ph/0005275}}].

\bibitem{Bauer:2000yr}
C.~W. Bauer, S.~Fleming, D.~Pirjol and I.~W. Stewart, \emph{{An Effective field
  theory for collinear and soft gluons: Heavy to light decays}},
  \href{https://doi.org/10.1103/PhysRevD.63.114020}{\emph{Phys. Rev. D}
  {\bfseries 63} (2001) 114020},
  [\href{https://arxiv.org/abs/hep-ph/0011336}{{\ttfamily hep-ph/0011336}}].

\bibitem{Bauer:2001yt}
C.~W. Bauer, D.~Pirjol and I.~W. Stewart, \emph{{Soft collinear factorization
  in effective field theory}},
  \href{https://doi.org/10.1103/PhysRevD.65.054022}{\emph{Phys. Rev. D}
  {\bfseries 65} (2002) 054022},
  [\href{https://arxiv.org/abs/hep-ph/0109045}{{\ttfamily hep-ph/0109045}}].

\bibitem{Beneke:2002ph}
M.~Beneke, A.~P. Chapovsky, M.~Diehl and T.~Feldmann, \emph{{Soft collinear
  effective theory and heavy to light currents beyond leading power}},
  \href{https://doi.org/10.1016/S0550-3213(02)00687-9}{\emph{Nucl. Phys. B}
  {\bfseries 643} (2002) 431--476},
  [\href{https://arxiv.org/abs/hep-ph/0206152}{{\ttfamily hep-ph/0206152}}].

\bibitem{Becher:2014oda}
T.~Becher, A.~Broggio and A.~Ferroglia, \emph{{Introduction to Soft-Collinear
  Effective Theory}}, vol.~896.
\newblock Springer, 2015,
  \href{https://doi.org/10.1007/978-3-319-14848-9}{10.1007/978-3-319-14848-9},
  [\href{https://arxiv.org/abs/1410.1892}{{\ttfamily 1410.1892}}].

\bibitem{Aoude:2026eeg}
R.~Aoude, J.~M. Camacho, V.~Durupt, G.~Garc{\'\i}a-Mir, F.~Maltoni,
  M.~Moreno~Ll{\'a}cer et~al., \emph{{Experimental prospects for quantum
  decoherence measurements at colliders}},
  \href{https://arxiv.org/abs/2604.16268}{{\ttfamily 2604.16268}}.

\bibitem{Cheng:2026zfb}
K.~Cheng, T.~Han, H.~Singh and Y.~Su, \emph{{Decoherence and More Coherence in
  the Radiative Decay of the $Z$ Boson}},
  \href{https://arxiv.org/abs/2607.12015}{{\ttfamily 2607.12015}}.

\bibitem{Agrawal:2026zwa}
S.~Agrawal, M.~Zahoor and R.~Abir, \emph{{Soft-Radiation-Induced Decoherence of
  Heavy-Quark Spin Entanglement at the Electron-Ion Collider}},
  \href{https://arxiv.org/abs/2606.29944}{{\ttfamily 2606.29944}}.

\bibitem{Dokshitzer:1991fd}
Y.~L. Dokshitzer, V.~A. Khoze and S.~I. Troian, \emph{{On specific QCD
  properties of heavy quark fragmentation ('dead cone')}},
  \href{https://doi.org/10.1088/0954-3899/17/10/023}{\emph{J. Phys. G}
  {\bfseries 17} (1991) 1602--1604}.

\bibitem{Falk:1993tf}
B.~Falk and L.~M. Sehgal, \emph{{Helicity flip bremsstrahlung: An Equivalent
  particle description with applications}},
  \href{https://doi.org/10.1016/0370-2693(94)90048-5}{\emph{Phys. Lett. B}
  {\bfseries 325} (1994) 509--516}.

\bibitem{Korner:1993dy}
J.~G. Korner, A.~Pilaftsis and M.~M. Tung, \emph{{One Loop QCD Mass effects in
  the production of polarized bottom and top quarks}},
  \href{https://doi.org/10.1007/BF01557623}{\emph{Z. Phys. C} {\bfseries 63}
  (1994) 575--579}, [\href{https://arxiv.org/abs/hep-ph/9311332}{{\ttfamily
  hep-ph/9311332}}].

\bibitem{Sterman:1977wj}
G.~F. Sterman and S.~Weinberg, \emph{{Jets from Quantum Chromodynamics}},
  \href{https://doi.org/10.1103/PhysRevLett.39.1436}{\emph{Phys. Rev. Lett.}
  {\bfseries 39} (1977) 1436}.

\bibitem{DelDuca:1990gz}
V.~Del~Duca, \emph{{High-energy Bremsstrahlung Theorems for Soft Photons}},
  \href{https://doi.org/10.1016/0550-3213(90)90392-Q}{\emph{Nucl. Phys. B}
  {\bfseries 345} (1990) 369--388}.

\bibitem{Sudakov:1954sw}
V.~V. Sudakov, \emph{{Vertex Parts at Very High Energies in Quantum
  Electrodynamics}},
  \href{https://www.jetp.ras.ru/cgi-bin/e/index/e/3/1/p65?a=list}{\emph{Sov.
  Phys. JETP} {\bfseries 3} (1956) 65--71}.

\bibitem{Zernike:1938}
F.~Zernike, \emph{{The concept of degree of coherence and its application to
  optical problems}},
  \href{https://doi.org/10.1016/S0031-8914(38)80203-2}{\emph{Physica}
  {\bfseries 5} (1938) 785--795}.

\bibitem{Stern:1990zz}
A.~Stern, Y.~Aharonov and Y.~Imry, \emph{{Phase uncertainty and loss of
  interference: A general picture}},
  \href{https://doi.org/10.1103/PhysRevA.41.3436}{\emph{Phys. Rev. A}
  {\bfseries 41} (1990) 3436--3448}.

\bibitem{Tomaras:2019sjq}
T.~N. Tomaras and N.~Toumbas, \emph{{IR dynamics and entanglement entropy}},
  \href{https://doi.org/10.1103/PhysRevD.101.065006}{\emph{Phys. Rev. D}
  {\bfseries 101} (2020) 065006},
  [\href{https://arxiv.org/abs/1910.07847}{{\ttfamily 1910.07847}}].

\bibitem{Irakleous:2021ggq}
A.~Irakleous, T.~N. Tomaras and N.~Toumbas, \emph{{Soft photon radiation and
  entanglement}},
  \href{https://doi.org/10.1140/epjc/s10052-021-09539-1}{\emph{Eur. Phys. J. C}
  {\bfseries 81} (2021) 745},
  [\href{https://arxiv.org/abs/2105.11858}{{\ttfamily 2105.11858}}].

\bibitem{Carney:2017oxp}
D.~Carney, L.~Chaurette, D.~Neuenfeld and G.~W. Semenoff, \emph{{Dressed
  infrared quantum information}},
  \href{https://doi.org/10.1103/PhysRevD.97.025007}{\emph{Phys. Rev. D}
  {\bfseries 97} (2018) 025007},
  [\href{https://arxiv.org/abs/1710.02531}{{\ttfamily 1710.02531}}].

\bibitem{Carney:2018ygh}
D.~Carney, L.~Chaurette, D.~Neuenfeld and G.~Semenoff, \emph{{On the need for
  soft dressing}}, \href{https://doi.org/10.1007/JHEP09(2018)121}{\emph{JHEP}
  {\bfseries 09} (2018) 121},
  [\href{https://arxiv.org/abs/1803.02370}{{\ttfamily 1803.02370}}].

\bibitem{Altarelli:1977zs}
G.~Altarelli and G.~Parisi, \emph{{Asymptotic Freedom in Parton Language}},
  \href{https://doi.org/10.1016/0550-3213(77)90384-4}{\emph{Nucl. Phys. B}
  {\bfseries 126} (1977) 298--318}.

\bibitem{Dixon:2004qg}
L.~J. Dixon and M.~Schreiber, \emph{{Radiative corrections to the azimuthal
  asymmetry in transversely polarized Moller scattering}},
  \href{https://doi.org/10.1103/PhysRevD.69.113001}{\emph{Phys. Rev. D}
  {\bfseries 69} (2004) 113001},
  [\href{https://arxiv.org/abs/hep-ph/0402221}{{\ttfamily hep-ph/0402221}}].
  [Erratum: Phys.Rev.D 71, 059903 (2005)].

\bibitem{Nielsen:2012yss}
M.~A. Nielsen and I.~L. Chuang, \emph{{Quantum Computation and Quantum
  Information}}.
\newblock Cambridge University Press, 6, 2012,
  \href{https://doi.org/10.1017/cbo9780511976667}{10.1017/cbo9780511976667}.

\bibitem{Kraus:1971nt}
K.~Kraus, \emph{{General state changes in quantum theory}},
  \href{https://doi.org/10.1016/0003-4916(71)90108-4}{\emph{Annals Phys.}
  {\bfseries 64} (1971) 311--335}.

\bibitem{Wootters:1997id}
W.~K. Wootters, \emph{{Entanglement of formation of an arbitrary state of two
  qubits}}, \href{https://doi.org/10.1103/PhysRevLett.80.2245}{\emph{Phys. Rev.
  Lett.} {\bfseries 80} (1998) 2245--2248},
  [\href{https://arxiv.org/abs/quant-ph/9709029}{{\ttfamily
  quant-ph/9709029}}].

\bibitem{Konrad:2007scd}
T.~Konrad, F.~de~Melo, M.~Tiersch, C.~Kasztelan, A.~Aragao and A.~Buchleitner,
  \emph{{A Factorization Law for Entanglement Decay}},
  \href{https://doi.org/10.1038/nphys885}{\emph{Nature Phys.} {\bfseries 4}
  (2008) 99--102}, [\href{https://arxiv.org/abs/0708.0180}{{\ttfamily
  0708.0180}}].

\bibitem{Becher:2009kw}
T.~Becher and M.~Neubert, \emph{{Infrared singularities of QCD amplitudes with
  massive partons}},
  \href{https://doi.org/10.1103/PhysRevD.79.125004}{\emph{Phys. Rev. D}
  {\bfseries 79} (2009) 125004},
  [\href{https://arxiv.org/abs/0904.1021}{{\ttfamily 0904.1021}}]. [Erratum:
  Phys.Rev.D 80, 109901 (2009)].

\bibitem{Guzman:2023hzq}
V.~M.~B. Guzm{\'a}n and A.~Bashir, \emph{{One-loop fermion-photon vertex in
  arbitrary gauge and dimensions: A novel approach}},
  \href{https://doi.org/10.1103/PhysRevD.107.073008}{\emph{Phys. Rev. D}
  {\bfseries 107} (2023) 073008},
  [\href{https://arxiv.org/abs/2304.03719}{{\ttfamily 2304.03719}}].

\bibitem{Dolgov:1971ri}
A.~D. Dolgov and V.~I. Zakharov, \emph{{On Conservation of the axial current in
  massless electrodynamics}},
  \href{https://doi.org/10.1016/0550-3213(71)90264-1}{\emph{Nucl. Phys. B}
  {\bfseries 27} (1971) 525--540}.

\bibitem{Contopanagos:1989ga}
H.~F. Contopanagos and M.~B. Einhorn, \emph{{Is There a Radiative Background to
  the Search for Right-handed Charged Currents?}},
  \href{https://doi.org/10.1016/0550-3213(92)90016-5}{\emph{Nucl. Phys. B}
  {\bfseries 377} (1992) 20--30}.

\bibitem{Groote:1995yc}
S.~Groote, J.~G. Korner and M.~M. Tung, \emph{{Longitudinal contribution to the
  alignment polarization of quarks produced in e+ e- annihilation: An
  O(alpha-s) effect}}, \href{https://doi.org/10.1007/s002880050105}{\emph{Z.
  Phys. C} {\bfseries 70} (1996) 281--290},
  [\href{https://arxiv.org/abs/hep-ph/9507222}{{\ttfamily hep-ph/9507222}}].

\bibitem{Groote:1996nc}
S.~Groote, J.~G. Korner and M.~M. Tung, \emph{{Polar angle dependence of the
  alignment polarization of quarks produced in $e^{+} e^{-}$ annihilation}},
  \href{https://doi.org/10.1007/s002880050427}{\emph{Z. Phys. C} {\bfseries 74}
  (1997) 615--629}, [\href{https://arxiv.org/abs/hep-ph/9601313}{{\ttfamily
  hep-ph/9601313}}].

\bibitem{Tung:1997ur}
M.~M. Tung, J.~Bernabeu and J.~Penarrocha, \emph{{O (alpha-s) spin spin
  correlations for top and bottom quark production in e+ e- annihilation}},
  \href{https://doi.org/10.1016/S0370-2693(97)01438-X}{\emph{Phys. Lett. B}
  {\bfseries 418} (1998) 181--191},
  [\href{https://arxiv.org/abs/hep-ph/9706444}{{\ttfamily hep-ph/9706444}}].

\bibitem{Sehgal:2003mu}
L.~M. Sehgal, \emph{{Right-handed electrons in radiative muon decay}},
  \href{https://doi.org/10.1016/j.physletb.2003.07.016}{\emph{Phys. Lett. B}
  {\bfseries 569} (2003) 25--29},
  [\href{https://arxiv.org/abs/hep-ph/0306166}{{\ttfamily hep-ph/0306166}}].

\bibitem{Schulz:2004xd}
V.~S. Schulz and L.~M. Sehgal, \emph{{Wrong helicity electrons in radiative
  muon decay}},
  \href{https://doi.org/10.1016/j.physletb.2004.05.015}{\emph{Phys. Lett. B}
  {\bfseries 594} (2004) 153--163},
  [\href{https://arxiv.org/abs/hep-ph/0404023}{{\ttfamily hep-ph/0404023}}].

\bibitem{Engel:2023rxp}
T.~Engel, \emph{{Multiple soft-photon emission at next-to-leading power to all
  orders}}, \href{https://doi.org/10.1007/JHEP03(2024)004}{\emph{JHEP}
  {\bfseries 03} (2024) 004},
  [\href{https://arxiv.org/abs/2311.17612}{{\ttfamily 2311.17612}}].

\bibitem{Catani:2000pi}
S.~Catani and M.~Grazzini, \emph{{The soft gluon current at one loop order}},
  \href{https://doi.org/10.1016/S0550-3213(00)00572-1}{\emph{Nucl. Phys. B}
  {\bfseries 591} (2000) 435--454},
  [\href{https://arxiv.org/abs/hep-ph/0007142}{{\ttfamily hep-ph/0007142}}].

\bibitem{Beane:2018oxh}
S.~R. Beane, D.~B. Kaplan, N.~Klco and M.~J. Savage, \emph{{Entanglement
  Suppression and Emergent Symmetries of Strong Interactions}},
  \href{https://doi.org/10.1103/PhysRevLett.122.102001}{\emph{Phys. Rev. Lett.}
  {\bfseries 122} (2019) 102001},
  [\href{https://arxiv.org/abs/1812.03138}{{\ttfamily 1812.03138}}].

\bibitem{Low:2021ufv}
I.~Low and T.~Mehen, \emph{{Symmetry from entanglement suppression}},
  \href{https://doi.org/10.1103/PhysRevD.104.074014}{\emph{Phys. Rev. D}
  {\bfseries 104} (2021) 074014},
  [\href{https://arxiv.org/abs/2104.10835}{{\ttfamily 2104.10835}}].

\bibitem{Liu:2022grf}
Q.~Liu, I.~Low and T.~Mehen, \emph{{Minimal entanglement and emergent
  symmetries in low-energy QCD}},
  \href{https://doi.org/10.1103/PhysRevC.107.025204}{\emph{Phys. Rev. C}
  {\bfseries 107} (2023) 025204},
  [\href{https://arxiv.org/abs/2210.12085}{{\ttfamily 2210.12085}}].

\bibitem{Hu:2025lua}
T.-R. Hu, K.~Sone, F.-K. Guo, T.~Hyodo and I.~Low, \emph{{Entanglement
  suppression, quantum statistics, and symmetries in spin-3/2 baryon
  scatterings}}, \href{https://doi.org/10.1103/x52w-4rbs}{\emph{Phys. Rev.
  Res.} {\bfseries 7} (2025) 043306},
  [\href{https://arxiv.org/abs/2506.08960}{{\ttfamily 2506.08960}}].

\bibitem{Sone:2026jmo}
K.~Sone, T.-R. Hu, F.-K. Guo, T.~Hyodo and I.~Low, \emph{{Entanglement
  suppression for {\ensuremath{\Omega}}{\ensuremath{\Omega}} scattering}},
  \href{https://doi.org/10.1142/s0217732326420071}{\emph{Mod. Phys. Lett. A}
  {\bfseries 41} (2026) 2642007},
  [\href{https://arxiv.org/abs/2602.09630}{{\ttfamily 2602.09630}}].

\bibitem{Low:2026evp}
I.~Low, T.~R. Richardson and S.~Trifinopoulos, \emph{{Quantum Resources and
  Wigner Symmetry in Nucleon-Nucleon Scattering from Effective Field Theory}},
  \href{https://arxiv.org/abs/2606.17148}{{\ttfamily 2606.17148}}.

\bibitem{Carena:2023vjc}
M.~Carena, I.~Low, C.~E.~M. Wagner and M.-L. Xiao, \emph{{Entanglement
  suppression, enhanced symmetry, and a standard-model-like Higgs boson}},
  \href{https://doi.org/10.1103/PhysRevD.109.L051901}{\emph{Phys. Rev. D}
  {\bfseries 109} (2024) L051901},
  [\href{https://arxiv.org/abs/2307.08112}{{\ttfamily 2307.08112}}].

\bibitem{Carena:2025wyh}
M.~Carena, G.~Coloretti, W.~Liu, M.~Littmann, I.~Low and C.~E.~M. Wagner,
  \emph{{Entanglement maximization and mirror symmetry in two-Higgs-doublet
  models}}, \href{https://doi.org/10.1007/JHEP08(2025)016}{\emph{JHEP}
  {\bfseries 08} (2025) 016},
  [\href{https://arxiv.org/abs/2505.00873}{{\ttfamily 2505.00873}}].

\bibitem{Busoni:2025dns}
G.~Busoni, J.~Gargalionis, E.~N.~V. Wallace and M.~J. White, \emph{{Emergent
  symmetry in a two-Higgs-doublet model from quantum information and
  nonstabilizerness}}, \href{https://doi.org/10.1103/r5ps-pmh3}{\emph{Phys.
  Rev. D} {\bfseries 112} (2025) 035022},
  [\href{https://arxiv.org/abs/2506.01314}{{\ttfamily 2506.01314}}].

\bibitem{Thaler:2024anb}
J.~Thaler and S.~Trifinopoulos, \emph{{Flavor patterns of fundamental particles
  from quantum entanglement?}},
  \href{https://doi.org/10.1103/PhysRevD.111.056021}{\emph{Phys. Rev. D}
  {\bfseries 111} (2025) 056021},
  [\href{https://arxiv.org/abs/2410.23343}{{\ttfamily 2410.23343}}].

\bibitem{Cervera-Lierta:2017tdt}
A.~Cervera-Lierta, J.~I. Latorre, J.~Rojo and L.~Rottoli, \emph{{Maximal
  Entanglement in High Energy Physics}},
  \href{https://doi.org/10.21468/SciPostPhys.3.5.036}{\emph{SciPost Phys.}
  {\bfseries 3} (2017) 036},
  [\href{https://arxiv.org/abs/1703.02989}{{\ttfamily 1703.02989}}].

\bibitem{Liu:2025qfl}
Q.~Liu, I.~Low and Z.~Yin, \emph{{Quantum magic in quantum electrodynamics}},
  \href{https://doi.org/10.1103/l8vw-kwhz}{\emph{Phys. Rev. D} {\bfseries 113}
  (2026) 056001}, [\href{https://arxiv.org/abs/2503.03098}{{\ttfamily
  2503.03098}}].

\bibitem{Liu:2025bgw}
Q.~Liu, I.~Low and Z.~Yin, \emph{{A Quantum Computational Determination of the
  Weak Mixing Angle in the Standard Model}},
  \href{https://arxiv.org/abs/2509.18251}{{\ttfamily 2509.18251}}.

\bibitem{Li:2026zum}
Y.-Y. Li, I.~Low, Y.-L. Wang and Z.~Yin, \emph{{Quantum Magic in High Energy
  Collision}},  \href{https://arxiv.org/abs/2608.19095}{{\ttfamily
  2608.19095}}.

\bibitem{Liu:2026gju}
Q.~Liu, I.~Low and Z.~Yin, \emph{{Quantum Magic and the Strong Coupling
  Constant}},  \href{https://arxiv.org/abs/2610.11121}{{\ttfamily 2610.11121}}.

\bibitem{Gargalionis:2025iqs}
J.~Gargalionis, N.~Moynihan, S.~Trifinopoulos, E.~N.~V. Wallace, C.~D. White
  and M.~J. White, \emph{{Spin versus nonstabilizerness in gluon and graviton
  scattering}}, \href{https://doi.org/10.1103/tcb9-3vpr}{\emph{Phys. Rev. D}
  {\bfseries 113} (2026) 016007},
  [\href{https://arxiv.org/abs/2508.14967}{{\ttfamily 2508.14967}}].

\bibitem{Low:2024hvn}
I.~Low and Z.~Yin, \emph{{Elastic cross section is entanglement entropy}},
  \href{https://doi.org/10.1103/PhysRevD.111.065027}{\emph{Phys. Rev. D}
  {\bfseries 111} (2025) 065027},
  [\href{https://arxiv.org/abs/2410.22414}{{\ttfamily 2410.22414}}].

\bibitem{Low:2024mrk}
I.~Low and Z.~Yin, \emph{{Area law for entanglement entropy in particle
  scattering}}, \href{https://doi.org/10.1103/3yg7-r5s9}{\emph{Phys. Rev. D}
  {\bfseries 113} (2026) 065004},
  [\href{https://arxiv.org/abs/2405.08056}{{\ttfamily 2405.08056}}].

\bibitem{Adler:1964um}
S.~L. Adler, \emph{{Consistency conditions on the strong interactions implied
  by a partially conserved axial vector current}},
  \href{https://doi.org/10.1103/PhysRev.137.B1022}{\emph{Phys. Rev.} {\bfseries
  137} (1965) B1022--B1033}.

\bibitem{Cachazo:2016njl}
F.~Cachazo, P.~Cha and S.~Mizera, \emph{{Extensions of Theories from Soft
  Limits}}, \href{https://doi.org/10.1007/JHEP06(2016)170}{\emph{JHEP}
  {\bfseries 06} (2016) 170},
  [\href{https://arxiv.org/abs/1604.03893}{{\ttfamily 1604.03893}}].

\bibitem{Low:2017mlh}
I.~Low and Z.~Yin, \emph{{Ward Identity and Scattering Amplitudes for Nonlinear
  Sigma Models}},
  \href{https://doi.org/10.1103/PhysRevLett.120.061601}{\emph{Phys. Rev. Lett.}
  {\bfseries 120} (2018) 061601},
  [\href{https://arxiv.org/abs/1709.08639}{{\ttfamily 1709.08639}}].

\bibitem{Low:2018acv}
I.~Low and Z.~Yin, \emph{{The Infrared Structure of Nambu-Goldstone Bosons}},
  \href{https://doi.org/10.1007/JHEP10(2018)078}{\emph{JHEP} {\bfseries 10}
  (2018) 078}, [\href{https://arxiv.org/abs/1804.08629}{{\ttfamily
  1804.08629}}].

\bibitem{Low:2014nga}
I.~Low, \emph{{Adler{\textquoteright}s zero and effective Lagrangians for
  nonlinearly realized symmetry}},
  \href{https://doi.org/10.1103/PhysRevD.91.105017}{\emph{Phys. Rev. D}
  {\bfseries 91} (2015) 105017},
  [\href{https://arxiv.org/abs/1412.2145}{{\ttfamily 1412.2145}}].

\bibitem{Cheung:2014dqa}
C.~Cheung, K.~Kampf, J.~Novotny and J.~Trnka, \emph{{Effective Field Theories
  from Soft Limits of Scattering Amplitudes}},
  \href{https://doi.org/10.1103/PhysRevLett.114.221602}{\emph{Phys. Rev. Lett.}
  {\bfseries 114} (2015) 221602},
  [\href{https://arxiv.org/abs/1412.4095}{{\ttfamily 1412.4095}}].

\bibitem{Low:2019ynd}
I.~Low and Z.~Yin, \emph{{Soft Bootstrap and Effective Field Theories}},
  \href{https://doi.org/10.1007/JHEP11(2019)078}{\emph{JHEP} {\bfseries 11}
  (2019) 078}, [\href{https://arxiv.org/abs/1904.12859}{{\ttfamily
  1904.12859}}].

\bibitem{Bernreuther:2015yna}
W.~Bernreuther, D.~Heisler and Z.-G. Si, \emph{{A set of top quark spin
  correlation and polarization observables for the LHC: Standard Model
  predictions and new physics contributions}},
  \href{https://doi.org/10.1007/JHEP12(2015)026}{\emph{JHEP} {\bfseries 12}
  (2015) 026}, [\href{https://arxiv.org/abs/1508.05271}{{\ttfamily
  1508.05271}}].

\end{thebibliography}
\end{document}